\documentclass[a4paper,11pt,headings=normal]{scrartcl}

\usepackage[table]{xcolor}
\usepackage{amsmath,amsfonts,amssymb,amsthm}
\usepackage{xcolor}

\newcommand{\R}{\mathbb{R}}                                     

\newcommand{\innerprod}[2]{\left\langle #1,\, #2 \right\rangle} 

\newcommand{\diff}{\mathrm{d}}                                   

\newcommand{\cF}{\mathcal{F}}

\newcommand{\cL}{\mathcal{L}}

\newcommand{\cP}{\mathcal{P}}

\newcommand{\BC}{\mathbf{C}}

\newcommand{\BL}{\mathbf{L}}

\newcommand{\BW}{\mathbf{W}}
\newcommand{\BX}{\mathbf{X}}

\newcommand{\BZ}{\mathbf{Z}}

\newcommand{\ba}{\mathbf{a}}
\newcommand{\bb}{\mathbf{b}}

\newcommand{\bv}{\mathbf{v}}

\newcommand{\bx}{\mathbf{x}}
\newcommand{\by}{\mathbf{y}}
\newcommand{\bz}{\mathbf{z}}

\newcommand{\sL}{\mathsf{L}}

\usepackage{pgfplots, pgfplotstable}
\usepackage[export]{adjustbox}
\usepgfplotslibrary{colormaps}
\usepackage{siunitx}
\usepgfplotslibrary{units}
\pgfplotsset{unit code/.code 2 args={\si{#1#2}}}
\usepgfplotslibrary{external}
\tikzset{external/system call = {
		lualatex \tikzexternalcheckshellescape
		-halt-on-error
		-interaction=batchmode
		-jobname "\image" "\texsource"}}
\usepackage{filemod}
\usetikzlibrary{calc}
\tikzexternaldisable

\usetikzlibrary{positioning} 
\usetikzlibrary{shapes.geometric, shapes.symbols, arrows.meta, positioning}

\definecolor{mpiblue}{HTML}{33a5c3}
\colorlet{MPIblue}{mpiblue}
\definecolor{mpibluefont}{HTML}{17a1c1}
\colorlet{MPIbluefont}{mpibluefont}
\definecolor{mpigreen}{HTML}{007675}
\colorlet{MPIgreen}{mpigreen}
\definecolor{mpired}{HTML}{78004B}
\colorlet{MPIred}{mpired}
\definecolor{mpisand}{HTML}{ece9d4}
\colorlet{MPIsand}{mpisand}
\definecolor{mpifont}{HTML}{383c3c}

\usepackage{amsmath}
\usepackage{amsfonts}
\usepackage{amsthm}
\usepackage{subcaption}
\usepackage{natbib}        
\usepackage{algorithm}
\usepackage{algpseudocode}
\usepackage[hidelinks]{hyperref}
\usepackage{graphicx}
\usepackage{authblk}

\title{Deep Learning of Kinetics-Preserving Reaction Coordinates}

\author[1]{Vahid Nateghi\thanks{Corresponding author: \texttt{nateghi@mpi-magdeburg.mpg.de}}}
\author[2]{Hao Wu}
\author[1,3]{Feliks N{\"u}ske\thanks{Email: \texttt{fnuske@laas.fr}}}

\affil[1]{\small{Max-Planck-Institute for Dynamics of Complex Technical Systems, Magdeburg, Germany}}

\affil[2]{\small{Institute of Natural Sciences, Shanghai Jiao Tong University, Shanghai, P.R. China}}

\affil[3]{\small{LAAS-CNRS, Universit\'e de Toulouse, CNRS, Toulouse, France}}
\date{}

\begin{document}
\maketitle

\begin{abstract}
    Coarse-graining is widely used to simulate large biomolecules where atomistic simulations are infeasible. Defining a coarse-grained (CG) model requires both a set of reaction coordinates (RCs), which serve as reduced state space, and effective equations of motion on the reaction coordinates. Identifying appropriate RCs, however, remains a difficult step. Here, we propose a deep learning-based approach to learn the RCs while preserving the kinetic properties of the full-space dynamics. As ensuring kinetic consistency of the CG dynamics can result in a non-trivial diffusion, we introduce a secondary objective to enforce a constant diffusivity in RC space. This turns the CG model into a simple (overdamped) Langevin dynamics, which is easier to interpret and analyze. We demonstrate the proposed method using a two-dimensional model system and molecular dynamics simulation of deca alanine and the NTL9 protein.
\end{abstract}

\section{Introduction}
\label{sec:intro}
Reaction coordinates (RCs) are of central importance for the computational study of biomolecular systems at atomistic resolution. RCs provide interpretable representations of the high-dimensional molecular configuration space. Moreover, RCs enable the simulation of these systems at greatly reduced computational cost, for example using enhanced sampling protocols like umbrella sampling~\cite{torrie_nonphysical_1977} or metadynamics~\cite{laio_escaping_2002}. They also allow to derive equations of motion on the simplified RC representation, usually referred to as coarse-grained (CG) models. Since biomolecular simulations typically exhibit rare events and metastable states, high-quality CG models are an attractive way to model the dynamics of large-scale systems where full atomistic simulations are prohibitively expensive~\cite{dasLowdimensionalFreeenergyLandscapes2006a,rohrdanzDiscoveringMountainPasses2013a,jinBottomupCoarseGrainingPrinciples2022a}. Note that we use the term reaction coordinates in the general sense of any lower-dimensional representation of a full molecular system here, to also include typical CG coordinates such as carbon-alpha mappings. Please refer to~\cite{henin_enhanced_2022} for a more detailed discussion of these concepts.

The choice of reaction coordinates is of critical importance for nearly any downstream application, such as enhanced sampling~\cite{li2025enhanced,ribeiro_reweighted_2018} and reproducing kinetics quantities. If the focus is on reproducing slow transition timescales and metastable states, rigorous theoretical frameworks for optimality of RCs have been developed both using transition path theory and committor analysis~\cite{dellago_transition_1998,hummer_transition_2004}, or based on projections of transfer or Koopman operators~\cite{schutte_direct_1999,noe_variational_2013,bittracher_transition_2018,wu_variational_2020,bittracher_optimal_2023}. The fidelity of the resulting CG dynamics vis-a-vis transition timescales and mechanisms can be analyzed within the Mori-Zwanzig projection framework~\cite{legollEffectiveDynamicsUsing2010a,zhang_effective_2016,zhang_reliable_2017,nuske_spectral_2021}. Alongside projection-based methods, there have emerged strategies based on information bottleneck principle aiming at identifying RCs to retain predictive information about future dynamics~\cite{wang2019past,wang2021state,zou2025graph,federici2024latent}.

There is an abundance of numerical approaches for finding reaction coordinates using machine learning (ML) and artificial intelligence (AI), ranging from more traditional ML-methods~\cite{perez-hernandez_identification_2013,schwantesModelingMolecularKinetics2015b,klus_kernel-based_2018}, feedforward neural networks and auto-encoders~\cite{mardt_vampnets_2018,chenNonlinearDiscoverySlow2019b,wehmeyer_time-lagged_2018, jung_machine-guided_2023,devergne_seeds_2026}, flow models and graph neural networks~\cite{wu2024reaction,zhang_flow_2025, contreras_arredondo_learning_2026,yang2025locating}, to transformer models~\cite{zhang_navigating_2026}. Machine learning of coarse-grained models has been investigated in~\cite{wang_machine_2019,charron_navigating_2025,bonneau_peering_2025,gorlich_mapping_2026} among others.

In this work, we follow the idea of learning RCs via approximation of the dominant eigenfunctions of the infinitesimal generator. Direct representation of these eigenfunctions using neural networks was investigated in recent works such as~\cite{zhang_solving_2022,donati_variational_2026}. We shift the focus towards modeling the implied coarse-grained dynamics on the RC space. In the spirit of the transition-manifold approach from~\cite{bittracher_transition_2018}, RCs which permit a kinetically accurate CG dynamics need not be exactly equal to the slow eigenspace of the generator, they only need to parametrize it. Therefore, we combine deep RC learning with the spectral theory for the CG generator and data-driven learning of generator eigenfunctions to solve this more general learning problem. Furthermore, we perform a deeper analysis of the functional form of the resulting CG dynamics. The general form of the CG dynamics implied by the Mori-Zwanzig projection involves both an energetic and a diffusive contribution, in particular on non-linear machine-learned RCs. Inspired by recent findings on learning effective diffusion fields for CG dynamics~\cite{nateghi2025kinetically}, we develop a complimentary loss function to enforce a near-constant diffusion field, in order to improve interpretability, and ultimately transferability across systems, of the learned CG dynamics, even though we only consider isolated systems in this work. In addition, downstream tasks such as transition path optimization or saddle point search are also more tractable if the diffusion field remains constant.

Our contributions are therefore the following:
\begin{enumerate}
    \item Building on the variational principle for coarse-grained dynamics~\cite{zhang_reliable_2017} and the generator extended dynamic mode decomposition~\cite{klus_data-driven_2020}, we propose a learning framework for reaction coordinates based on reproducing transition timescales. By incorporating generator extended dynamic mode decomposition (gEDMD) into the framework, the focus is on learning reaction coordinates as opposed to learning slow invariant subspaces.
    \item We propose a new learning objective geared at simultaneously enforcing a constant diffusivity in reaction coordinate space. In this way, we find CG dynamics with a constant effective diffusion that is kinetically consistent.
    \item We investigate the suitability of different deep learning architectures for RC learning in this context, in particular normalizing flows as suggested in~\cite{wu2024reaction} and residual networks.
    \item We validate the learning framework using a two-dimensional toy model, as well as MD simulation data of the deca alanine peptide and the NTL9 fast folding protein.
\end{enumerate}

\section{Theory}
\label{sec:theo}
\subsection{Molecular Dynamics} We consider molecular dynamics $\BX_t$ in Euclidean space $\R^d$, and model it as a reversible and ergodic stochastic differential equation (SDE). Its invariant distribution $\pi$ is the Boltzmann distribution
\begin{equation*}
    \pi(\bx) \propto \exp(-\beta V(\bx)) \, \diff \bx,
\end{equation*}
where $V$ is the potential energy and $\beta$ its inverse temperature. A standard example is the overdamped Langevin process
\begin{equation*}
    \diff \BX_t = -\nabla V(\BX_t) \diff t + \sqrt{2 \beta^{-1}}\,\diff \BW_t.
\end{equation*}
For a more general SDE, we use the symbols $\bb$ to denote its drift field, and $\ba$ for its diffusion co-variance field
\begin{equation*}
    \diff \BX_t = \bb(\BX_t) \diff t + \ba^{1/2}(\BX_t) \,\diff \BW_t.
\end{equation*}
Kinetic properties of the molecular system, such as time correlation functions and transition timescales, are encoded by the infinitesimal generator $\cL$:
\begin{equation*}
    \cL\phi(\bx) = \bb(\bx) \cdot \nabla \phi(\bx) + \frac{1}{\beta}\ba(\bx) : \nabla^2 \phi(\bx).
\end{equation*}
For reversible dynamics $\BX_t$, we have the integration-by-parts formula for matrix elements of the generator~\cite{bakry_analysis_2014}:
\begin{equation*}
    -\innerprod{\cL\psi_1}{\psi_2}_\pi = \frac{1}{\beta}\int \nabla \psi_1(\bx) \ba(\bx) \nabla \psi_2(\bx) \,\diff \pi(\bx),
\end{equation*}
which reflects the symmetry of the generator $\cL$ under reversibility. The eigenvalue equation for the (negative) generator is
\begin{equation}
\label{eq:eigenvalues_generator}
	-\cL \varphi_i(\bx) = \kappa_i \varphi_i(\bx),
\end{equation}
where $0 = \kappa_0 < \kappa_1 \leq ...$. These eigenvalues correspond to implied timescales (ITS)
\begin{equation*}
	t_i = \frac{1}{\kappa_i},\quad i \geq 1.
\end{equation*}
Slow relaxation modes $\kappa_i \ll 1$ are associated to metastable behaviour of the MD with long transition timescales $t_i$ between metastable states.

\subsection{Coarse Grainined Dynamics}
\label{subsec:cg_intro}
A coarse grained (CG) representation is realized by a map $\xi:\, \R^d \mapsto \R^k$ such that $k$ is much smaller than $d$. We write $\bz$ for positions in the reaction coordinate space $\R^k$. At any such point, the free energy is defined as
\begin{equation*}
	F(\bz) = -\frac{1}{\beta} \log\left[\int_{\R^d} \pi(\bx)\delta(\bx - \bz)\,\diff \bx  \right].
\end{equation*}
We use the notation $\nu(\bz) \sim e^{-\beta F(\bz)}$ for the projected Boltzmann distribution in CG space. Then, we can define the Zwanzig projector $\cP^\xi$~\cite{zwanzigMemoryEffectsIrreversible1961,moriTransportCollectiveMotion1965a}, which takes the conditional expectation of any observable subject to $\xi(\bx) = \bz$:
\begin{equation*}
	\cP^\xi \phi(\bx) = \frac{1}{\nu(\bz)}\int_{\R^d} \phi(\bx) \pi(\bx) \delta(\bx - \bz)\,\diff \bx.
\end{equation*}

\noindent A closed-form Markovian dynamics on the CG space can be defined by introducing the projected generator~\cite{legollEffectiveDynamicsUsing2010a,zhang_effective_2016}:
\begin{equation}
\label{eq:cg_generator}
	\cL^\xi = \cP^\xi \cL \cP^\xi.
\end{equation}
This seemingly abstract operator is indeed the generator of an SDE on $\R^k$ with invariant distribution $\nu$, given explicitly as
\begin{equation}
    \label{eq:closed_form_sde_z}
        \diff \BZ_t = \left[-\ba^\xi(\BZ_t)\nabla_\bz F(\BZ_t) + \frac{1}{\beta} \nabla_\bz \cdot \ba^\xi(\BZ_t) \right] \,\diff t + \sqrt{2\beta^{-1}}(\ba^\xi)^{1/2}(\BZ_t)\,\diff \BW_t.
    \end{equation}
Analytical expressions for the effective drift and effective diffusion fields of the CG dynamics $\BZ_t$ are given by
\begin{align}
\label{eq:effective_drift_diff}
    \bb^\xi(\bz) &= \cP^\xi[\cL \xi](\bz), & \ba^\xi(\bz) &= \frac{1}{\beta}\cP^\xi[\nabla_\bx \xi \ba \nabla_\bx \xi^\top](\bz) = \cP^\xi[\ba_{\mathrm{loc}}](\bz),
\end{align}
where we have defined the local diffusion field as
\begin{equation}
\label{eq:a_loc}
    \ba_{\mathrm{loc}}(\bx) = \nabla_\bx \xi(\bx) \ba(\bx) \nabla_\bx \xi(\bx)^\top.
\end{equation}
For reversible full-space dynamics $\BX_t$, we also obtain an integration-by-parts formula for the CG generator, applied to functions $\psi_1,\,\psi_2$ of the CG variables only:
\begin{align}
\label{eq:inner}
    -\innerprod{\psi_1}{\cL^\xi \psi_2}_\nu &= \frac{1}{\beta} \int \nabla_\bz \psi_1(\bz) \ba^\xi(\bz) \nabla_\bz \psi_2(\bz)\,\diff \nu(\bz) \\
    &= \frac{1}{\beta} \int \nabla_\bz \psi_1(\xi(\bx)) \ba_{\mathrm{loc}}(\bx) \nabla_\bz \psi_2(\xi(\bx))\,\diff \pi(\bx),
\end{align}
where the second equality follows from the co-area formula.

\subsection{Variational Principles and Matrix Approximations}
\label{subsec:vamp_approx}
One of our goals in this study is to preserve the low-lying eigenvalues $\kappa_i$ in~\eqref{eq:eigenvalues_generator} under the coarse graining. Therefore, we need to consider the analogous eigenvalue equation for the projected generator
\begin{equation*}
    -\cL^\xi \eta_i(\bz) = \omega_i \eta_i(\bz).
\end{equation*}
The variational principle derived in Ref.~\cite{zhang_effective_2016} shows that these eigenvalues always over-estimate those of the full process, meaning that timescales of the CG dynamics cannot be slower than for the original process:
\begin{equation}
\label{eq:variational_cg_gen}
    \kappa_i \leq \omega_i \quad \forall i \geq 1.
\end{equation}
The projected generator is still an infinite-dimensional operator and needs to be discretized in practice. For this, we employ the gEDMD algorithm from~\cite{klus_data-driven_2020} applied to the CG generator. The gEDMD method requires choosing an $n$-dimensional basis set supported on the reaction coordinate space:
\begin{equation*}
    \psi(\bz) = \begin{bmatrix}
        \psi_1(\bz) & \cdots & \psi_n(\bz)
    \end{bmatrix},
\end{equation*}
as well as data points $\bx_1, \ldots, \bx_m$ sampled from the Boltzmann distribution. Then, we solve the generalized matrix eigenvalue problem
\begin{equation*}
    \BC^{\mathrm{gen}} \bv_i = \hat{\omega}_i \BC^{0} \bv_i,
\end{equation*}
where $\bv_i$ are $n$-dimensional eigenvectors, $\hat{\omega}_i$ are approximate eigenvalues, and the matrices $\BC^{\mathrm{gen}}, \, \BC^{0} \in \R^{n \times n}$ are computed as follows:
\begin{align*}
	\BC^{\mathrm{gen}} &= \frac{1}{\beta} \sum_{l=1}^m \nabla_\bx \psi(\xi(\bx_l)) \ba(\bx_l) \nabla_\bx \psi(\xi(\bx_l))^\top 
    = \frac{1}{\beta} \sum_{l=1}^m \nabla_\bz \psi(\bz_l) \ba_{\mathrm{loc}}(\bx_l) \nabla_\bz \psi(\bz_l)^\top, \\
    \BC^{0} &= \sum_{l=1}^m \psi(\bz_l) \otimes \psi(\bz_l).
\end{align*}
In this work, we use random Fourier features (RFFs)~\cite{rahimiRandomFeaturesLargescale2007a} for basis sets $\psi(\bz)$, as low-rank approximation of a Gaussian kernel. By forming $\BC^{\mathrm{gen}}$ and $\BC^{0}$, the numerical approximation of the projected generator $\cL^\xi$ can be obtained as follows, see Refs.~\cite{klus_data-driven_2020,nuske_spectral_2021,nateghi2025kinetically} for details:
\begin{equation*}
    \mathbf{L}^\xi = (\BC^{0})^{-1/2} \BC^{\mathrm{gen}} {(\BC^{0})}^{-1/2}
\end{equation*}
The gEDMD approximation is itself variational for sufficiently rich sampling~\cite{zhang_effective_2016,zhang_reliable_2017,nuske_spectral_2021,zhang_solving_2022}. In the limit of infinite sampling ($m \rightarrow \infty$), we have
\begin{equation*}
    \kappa_i \leq \omega_i \leq \hat{\omega}_i \quad \forall i \geq 1.
\end{equation*}

\section{Methods}
\label{sec:meth}

The main goal of this work is to learn the reaction coordinates $\bz = \xi(\bx)$ to retain the low-lying eigenvalues of the full-space generator $\cL$ under the coarse graining procedure. In addition, we will seek to enforce structural properties of the CG dynamics by including additional terms in the loss function. We describe the overall setup and individual loss functions in the following:

\subsection{Featurization and Architectures}

Building on previous work~\cite{wu2024reaction}, the general approach is to first pass the data through an initial (fixed) featurization, followed by a trainable neural network $\mathcal{F}^\theta$ which serves to decompose the dynamics into fast and slow components. We investigate two architectures: normalizing flows (NF) and residual networks. 

\paragraph{Initial Featurization} For the molecular examples below, we first pass the data through an initial featurization map $\mathcal{M}: \R^d \mapsto \R^s$, resulting in featurized data points $\by = \mathcal{M}(\bx)$. The featurization map typically comprises (1) a mapping to internal molecular features, such as pairwise distances or torsion angles; (2) a linear or non-linear dimensionality reduction, such as linear TICA or a specially designed non-linear featurization. The initial transformation is chosen a priori and remains fixed.

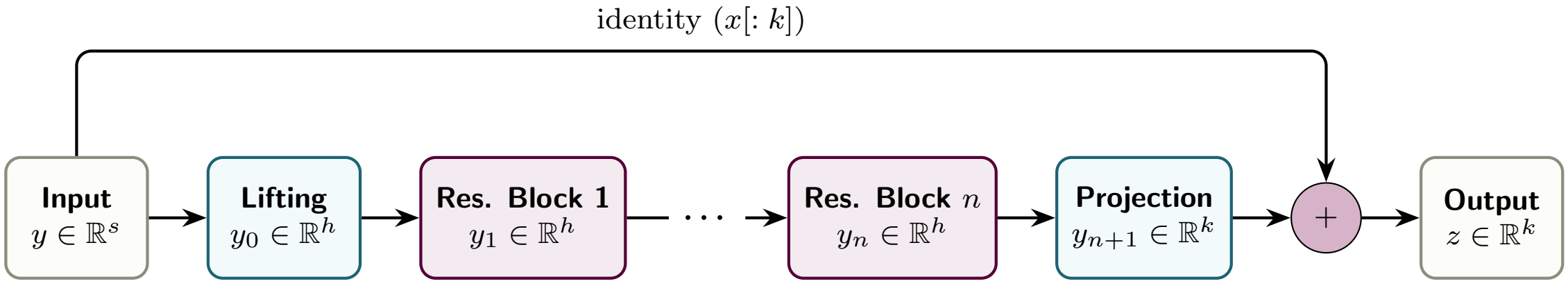
\begin{figure}[ht]
\centering
\begin{tikzpicture}[
    >=Stealth,
    node distance=0.55cm,
    font=\sffamily\scriptsize,
    io/.style={
        rectangle, 
        rounded corners=4pt, 
        draw=mpisand!60!black, 
        fill=mpisand!15, 
        thick, 
        align=center, 
        inner sep=4pt,
        minimum height=1.15cm,
        minimum width=1.35cm
    },
    layer/.style={
        rectangle, 
        rounded corners=4pt, 
        draw=mpiblue!60!black, 
        fill=mpiblue!6, 
        thick, 
        align=center, 
        inner sep=4pt,
        minimum height=1.15cm,
        minimum width=1.45cm
    },
    resblock/.style={
        rectangle, 
        rounded corners=4pt, 
        draw=mpired!70!black, 
        fill=mpired!8, 
        thick, 
        align=center, 
        inner sep=4pt,
        minimum height=1.15cm,
        minimum width=1.6cm
    },
    operation/.style={circle, draw, rounded corners, fill=mpired!30, minimum height=0.5cm, text centered, font=\scriptsize},
    arrow/.style={thick, ->}
]

    \node (y)  [io] {\textbf{Input}\\$y \in \R^s$};

    \node (y0)  [layer, right=of y]       {\textbf{Lifting}\\$y_0 \in \R^h$};
    \node (h1) [resblock, right=of y0]    {\textbf{Res. Block 1}\\$y_1 \in \R^h$};
    \node (dots) [right=0.4cm of h1]     {$\boldsymbol{\cdots}$};
    \node (hn) [resblock, right=0.4cm of dots] {\textbf{Res. Block $n$}\\$y_n \in \R^h$};
    \node (yn) [layer, right=of hn]      {\textbf{Projection}\\$y_{n+1} \in \R^k$};
    \node (f) [operation, right=of yn] {$+$};
    \node (z)  [io, right=of f]         {\textbf{Output}\\$z \in \R^k$};

    \draw [arrow] (y) -- (y0);
    \draw [arrow] (y0) -- (h1);
    
    \draw [thick] (h1) -- (dots);
    \draw [arrow] (dots) -- (hn);
    
    \draw [arrow] (hn) -- (yn);

    \draw [arrow] (yn) -- (f);

    \draw [arrow] (f) -- (z);

    \draw [arrow, rounded corners, draw, thick] 
        (y.north) -- ++(0, 1cm) -| (f.north)
        node [pos=0.25, above, font=\scriptsize] {identity ($x[:k]$)};

\end{tikzpicture}
\caption{Overview of the ResNet architecture.}
\label{fig:resnet_overview}
\end{figure}

\paragraph{Deep Residual Networks}
We consider deep residual networks (ResNet) $\mathcal{F}^\theta:\R^s \mapsto \R^k$ because of their simplicity, computationally cheaper cost, and the potential to provide an invertible transformation. Note that in this case, the output of the learned transformation $\cF^\theta$ is only $k$-dimensional and directly provides the reaction coordinates. What we do here is to first lift the input into a higher dimensional space. The lifted data goes through a number of residual blocks which are shallow feed-forward networks with an identity shortcut that keeps the dimension intact, followed by a projection layer that brings the dimension to a smaller one which represents the RC space. The schematic is given in Figure~\ref{fig:resnet_overview}. ResNets parametrize the residual $\mathcal{F}^\theta = \by + \mathcal{H}^\theta$, with $\mathcal{H}^\theta$ trainable. Since invertibility of the network is not required for the learning process considered in this work, we do not impose any constraint on the Lipschitz constant of $\mathcal{F}^\theta$, as is commonly done for invertible ResNets~\cite{behrmann2019invertible}. \\

\paragraph{Real-valued Non Volume Preserving Flows}
As an alternative architecture, we employ Real-valued Non Volume Preserving (RealNVP) Flows proposed in Ref.~\cite{dinh2016density} where $\mathcal{F}^\theta: \R^s \mapsto \R^s$ such that the first $k \leq s$ outputs of the flow are treated as reaction coordinates, while the remaining output dimensions are assigned as nuisance variables, corresponding to the fast dynamics:
\begin{align*}
	\bz^\theta &= \xi^\theta(\bx) = [\cF^\theta(\by)]_{1:k}, \\
    \bv^\theta &= [\cF^\theta(\by)]_{k+1:s}.
\end{align*}
We consider flow-based models, as they offer a principled invertible architecture for learning reaction coordinates with the potential for direct sampling in the full configurational space.

\subsection{VAMP Score (Eigenvalue Loss)}
Our main goal is to match the eigenvalues $\omega_i$ (or transition timescales) of the CG generator $\cL^\xi$ as closely as possible to those of the full generator $\cL$. Based on the variational principle~\eqref{eq:variational_cg_gen} for the CG generator~\cite{zhang_reliable_2017}:
\begin{equation}
\label{eq:var_rc_generator}
\begin{split}
    \sum_{i=0}^n \omega_i^2 &= \min \sum_{i=0}^n \innerprod{f_i}{\cL^\xi f_i}^2_\nu , \\
    \innerprod{f_i}{f_j}_\nu &= \delta_{ij}
\end{split}
\end{equation}
where the inner product is as defined in Equation~\eqref{eq:inner}. The Rayleigh trace on the right-hand side of~\eqref{eq:var_rc_generator} must be minimized over all possible candidate functions $f_i = f_i(\bz)$ on the reaction coordinate space. In practice, we minimize~\eqref{eq:var_rc_generator} over a fixed library of basis functions $\Psi = \Psi(\bz)$. To make the basis set construction agnostic to the output space of the neural network, we use random Fourier features~\cite{rahimiRandomFeaturesLargescale2007a} as basis functions. As explained in Section~\ref{subsec:vamp_approx}, this is equivalent to minimizing the quantity
\begin{align}
\label{eq:vamp_loss}
	\sL_{\mathrm{VAMP}}(\theta) &= \| \mathbf{L}^\xi \|_F^2 \\
    &= \|{(\BC^{0})}^{-1/2} \BC^{\mathrm{gen}} {(\BC^{0})}^{-1/2} \|_F^2.
\end{align} 
The RFF library can be chosen once ahead of time, or periodically re-sampled during the optimization.

\subsection{Constant Diffusion Loss}
\label{subsec:alt_diff_const}

The VAMP loss in Equation~\eqref{eq:vamp_loss} only optimizes slow transition timescales, but does not enforce any structural properties on the reaction coordinates $\xi$. The learned neural network transformation $\mathcal{F}^\theta$ can be highly non-linear. As was observed in previous work~\cite{nateghi2025kinetically} and is also confirmed below, this can lead to a highly oscillating effective diffusion field $\ba^\xi$ in Eq.~\eqref{eq:effective_drift_diff}. According to Eq.~\eqref{eq:closed_form_sde_z}, the resulting diffusion would then drive the coarse-grained dynamics in concert with the free energy.

To counteract this effect, we propose a secondary loss which measures how well the discretized effective generator $\mathbf{L}^\xi$ can be approximated by a simple Langevin generator $\BL^\xi_{\mathrm{const}}$ with constant diffusion. Using the same basis set $\psi$ as for the VAMP loss, this amounts to minimizing

\begin{align}
\label{eq:con_diff_alt}
    	\mathsf{L}_{\mathrm{diff}}(\theta) & = \| \BL^{\xi}-\BL^{\xi}_{\mathrm{const}}\|_F^2\\ 
        &= \| \sum_{l=1}^m \nabla_\bz \psi(\bz_l) \cdot \ba_{\mathrm{loc}}(\bx_l) \cdot \nabla_\bz \psi(\bz_l) - \alpha \nabla_\bz \psi(\bz_l) \cdot \mathrm{Id} \cdot \nabla_\bz \psi(\bz_l) \|_F^2
\end{align}
over all available samples $\bx_l$. The term $\alpha$ in the constant diffusion loss is a predefined value for the targeted effective diffusion on the reaction coordinates. Although we set $\alpha$ in advance, it can also be defined as a learnable parameter in the learning process. Moreover, as for any multi-objective optimization, a weighting parameter is used to balance $\sL_{\mathrm{VAMP}}$ and $\sL_{\mathrm{diff}}$ losses, adjusting the importance of the constant diffusion field compared to the accuracy of the timescales in RC space. 

\subsection{Alternative Loss Formulation}
\label{subsec:alt_loss}
\begin{figure}[ht]
		\centering
		\tikzset{
			box/.style={rectangle, draw, rounded corners, fill=mpiblue!30, minimum height=0.8cm, minimum width=0.4cm, align=center, text width=1.5cm, font=\small}, 
			rcbox/.style={ellipse, draw, rounded corners, fill=mpired!30, minimum height=1cm, minimum width=1cm, text centered, text width=1cm, font=\small}, 
			nnbox/.style={trapezium, trapezium left angle=110, trapezium right angle=110,shape border rotate=90, sharp corners, draw,fill=mpiblue!30, minimum height=1cm, minimum width=1.5cm, text centered, text width=1cm, font=\small},
			arrow/.style={thick,->},
            junction/.style={circle, fill=black, inner sep=.1pt}, 
		} 
		
		\begin{tikzpicture}[>=Stealth, node distance=1cm and 0.6cm]
			
			\node (data) [box] {\hyperlink{slide_data}{Data}};
			
			\node (prep) [box, right=of data]{Featur-\\ization}; 

            \node (midpoint) [junction, right =0.2cm of prep] {};
			
            \node (nn) [nnbox, right=of prep] {NN};

			\node (rc) [rcbox, right=of nn] {RCs};	

			\node (rff) [box, right=of rc]{RFF}; 


			\node (vamp) [box, below left=1cm and -0.2cm of rff] {VAMP};
			
			\node (condiff) [box, below =of vamp] {Constant Diffusion};

            \node (loss) [box, below left =2cm and 3.8cm of rff] {Loss};

			\draw [arrow] (data.east) -- (prep.west);
			
			\draw [arrow] (prep.east) -- (nn.west);
			
			\draw [arrow] (rc.east) |- (rff.west);
			
			\draw [arrow] (rff.south) |- (vamp.east);
			
			\draw [arrow] (rff.south) |- (condiff.east);
			
			\draw [arrow] (condiff.west) |- (loss.east);
			
			\draw [arrow] (vamp.west) |- (loss.east);
			
			\draw [arrow] (nn.east) |- (rc.west);

            \draw [thick, -] (loss.north) -| (midpoint.west);

		\end{tikzpicture}
		\caption{Overall flow of the project.}
        \label{fig:pipe}
	\end{figure}
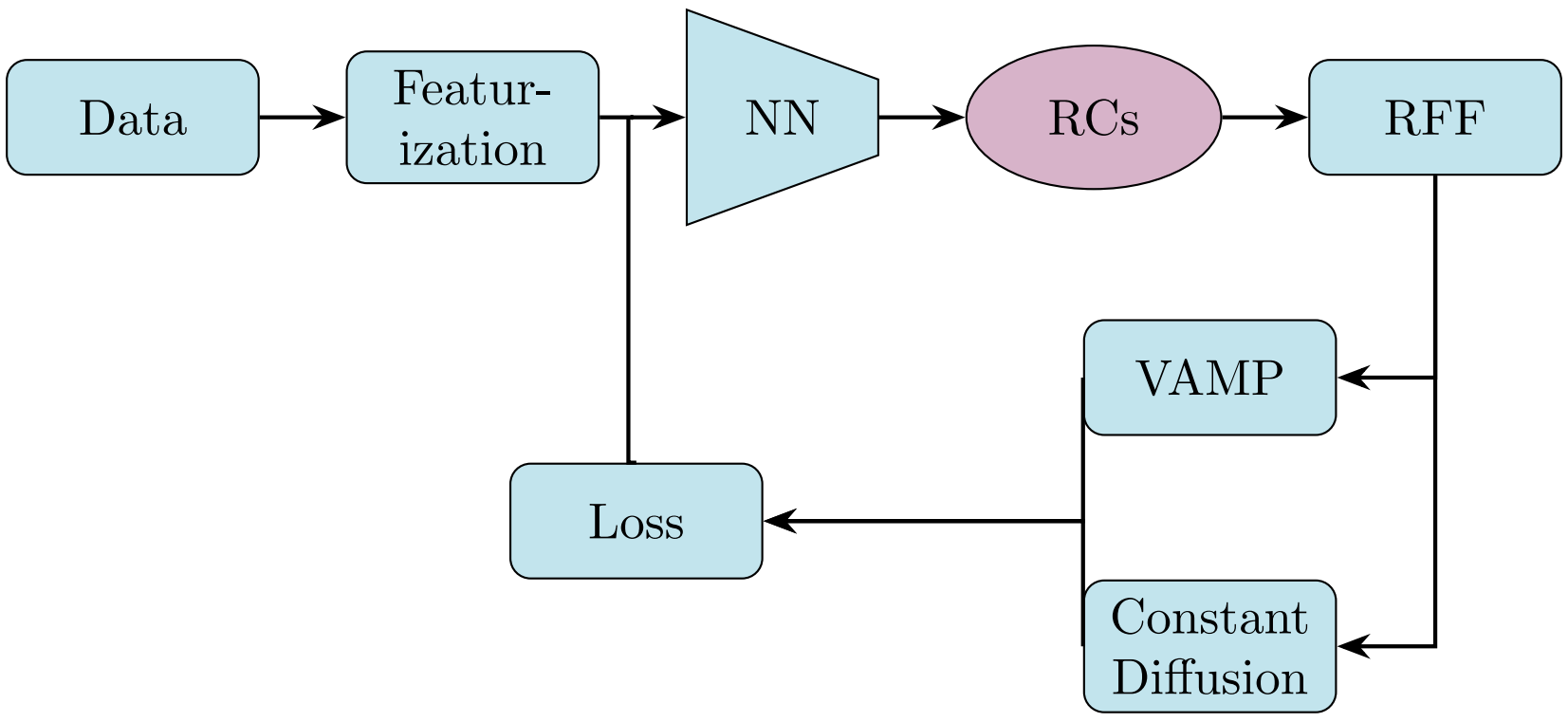

Note that in practice, we do not control the rank of the effective generator, and it can be greater than the number of dominant eigenvalues. By minimizing the VAMP and constant-diffusion losses as in  Equations~\eqref{eq:vamp_loss} and~\eqref{eq:con_diff_alt}, we are considering not only contributions from dominant eigenvalues, but also from those corresponding to faster dynamics. Instead, one can define the VAMP and constant-diffusion losses as \begin{align}
\label{eq:losses_direct_1}
    \mathsf{L}_{\mathrm{VAMP}}(\theta)& = \sum_{i=0}^r \kappa_i^2 \\
\label{eq:losses_direct_2}
    \mathsf{L}_{\mathrm{diff}}(\theta)& = \sum^{r}_{i=0} (\kappa_i-\kappa^\prime_i)^2
\end{align} 
where $\kappa_i$ and $\kappa^\prime_i$ are the set of dominant eigenvalues of the effective generator and the generator with constant diffusion, respectively. Our intuition is that minimizing the eigenvalues corresponding to the faster dynamics can have a regularizing effect and can facilitate escape from local minima of the loss, but theoretical analysis of this aspect is still required. For the numerical examples, we start with the alternative formulation~(\ref{eq:losses_direct_1}-\ref{eq:losses_direct_2}), and we only switch to the other formulation when we want to add a regularizer. \\
Once we have the complete definition of the loss, we can train the model for learning the optimal reaction coordinates. The overall sketch of the learning process is depicted in Figure~\ref{fig:pipe}.

\section{Results}
\label{sec:numericals}
The proposed scheme is validated using the two-dimensional lemon slice potential, as well as molecular dynamics simulation data of the NTL9 mini-protein and deca-alanine peptide. For all examples, we run separate experiments considering only the vamp loss and considering both the vamp loss and the constant-diffusion loss.

\subsection{Systems and Data}
In this section, we provide an overview on the systems to which we apply the proposed method. 

	\begin{figure}[H]
		\centering
        \begin{subfigure}[c]{0.4\textwidth}
			\centering         	
		\includegraphics[width=\textwidth]{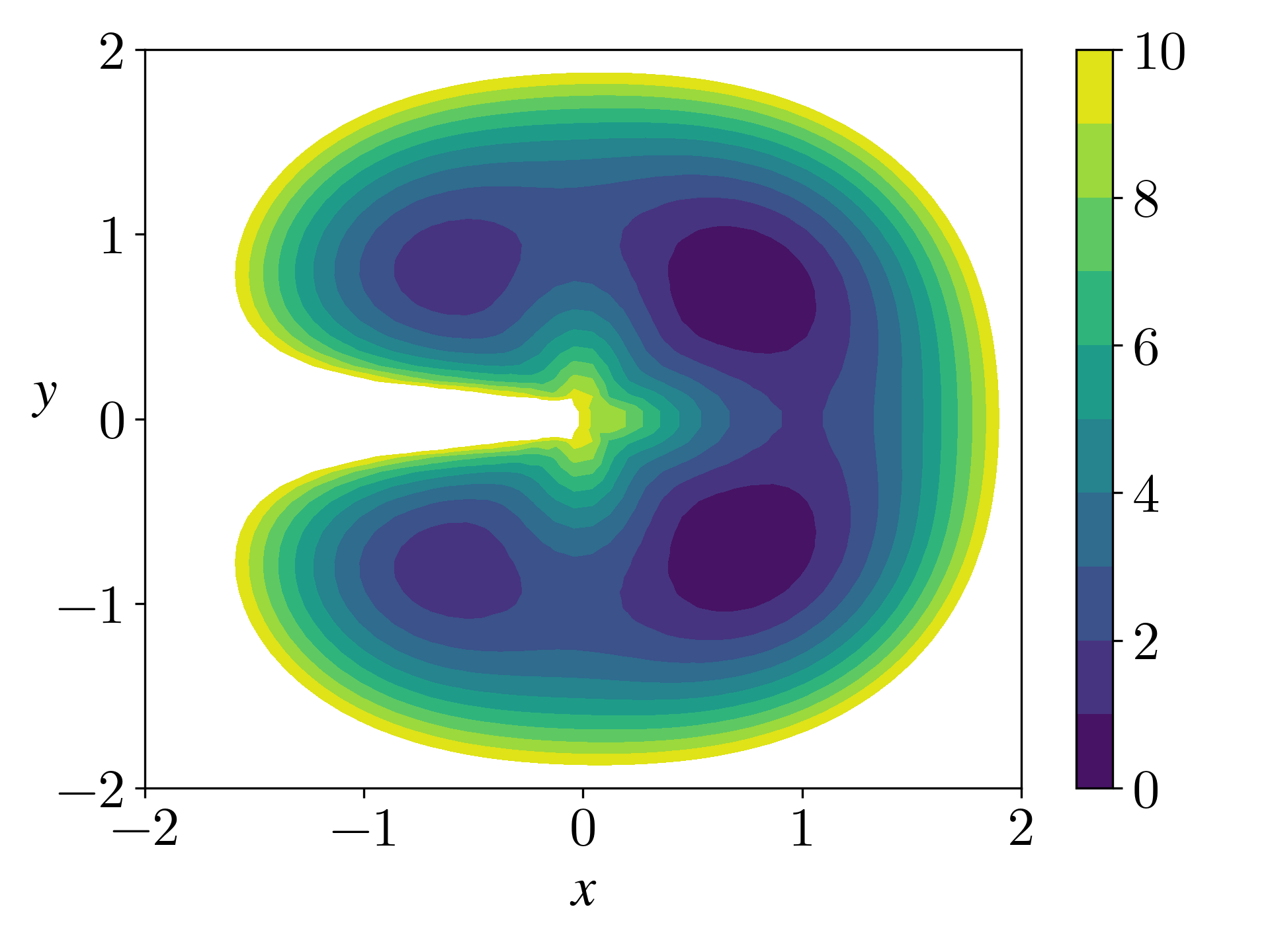}
			\caption{Lemon-slice}
            \label{fig:lemon_pot}
		\end{subfigure}
        \begin{subfigure}[c]{0.25\textwidth}
			\centering         	
		\includegraphics[height=0.8\textwidth]{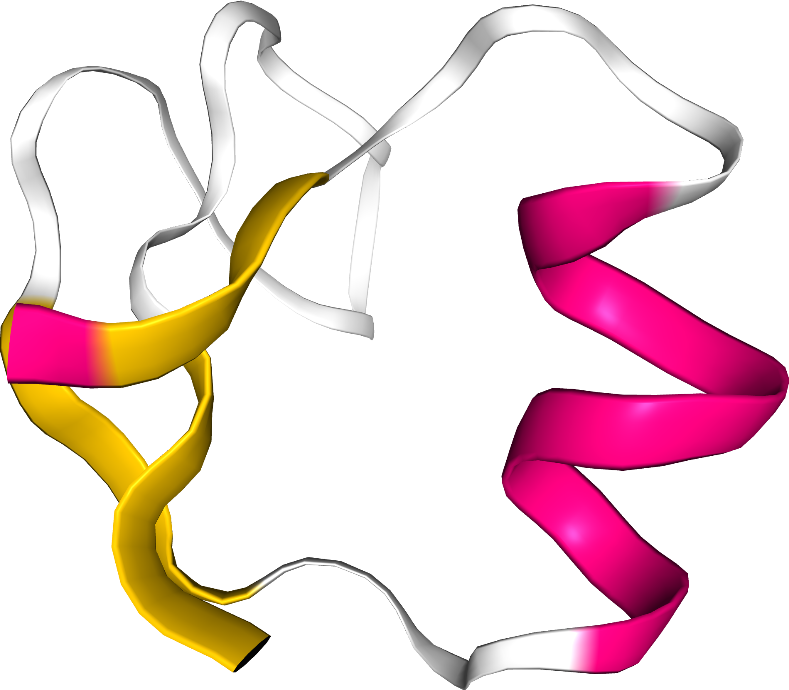}
			\caption{NTL9}
            \label{fig:ntl9_rep}
		\end{subfigure}
        \begin{subfigure}[c]{0.25\textwidth}
			\centering         	
		\includegraphics[width=0.6\textwidth]{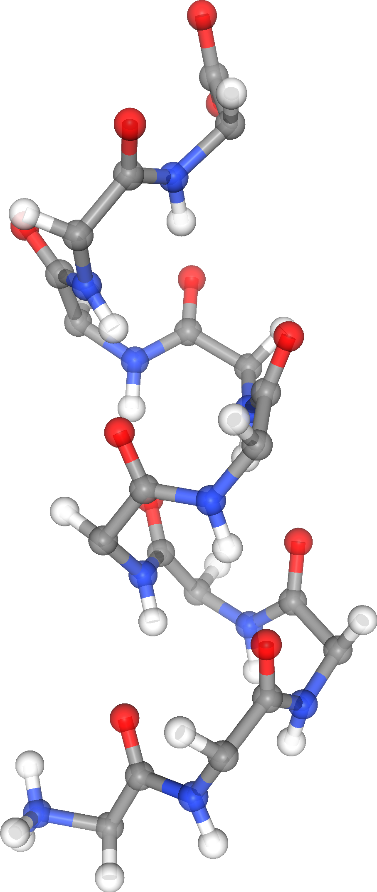}
			\caption{Deca alanine}
            \label{fig:deca_rep}
		\end{subfigure}
        \caption{Overview of the systems for the numerical analysis. Potential field of Lemon slice in (a), graphical representation of deca alanine peptide and NTL9 in (b-c), respectively.}
\end{figure}
\paragraph{Lemon-slice Potential}
The first system is Lemon-slice potential which is a 2-dimensional model system governed by overdamped Langevin dynamics with the potential $V$
\begin{equation}
    V(x,y) = V(r,\phi) = \cos{(4\phi)} + 10(r-1)^2 + \frac{1}{\cos{(0.5\phi)}}
\end{equation}
The energy landscape of the system is shown in Figure~\ref{fig:lemon_pot}. To obtain the data, we integrate the SDE at inverse temperature $\beta=1$ using Euler-Maruyama scheme. 

\paragraph{NTL9}
N-terminal domain of ribosomal protein L9 (NTL9) is a $39$-residue molecular system serving mostly as a benchmark for molecular dynamics simulations with folding process with timescales as long as milliseconds. The graphical representation of the system is given in Figure~\ref{fig:ntl9_rep}. For NTL9, we first compute the pair-wise distances of $C_{\alpha}$ atoms to form a $741$-dimensional space and then apply Time-Lagged Independent Component Analysis (TICA)~\cite{perez-hernandez_identification_2013}, to find a linear projection onto a $4$-dimensional feature space. We use TICA as a pre-processing step here as the full pair-wise distance featurization is too demanding with limited computational resources. The MD simulation data of about $3$ ms for this system was generated by D.E. Shaw Research~\cite{lindorff2011fast}.

\paragraph{Deca Alanine}
Deca alanine is employed as a molecular test system to assess the applicability of the proposed method to molecular simulation data. Eight $500$ ns molecular dynamics simulations of the $10$-residue peptide, whose graphical representation is given in Figure~\ref{fig:deca_rep}, were used to construct a $18$-dimensional feature space comprising its backbone dihedral angles. For details of the simulation setup see Ref.~\cite{nuske2014variational}.

\subsection{Learning Parameters}
\label{subsec:hyper}
There are multiple parameters in the algorithm that one needs to set. The parameters used for each experiment are reported in Table~\ref{tab:params}. Among those, two parameters are of particular importance: the diffusion constant $\alpha$ and the weight for the constant-diffusion loss. As their joint parameter space would be large, we screen each of these two independently, while keeping the other one constant. The results of this parameter screening are reported in supplementary results for each individual system in the appendix. \\
\begin{table}[h]
    \caption{Parameters}
    \label{tab:params}
    \centering
    \begin{tabular}{cccc}
        \rowcolor{gray!20}
         Parameters& Lemon-slice & NTL9 & Deca alanine \\ 
         Input dimension& $2$& $4$& $36$\\
         RC dimension& $1$& $2$& $4$\\
         Number of meta-stable states& $4$& $3$& $4$\\
         Number of features in RFF& $200$& $300$& $300$\\
         Kernel bandwidth in RFF& $0.5$& $1$& $2$\\
         Diffusion constant& $2$& $5$& $5$\\
         Constant-diffusion weight& $10$& $5$& $15$\\
    \end{tabular}
\end{table}
The learning process starts with dividing the samples into three sets of training, validation, and test datasets. The RFF basis functions that are used to discretize the generator are drawn randomly at each epoch. For robustness, we repeat the learning process $4$ times and for each system. That means the dataset splitting, network initial weights, and the RFF basis functions are changed at each run. After the learning process, we compute the timescales in RC space, by drawing samples randomly from the test set and random RFF basis functions. We repeat this for $5$ times. 

\subsection{Lemon-slice Potential}
\label{subsec:lemon}
\begin{figure}[H]
		\centering
        \begin{subfigure}[c]{0.4\textwidth}
			\centering         	
			\includegraphics[width=\textwidth]{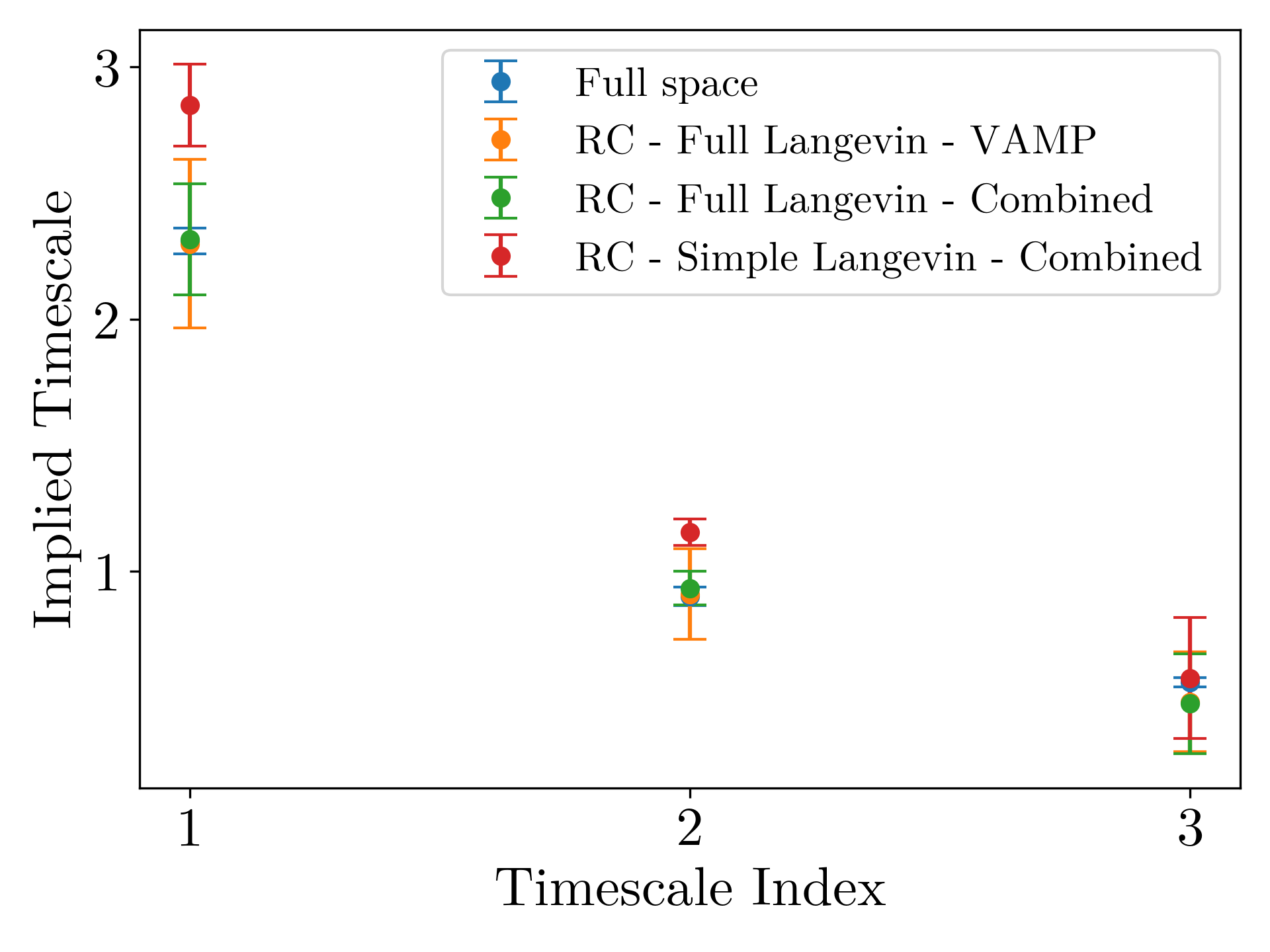}
			\caption{Timescales}
            \label{subfig:lemon_its}
		\end{subfigure}
		\begin{subfigure}[c]{0.4\textwidth}
			\centering         		\includegraphics[width=\textwidth]{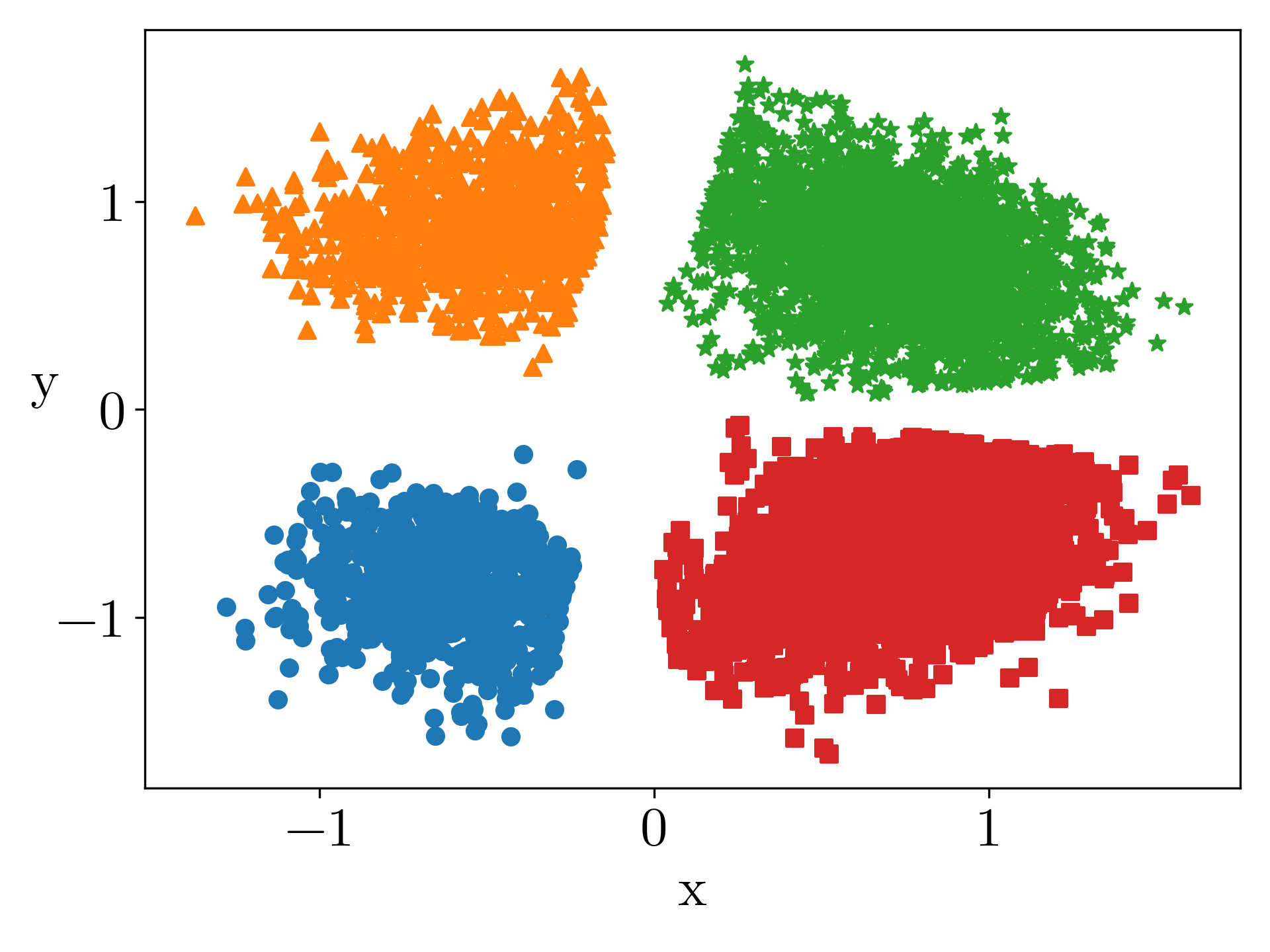}
			\caption{Membership}
            \label{subfig:lemon_pcca}
		\end{subfigure}\\
        \begin{subfigure}[c]{0.4\textwidth}
		\centering         		
        \includegraphics[width=\textwidth]{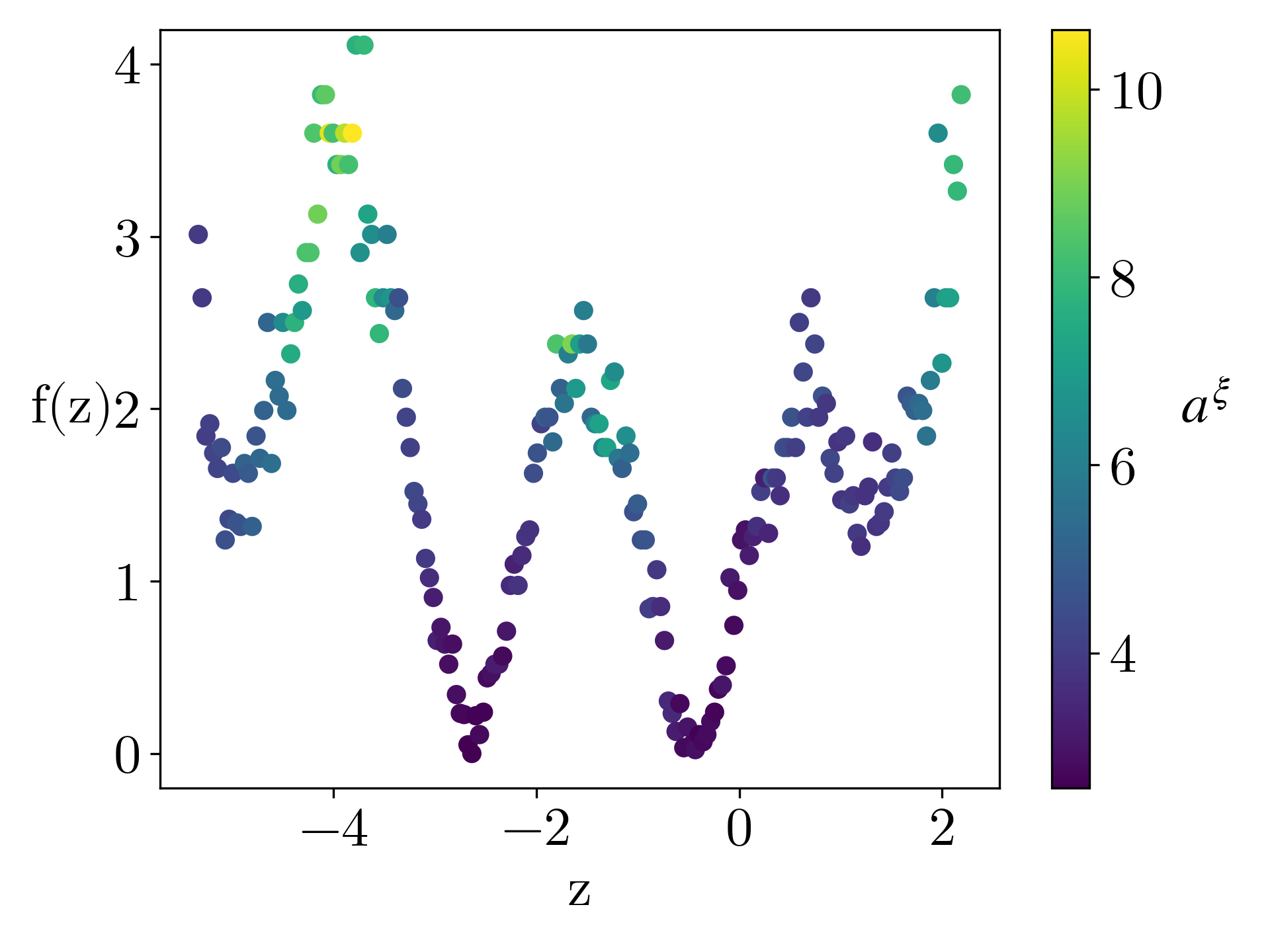}
		\caption{FES and diffusion, VAMP loss}
        \label{subfig:lem_res_fes}
		\end{subfigure}
		\begin{subfigure}[c]{0.4\textwidth}
		\centering         		
        \includegraphics[width=\textwidth]{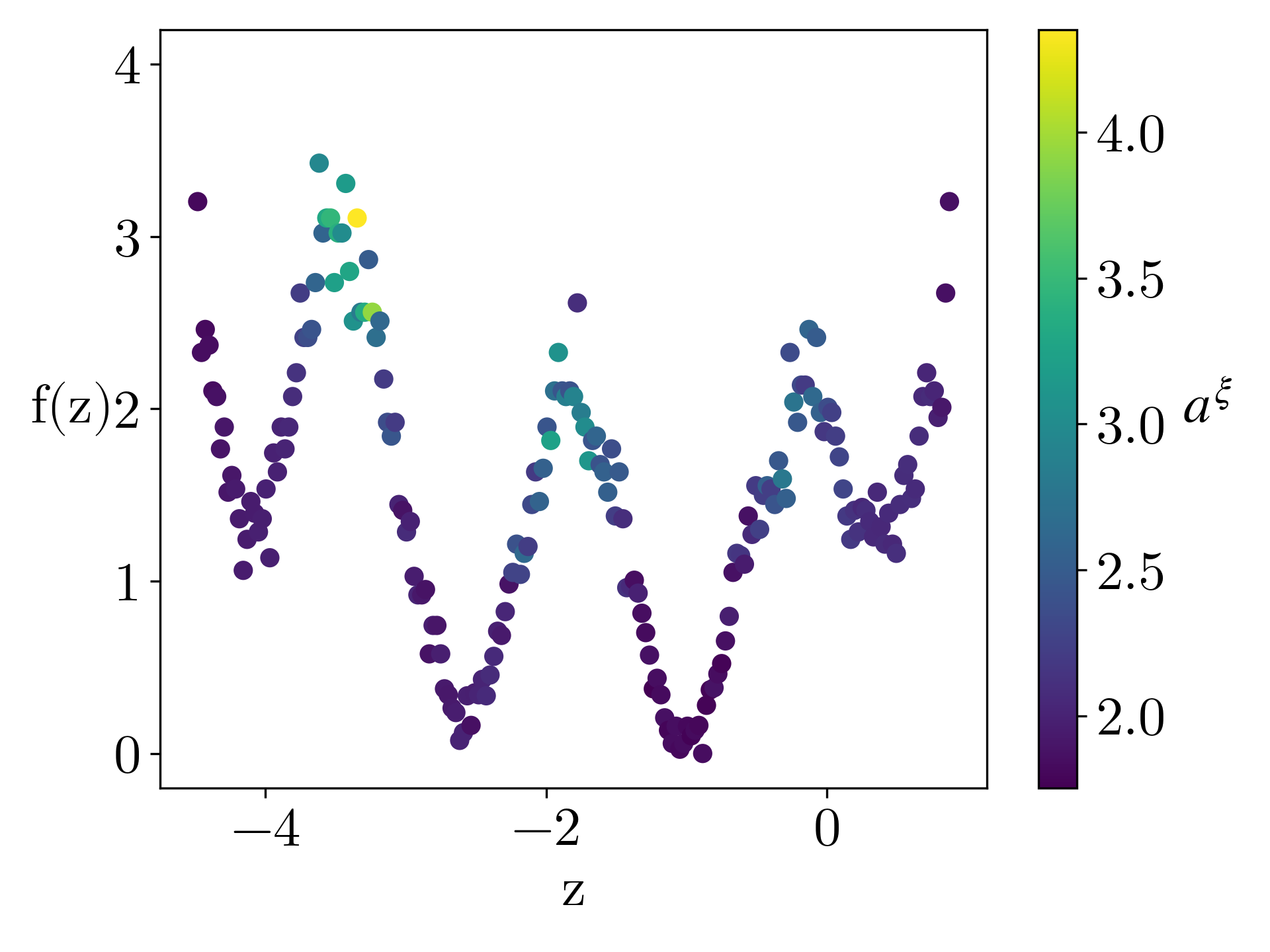}
		\caption{FES and diffusion, combined loss}
        \label{subfig:lem_res_fes1}
		\end{subfigure}
		\caption{ResNet-based learning of reaction coordinates for Lemon-slice potential. Timescales of the full space dynamics shown in blue. Timescales of the full Langevin equation~\eqref{eq:closed_form_sde_z} in RC space based on only VAMP loss in orange. Timescales of the full Langevin equation in RC space based on the combined loss in green, and timescales of a simple Langevin equation (with $\ba^\xi = \alpha \mathrm{Id}$) in RC space based on the combined loss in red. Membership analysis in the RC space based on the combined losses in (b). Free energy profiles in the RC spaces based on the VAMP loss and the combined loss in (c) and (d), respectively. The color scale corresponds to the effective diffusion field $\ba^\xi$ given by Eq.~\eqref{eq:effective_drift_diff}.}
        \label{fig:lemon_res}
	\end{figure}

Here we apply our methods using both the NF-based architecture and the ResNet-based one. For each architecture, we consider training based only on the VAMP loss or using both the VAMP and the constant-diffusion losses. The Lemon-slice potential is $2$-dimensional and we aim at learning a $1$-dimensional reaction coordinate space. Figure~\ref{fig:lemon_res} summarizes the result for the case of ResNet.

Figure~\ref{fig:lemon_res}(a) shows the timescales of the full space dynamics (blue dots), and compares them to the timescales of three different CG models, obtained from minimization of different losses and employing different types of dynamics: we consider RC spaces obtained by minimizing only the VAMP loss, or by minimizing the combined loss. We also consider CG dynamics using the full Langevin equation~\eqref{eq:closed_form_sde_z} (with state-dependent diffusion), or using only a simple Langevin equation (with constant diffusion $\ba^\xi \equiv \alpha \mathrm{Id}$). We observe that all of these CG models recover approximately the same relaxation timescales in agreement with the full space dynamics.

Moreover, a representative membership analysis based on PCCA+~\cite{roblitz2013fuzzy} method is visualized in Figure~\ref{subfig:lemon_pcca}, using the scatter plot of the samples in the original state space, with each sample colored according to the membership. We also show in the second row the free energy profile along the RC spaces obtained from the VAMP loss and the combined loss, respectively. The effective diffusion defined by Eq.~\eqref{eq:effective_drift_diff} is indicated by the color scale (computed as an average over one-dimensional bins). The results indicate that by using either the VAMP loss or the combined VAMP and constant-diffusion losses, the model can learn a reaction coordinate with consistent kinetics and correctly distinguish the four metastable minima.

The free energy plots in Figures~\ref{subfig:lem_res_fes} and~\ref{subfig:lem_res_fes1} also show that the reaction coordinates determined by both methods are nearly identical, with slightly higher energy barriers and larger diffusion values in the case of only VAMP loss. The effective diffusion fields obtained in this example illustrate that the goal of the constant-diffusion loss is to guide the network to find arbitrarily non-linear RCs such that a simple Langevin dynamics with predefined diffusion constant reproduce the kinetics. This does not imply that the effective diffusion field defined in Eq.~\eqref{eq:effective_drift_diff} becomes constant, as it does not influence properties of the resulting simple Langevin dynamics. In general, the diffusion field we get from the combined losses is not necessarily comparable to the diffusion field in the case of having only VAMP loss, as the coarse-graining function and RC space can be different. Another notable observation is that if we compute an average of diffusion field over all samples, for the case of having only VAMP loss, this yields $\bar{a}^\xi\approx2.33$ with relative standard deviation of $0.13$ over all training rounds. If we consider both losses, the result is $\bar{a}^\xi\approx2.02$ with relative standard deviation of $0.01$. Both values are close to the constant parameter $\alpha$ which was chosen a priori.‌

We repeat the experiment using the NF architecture and the results are reported in Appendix~\ref{app:lemon_nf}.

As explained in Section~\ref{subsec:alt_loss}, both losses can be defined as minimizing all the eigenvalues, or only the dominant eigenvalues. For this system, we find that we need to consider the losses corresponding to minimizing all the eigenvalues, or in other words, the Frobenius norm formulation~\eqref{eq:vamp_loss} and~\eqref{eq:con_diff_alt}. 

\subsection{NTL9}
\label{subsec:ntl9}
\begin{figure}[H]
		\centering
		\begin{subfigure}[c]{0.4\textwidth}
		\centering         	
		\includegraphics[width=\textwidth]{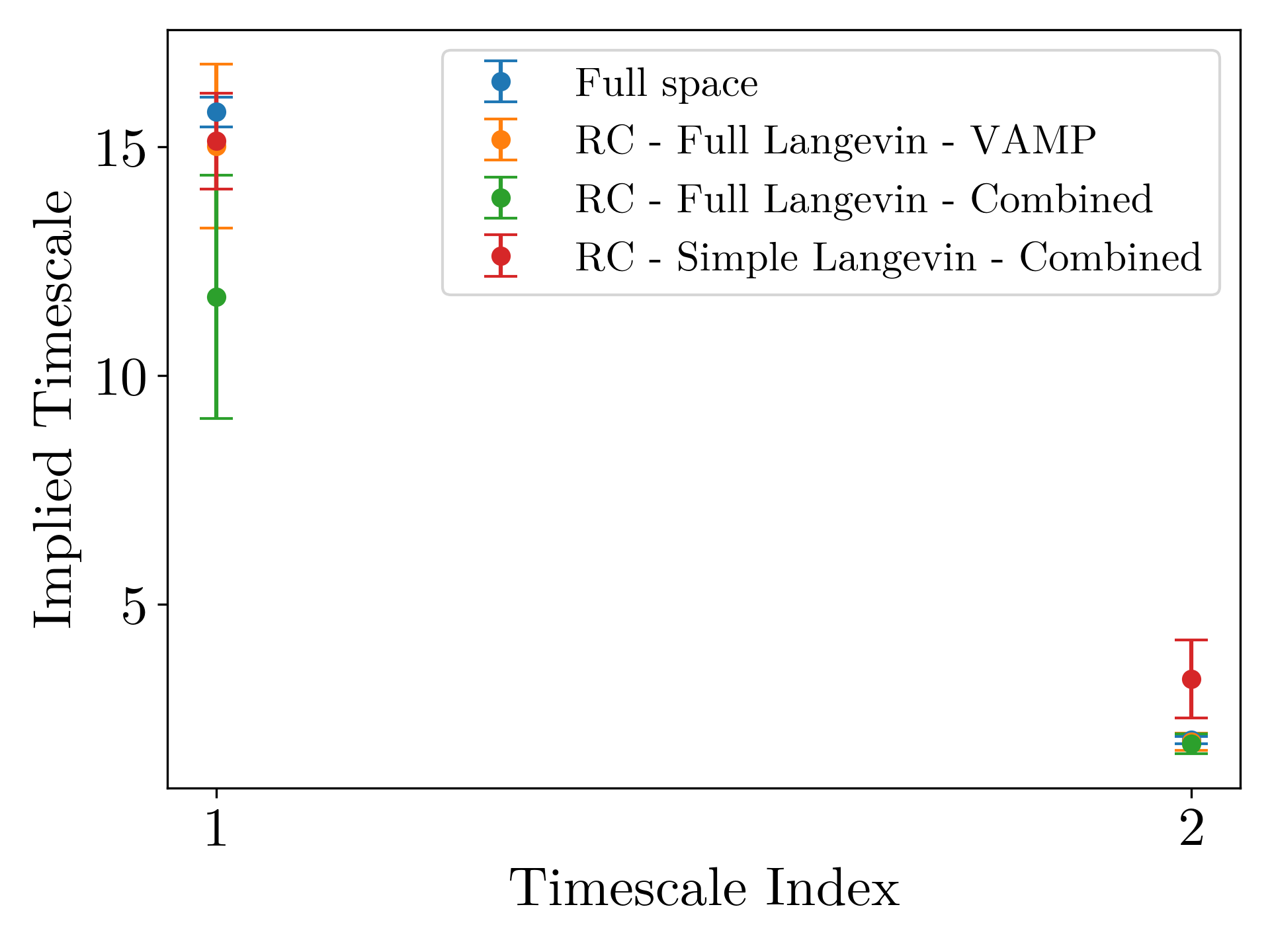}
		\caption{Timescales}
		\end{subfigure}
        \begin{subfigure}[c]{0.4\textwidth} 
			\centering         	
			\includegraphics[width=\textwidth]{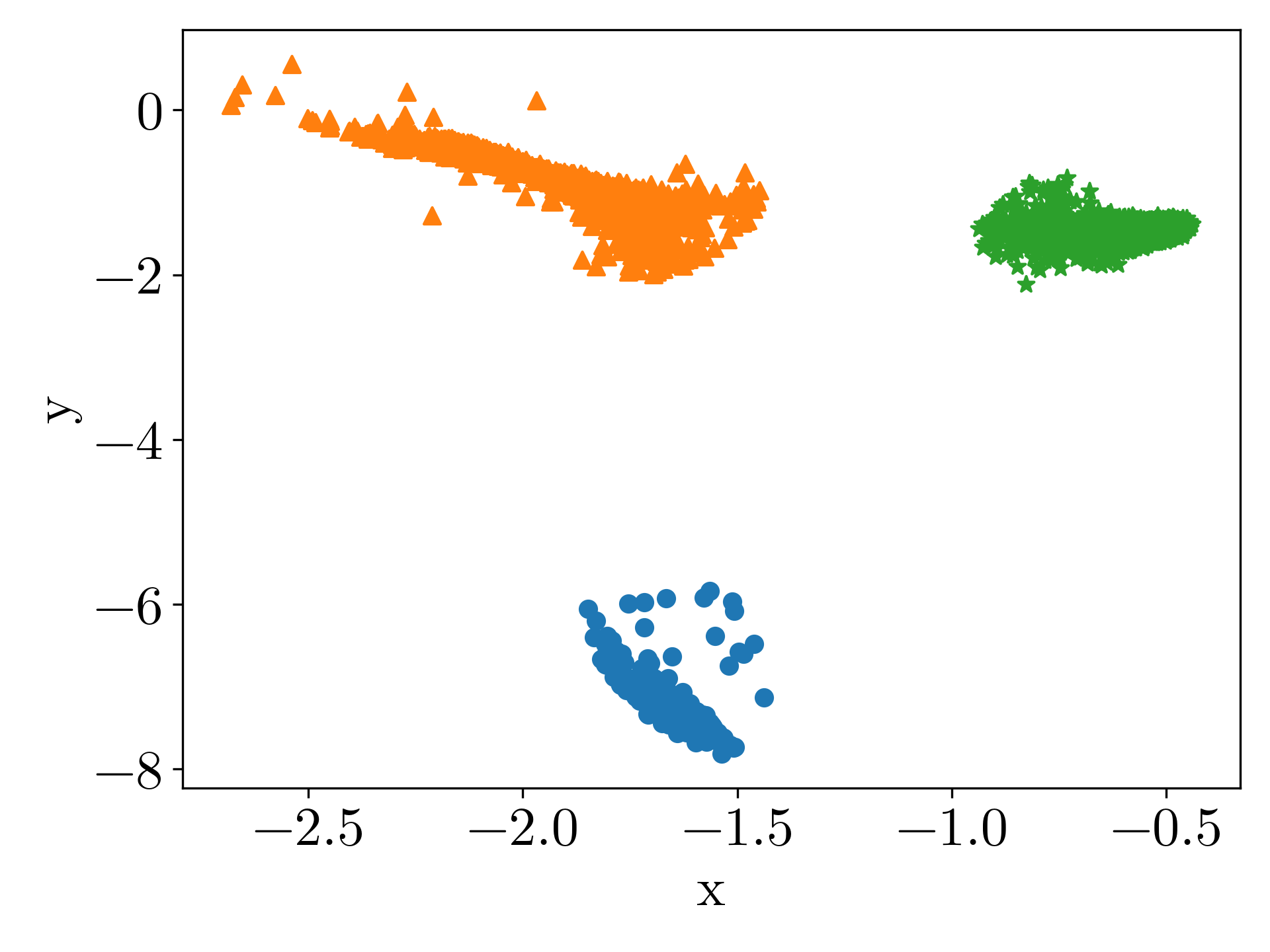}
			\caption{Membership}
            \label{fig:ntl9_res_resnet_mem}
		\end{subfigure}\\
        \begin{subfigure}[c]{0.4\textwidth}
		\centering         	
		\includegraphics[width=\textwidth]{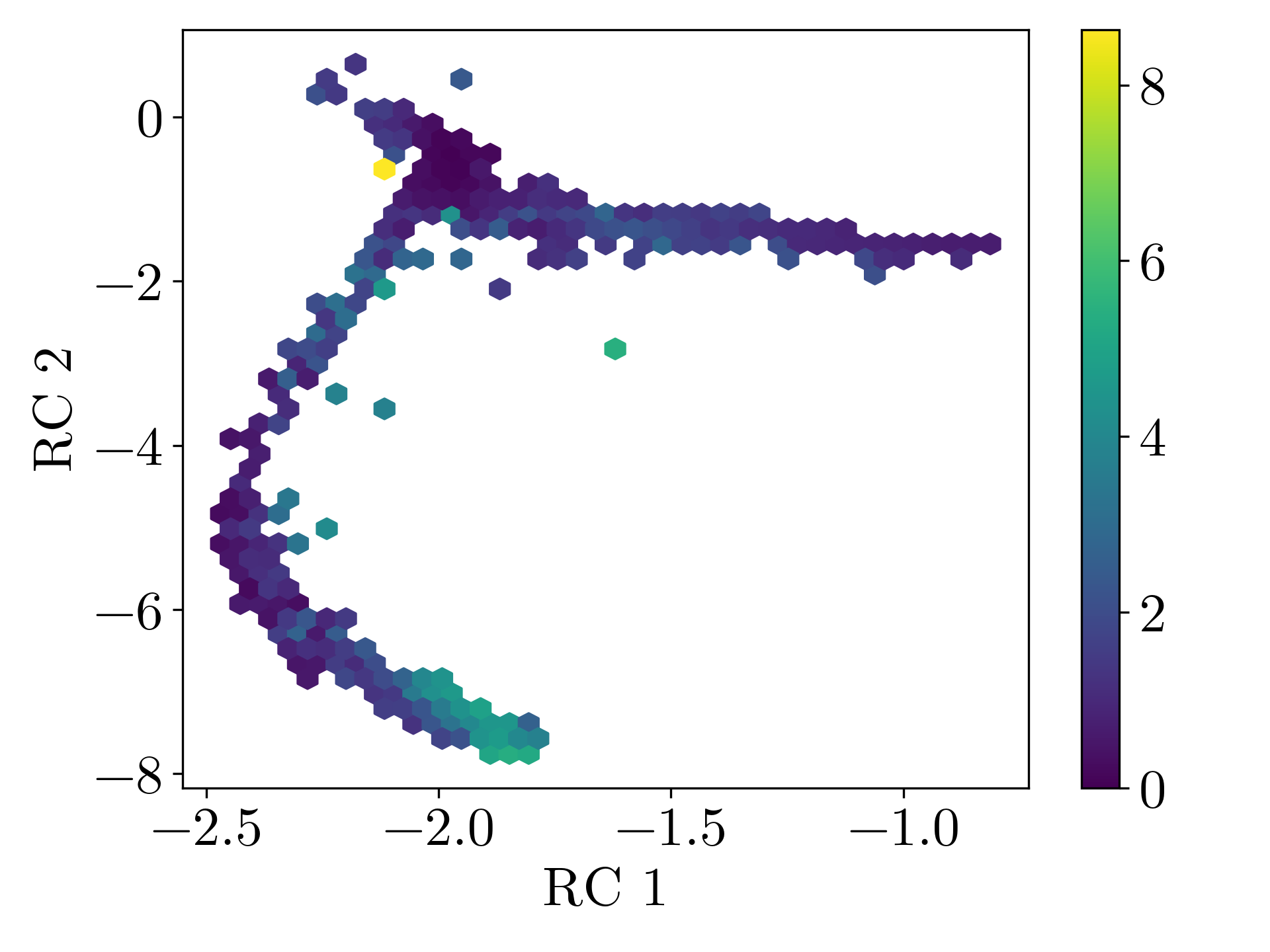}
		\caption{Diffusion field ($\ba^\xi_{11}$)}
	\end{subfigure}
        \begin{subfigure}[c]{0.4\textwidth}
		\centering         	
		\includegraphics[width=\textwidth]{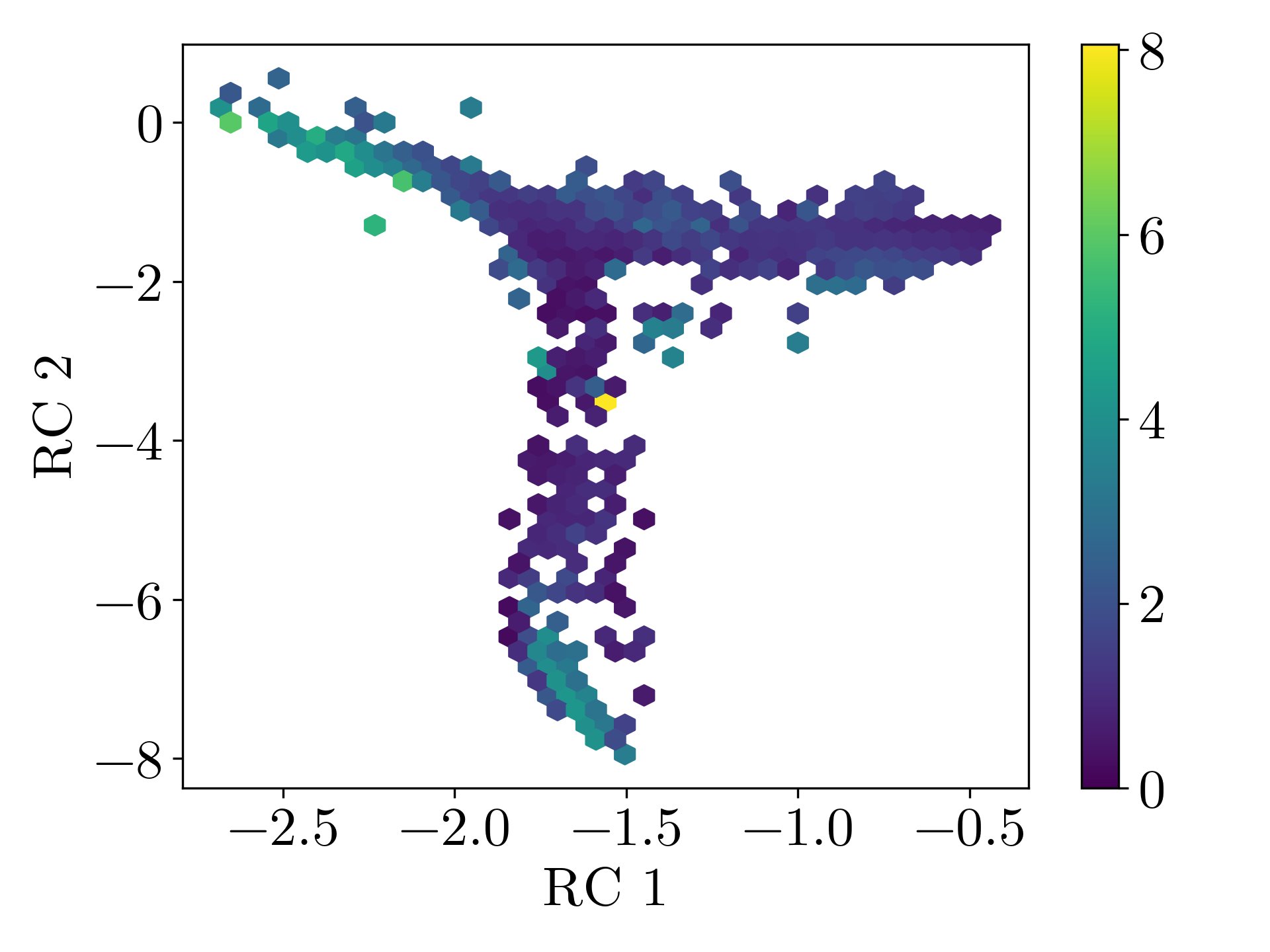}
		\caption{Diffusion field ($\ba^\xi_{11}$)}
	\end{subfigure}
		\caption{ResNet-based learning of reaction coordinates for NTL9. Timescales of the full space ($4$-dimensional feature space) in blue. Timescales of the full Langevin equation~\eqref{eq:closed_form_sde_z} in RC space based on only VAMP loss in orange. Timescales of the full Langevin equation in RC space based on the combined losses in green, and timescales of the simple Langevin equation (with $\ba^\xi = \alpha \mathrm{Id}$) in RC space based on the combined losses in red. Membership analysis in the RC space based on the combined losses in (b), first component of the effective diffusion in the RC space based on the VAMP loss and the combined one in (c) and (d), respectively.}
        \label{fig:ntl9_res_resnet}
	\end{figure}

Next, we analyze the NTL9 system and apply the method to learn a $2$-dimensional RC space, starting from $4$-dimensional TICA space. Figure~\ref{fig:ntl9_res_resnet} summarizes the results in case of using ResNet architecture. These results show that the model is able to learn a $2$-dimensional RC space in which the slow dynamics corresponding to the dominant time scales match those of the full-space dynamics.
	
\begin{figure}[H]
		\centering
       \raisebox{1.5cm}{\rotatebox{90}{VAMP}}
        \hfill
        \begin{subfigure}[b]{0.3\textwidth}
			\centering         	
			\includegraphics[width=0.8\textwidth]{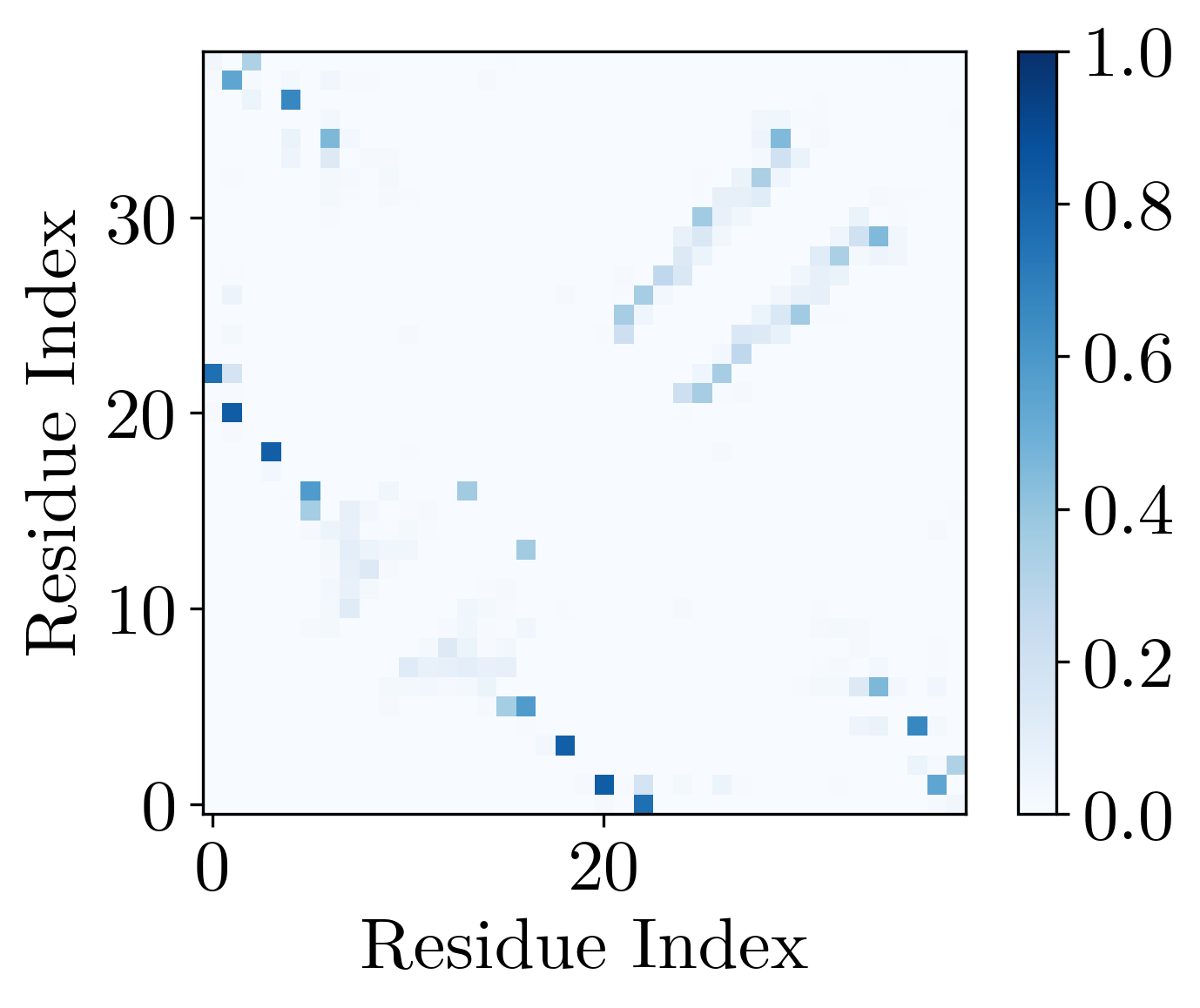}
			\caption{\shortstack{State $1$ (Misfolded)\\ RMSD$\approx 0.0114$}}
		\end{subfigure}
        \hfill
        \begin{subfigure}[b]{0.3\textwidth}
			\centering         	
			\includegraphics[width=0.8\textwidth]{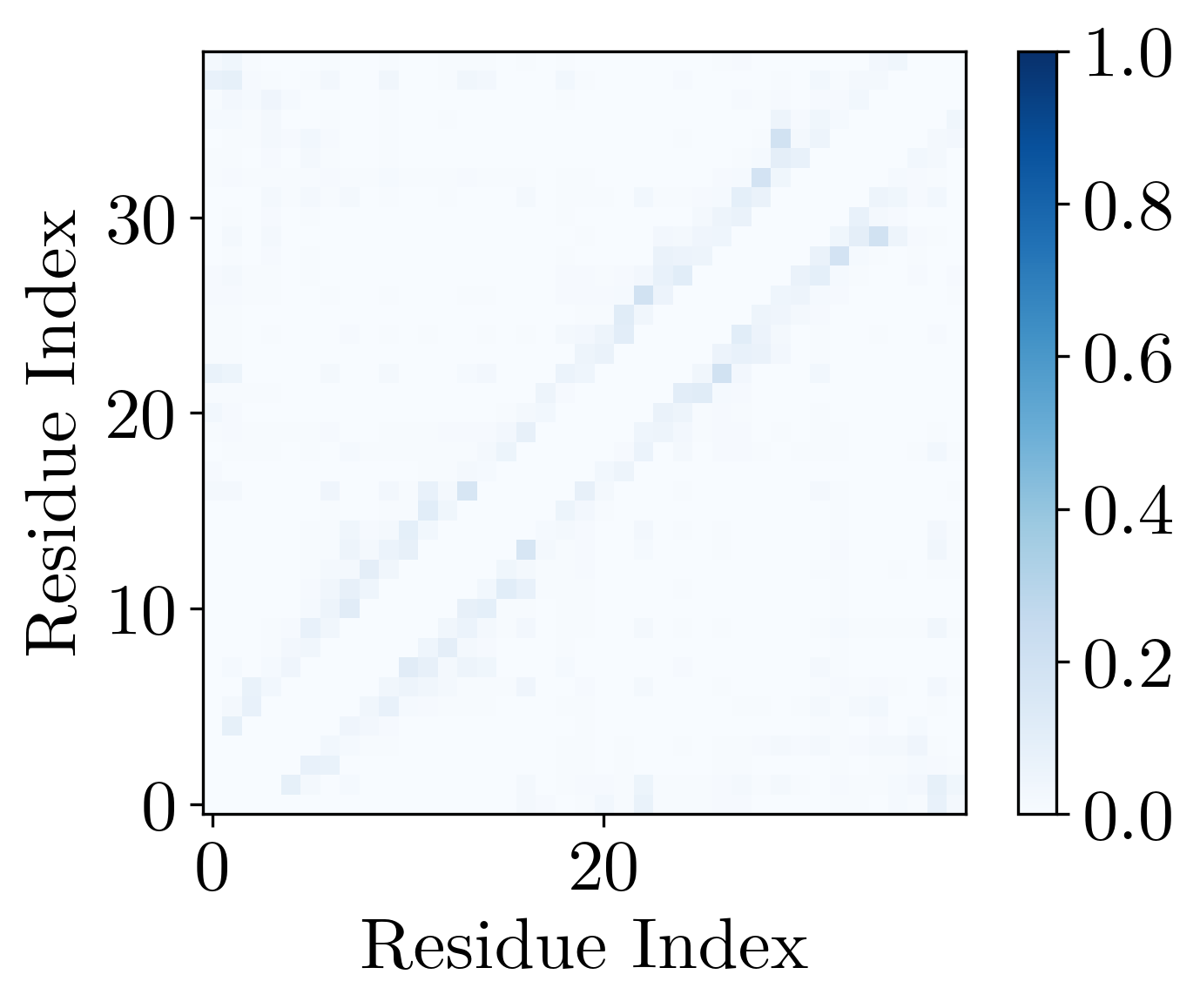}
			\caption{\shortstack{State $2$ (Unfolded)\\ RMSD$\approx 0.0018$}}
		\end{subfigure}
        \hfill
		\begin{subfigure}[b]{0.3\textwidth}
			\centering         	
			\includegraphics[width=0.8\textwidth]{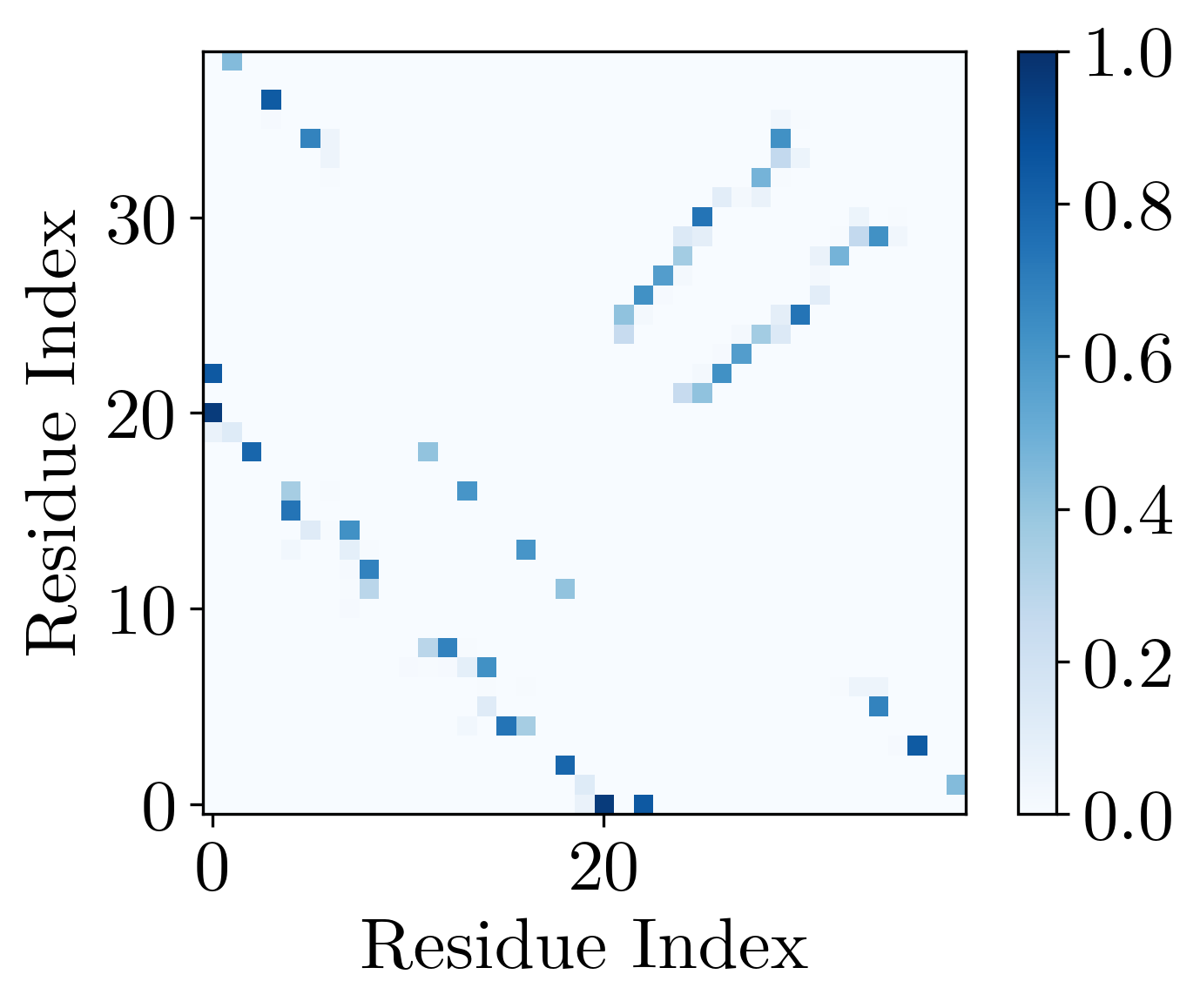}
			\caption{\shortstack{State $3$ (Folded)\\ RMSD$\approx 0.0007$}}
		\end{subfigure}\\
        \raisebox{0.5cm}{\rotatebox{90}{VAMP + Con. diff.}}
        \hfill
        \begin{subfigure}[b]{0.3\textwidth}
			\centering         	
			\includegraphics[width=0.8\textwidth]{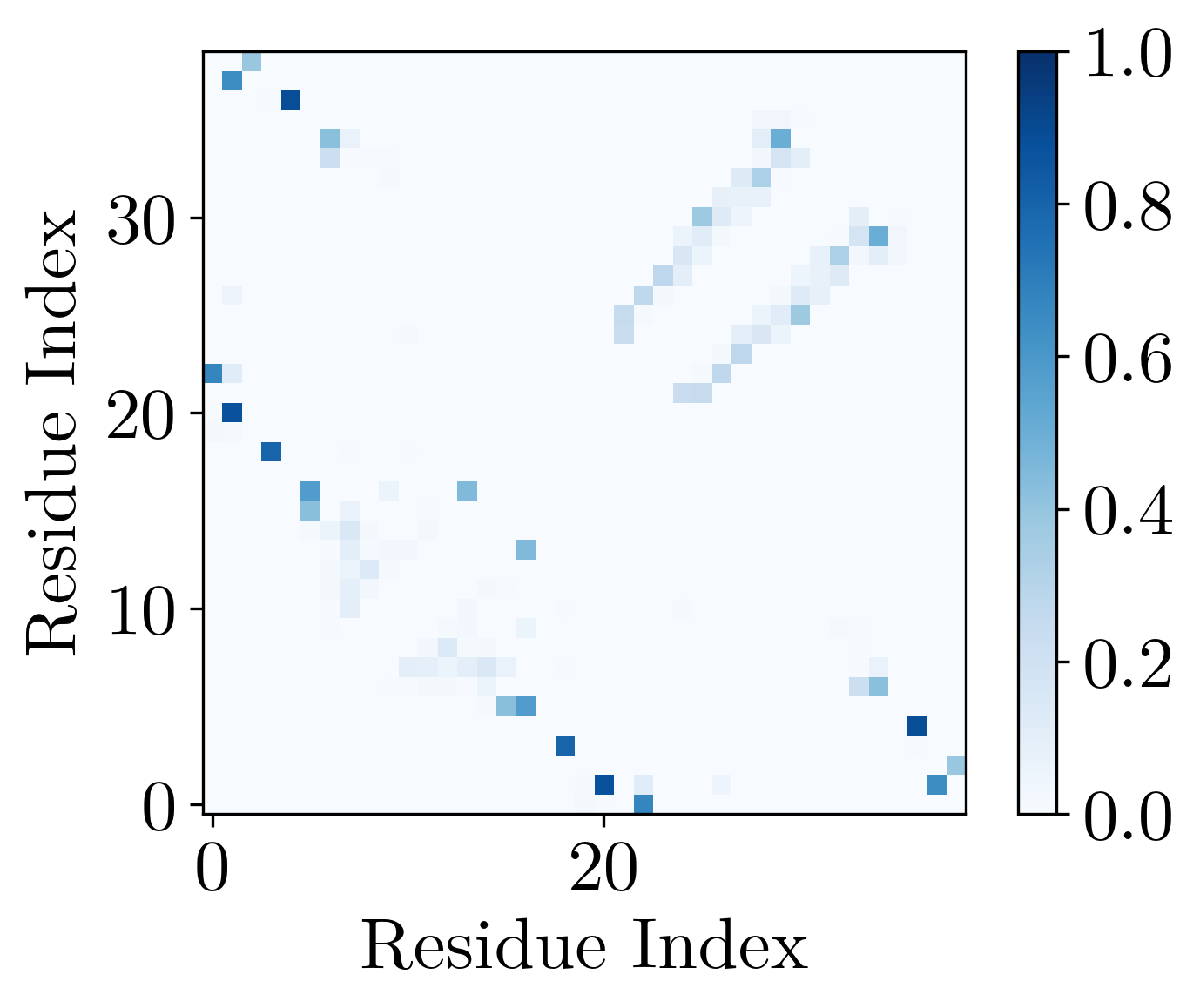}
			\caption{\shortstack{State $1$ (Misfolded)\\ RMSD$\approx 0.009$}}
		\end{subfigure}
        \hfill
        \begin{subfigure}[b]{0.3\textwidth}
			\centering         	
			\includegraphics[width=0.8\textwidth]{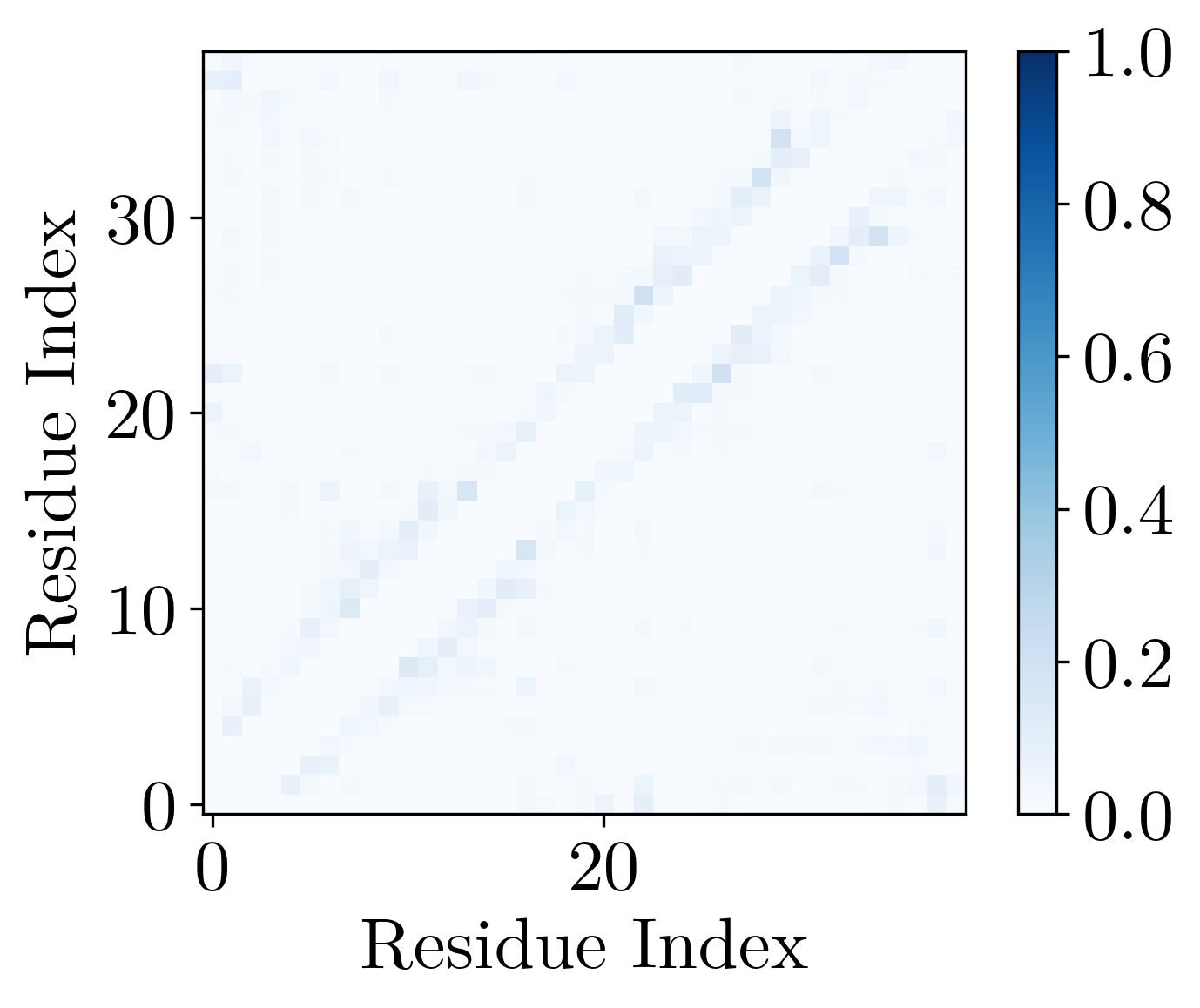}
			\caption{\shortstack{State $2$ (Unfolded)\\ RMSD$\approx 0.0019$}}
		\end{subfigure}
        \hfill
		\begin{subfigure}[b]{0.3\textwidth}
			\centering         	
			\includegraphics[width=0.8\textwidth]{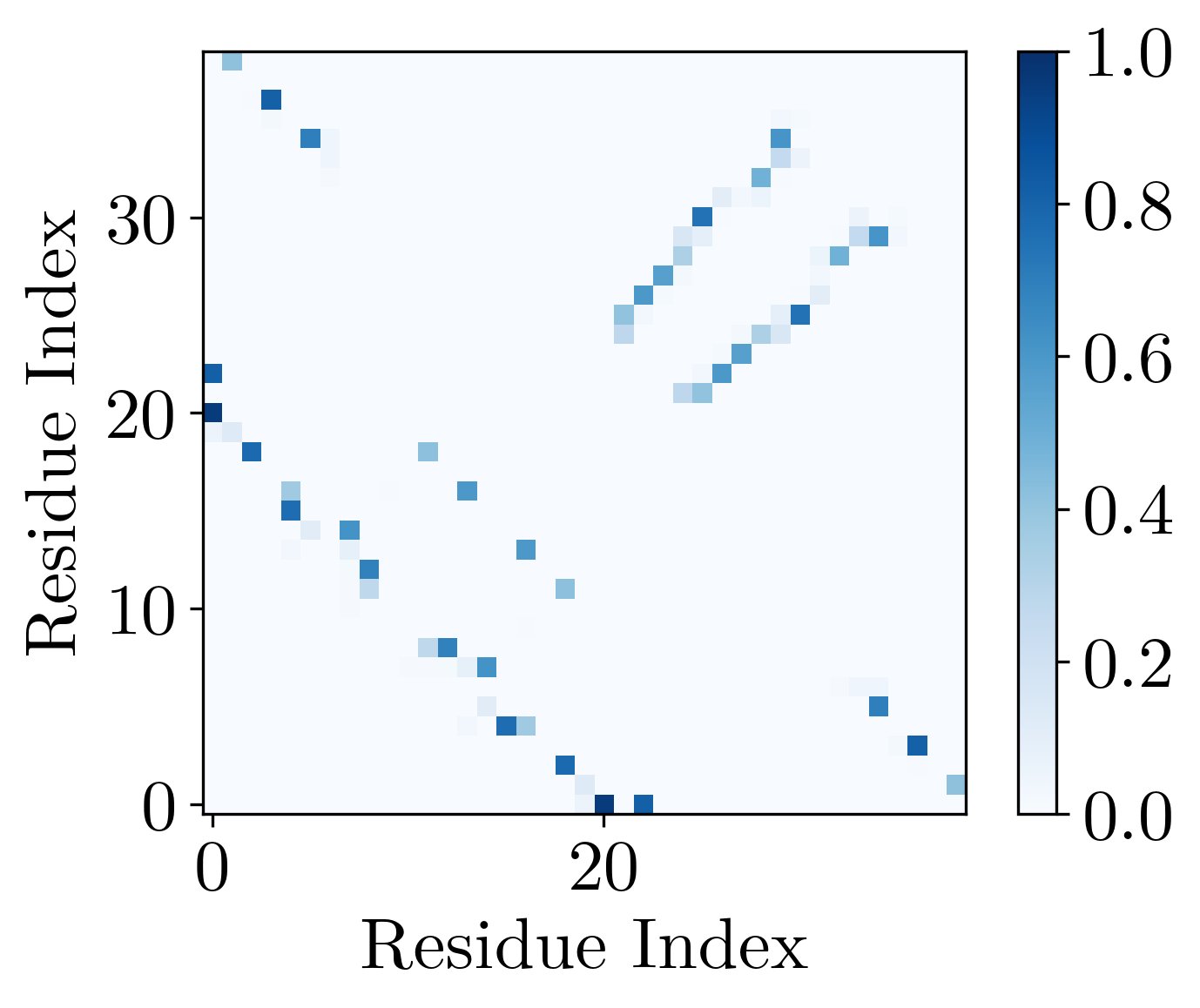}
			\caption{\shortstack{State $3$ (Folded)\\ RMSD$\approx 0.0008$}}
		\end{subfigure}\\
        \raisebox{0.1cm}{\rotatebox{90}{\shortstack{VAMP + Con. diff. \\ (Constant diffusion)}}}
        \hspace{-0.2cm}
        \begin{subfigure}[b]{0.3\textwidth}
			\centering         	
			\includegraphics[width=0.8\textwidth]{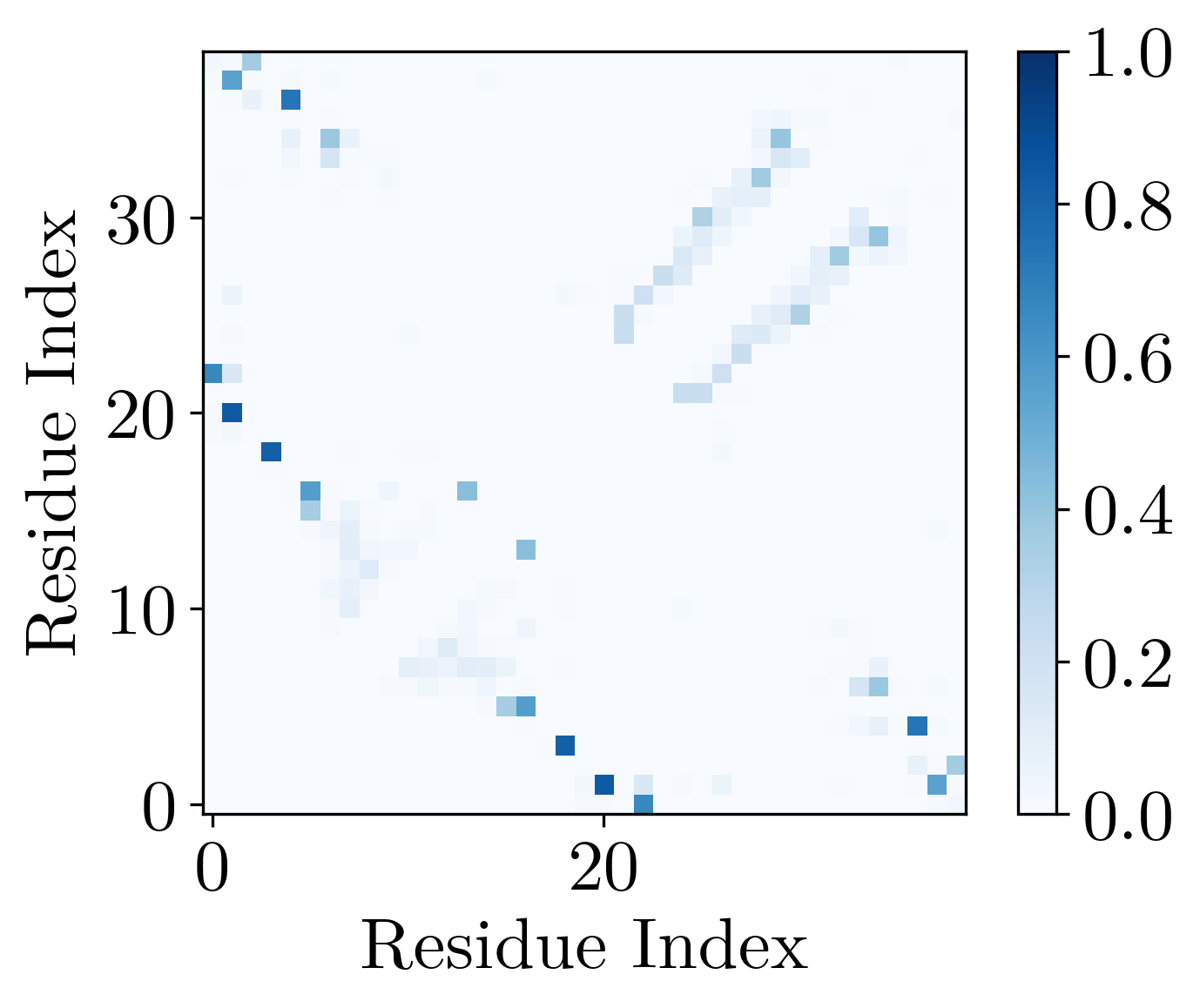}
			\caption{\shortstack{State $1$ (Misfolded)\\ RMSD$\approx 0.0099 $}}
		\end{subfigure}
        \hfill
        \begin{subfigure}[b]{0.3\textwidth}
			\centering         	
			\includegraphics[width=0.8\textwidth]{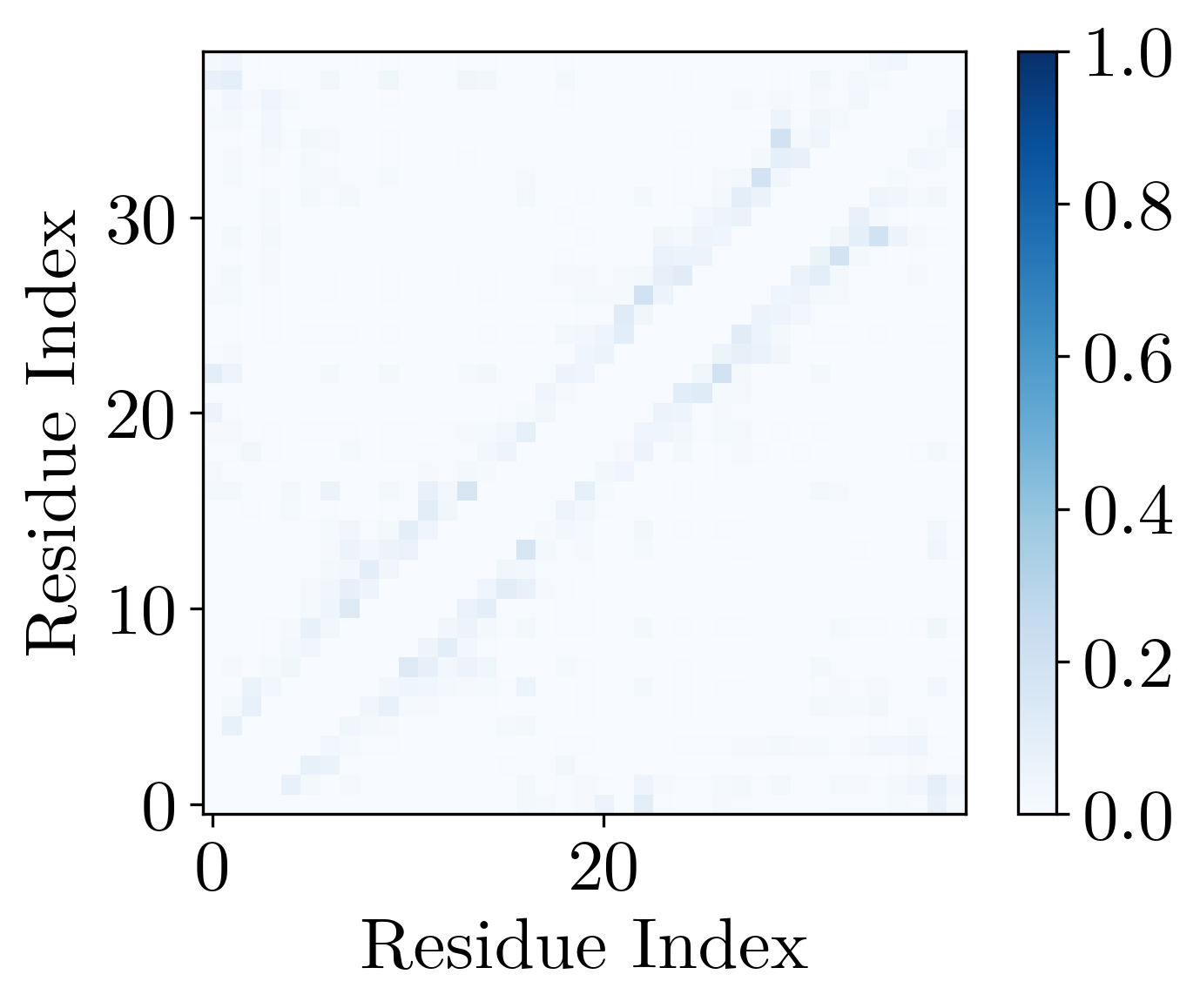}
			\caption{\shortstack{State $2$ (Unfolded)\\ RMSD$\approx 0.0018 $}}
		\end{subfigure}
        \hfill
		\begin{subfigure}[b]{0.3\textwidth}
			\centering         	
			\includegraphics[width=0.8\textwidth]{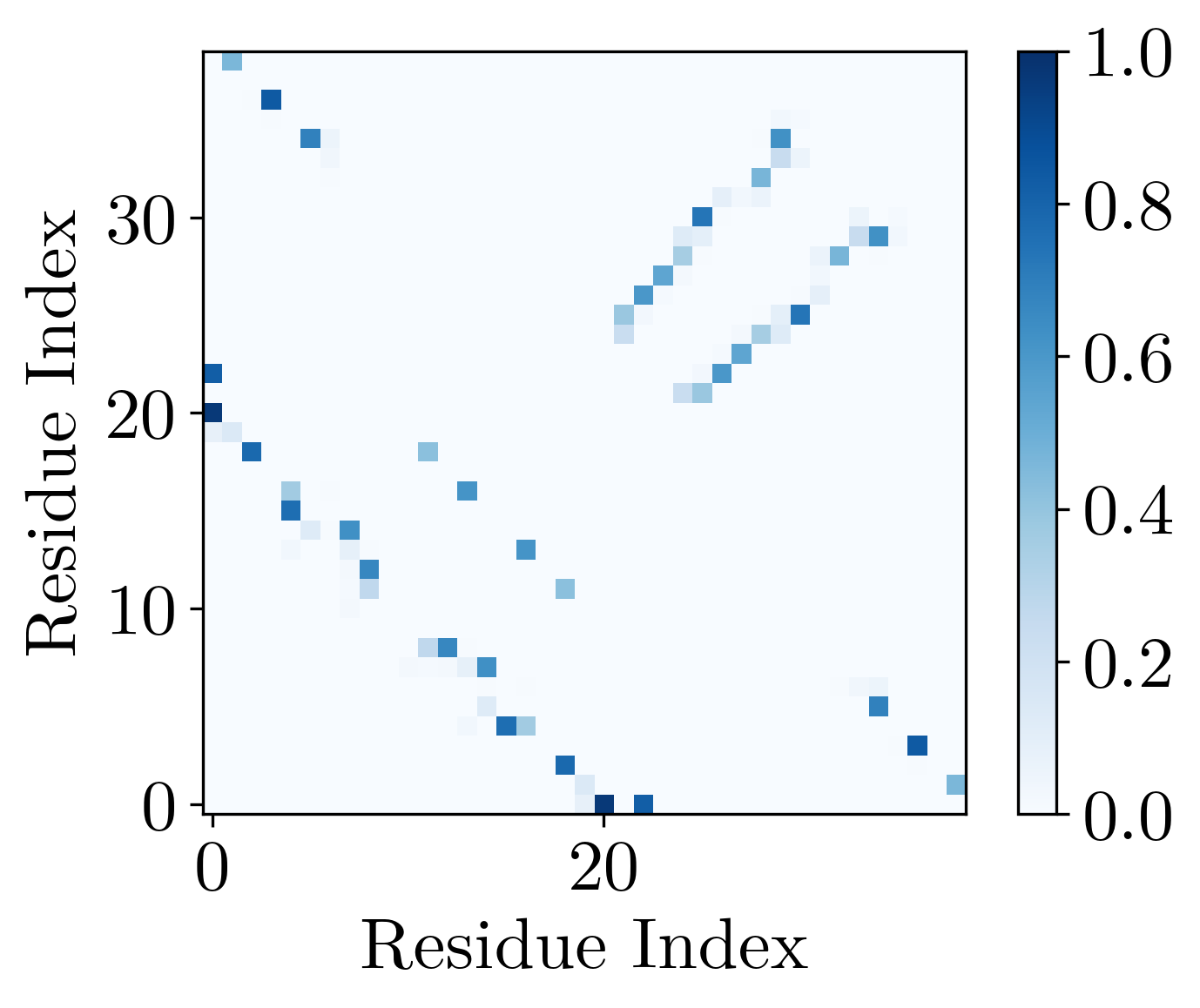}
			\caption{\shortstack{State $3$ (Folded)\\ RMSD$\approx 0.0008 $}}
		\end{subfigure}
		\caption{Contact map analysis for NTL9 based on ResNet architecture. The first row shows the classification based on reaction coordinates in case of only VAMP loss. The second row uses the RCs obtained by using both losses, but we still compute timescales and PCCA states for the full CG dynamics including state-dependent diffusion. The third row corresponds to the same RCs with both losses in place, but timescales and PCCA states are computed for the simple Langevin dynamics. A cutoff threshold of 3 angstrom is applied.}
        \label{fig:ntl9_str_pcca}
	\end{figure}

The learned RC space is visualized in Figure~\ref{fig:ntl9_res_resnet_mem} together with the membership analysis based on PCCA into three metastable states. The learned RC space still closely resembles the first two TICA coordinates, which are the common choice of RCs for the NTL9 system in the literature, see e.g. Ref.~\cite{sprink_accurate_2026}. To verify the physical meaning of these states, we provide a contact map analysis, separately for each PCCA state, and also for each of the two losses, in Figure~\ref{fig:ntl9_str_pcca}. These contact maps confirm that the geometric integrity of the main metastable states (folded, unfolded, misfolded) is preserved in the learned RC space. As the visualized contact maps correspond to a single representative training run, we also verify the robustness of these results. We generate the contact maps for each run, align the state indices across runs, and compute the pairwise root-mean-square deviation (RMSD) over all unique non-local residue pairs ($\vert{}i - j\vert{} > 2$). For each state, we report the mean of this pairwise RMSD across all run pairs, with lower values indicating stronger reproducibility.

We also show the first component of the diffusion matrix for both cases for one of the representative training round. The effective diffusion is again quite large in transition regions for the combined loss. The key observation though is that the combined loss actually deforms the RC space such that a simple Langevin dynamics can reproduce the timescales. The average of the diffusion field over all sample points for VAMP loss only is $\bar{a}^\xi\approx0.98\frac{{nm}^2}{ps}$ with relative standard deviation of $0.48$. That becomes $\bar{a}^\xi\approx2.25 \frac{{nm}^2}{ps}$ with relative standard deviation of $0.47$ when the constant-diffusion loss is used. For NTL9, the results are obtained using the alternative formulation of losses by only taking into account the dominant eigenvalues. We repeat the experiment with the NF architecture and report the results in Appendix~\ref{app:ntl9}.
 
\subsection{Deca Alanine Peptide}
\begin{figure}[H]
		\centering     		
            \includegraphics[width=0.5\textwidth]{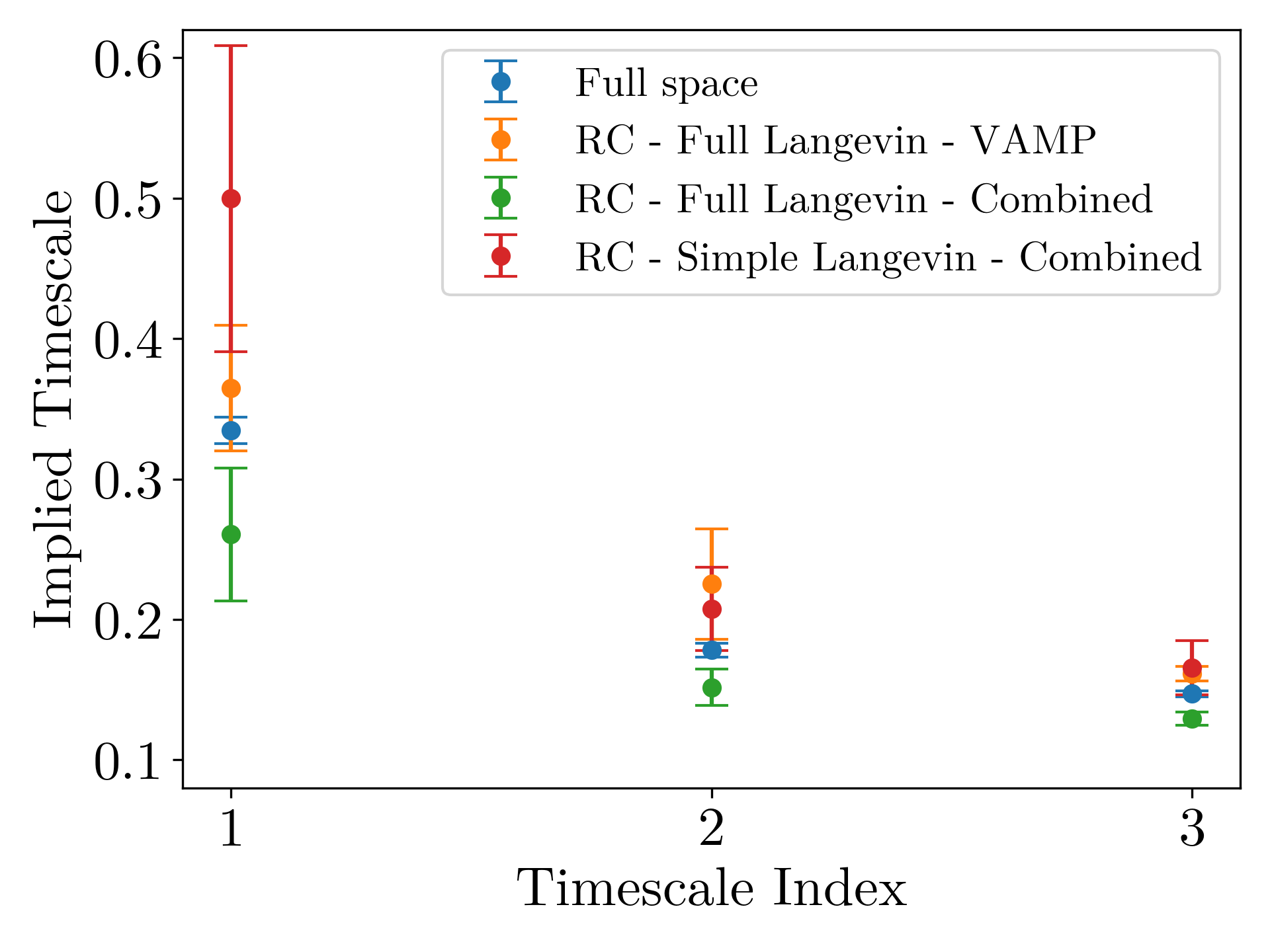}
		\caption{Timescales of deca alanine in case of ResNet-based learning of reaction coordinates computed via gEDMD. Timescales of the full space ($18$-dimensional feature space) in blue. Timescales of the full Langevin equation~\eqref{eq:closed_form_sde_z} in RC space based on only VAMP loss in orange. Timescales of the full Langevin equation in RC space based on the combined losses in green, and timescales of the simple Langevin equation (with $\ba^\xi = \alpha \mathrm{Id}$) in RC space based on the combined losses in red.}
        \label{fig:deca_res_res}
	\end{figure}

Last, we apply the method to the deca alanine system. Here we employ the ResNet architecture to learn a $4$-dimensional RC space starting from all 18 backbone dihedral angles. Although deca alanine is only a peptide, this presents a more challenging test case than NTL9 as no a priori dimension reduction is applied. Figure~\ref{fig:deca_res_res} shows the timescales using the VAMP loss versus the combined VAMP and constant-diffusion loss. The results show that both losses succeed in compressing the $18$-dimensional feature space into $4$-dimensional RC space while retaining the slow timescales. The combined loss leads to an RC space which allows for a simple Langevin dynamics which is in fact slightly slower than the original dynamics, but it preserves the ratios of the original timescales. 
\label{subsec:deca}

\begin{figure}[H]
		\centering
       \raisebox{1.5cm}{\rotatebox{90}{VAMP}}
        \hfill
        \begin{subfigure}[b]{0.22\textwidth}
			\centering         	
			\includegraphics[width=0.8\textwidth]{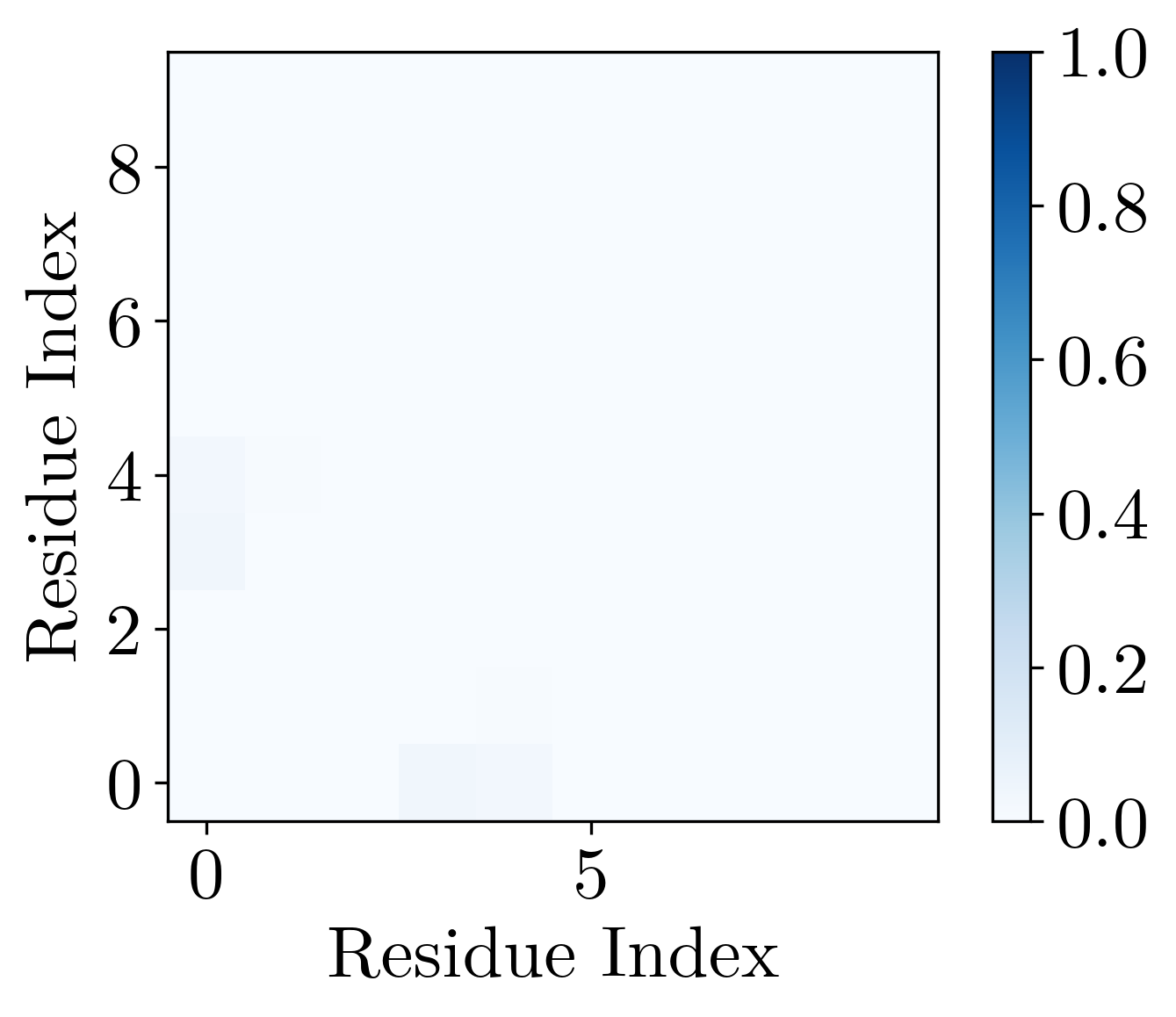}
			\caption{\shortstack{Unfolded \\ RMSD$\approx 0.0719$}}
		\end{subfigure}
        \hfill
        \begin{subfigure}[b]{0.22\textwidth}
			\centering         	
			\includegraphics[width=0.8\textwidth]{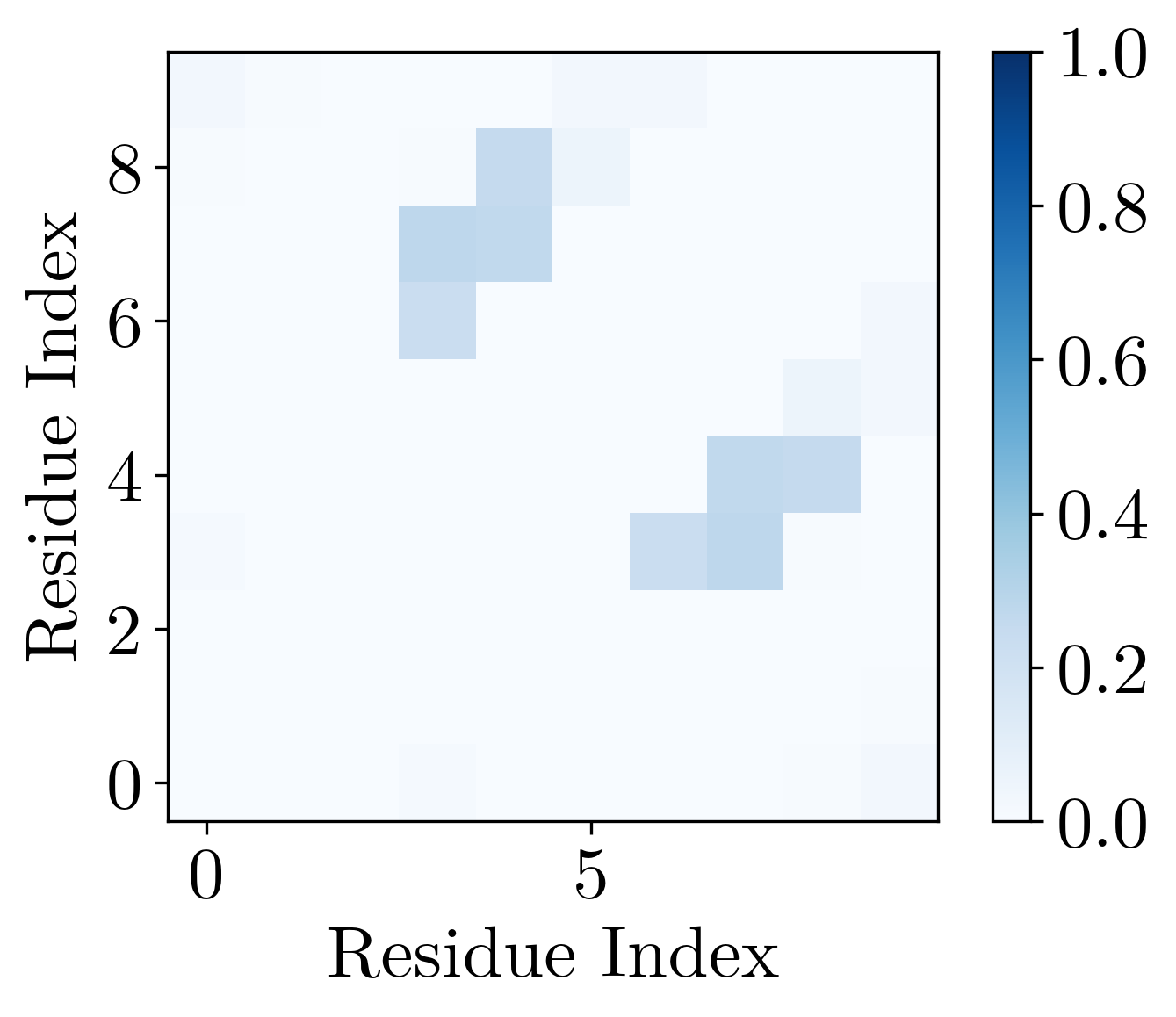}
			\caption{\shortstack{Partially folded\\ RMSD$\approx 0.0795$}}
		\end{subfigure}
        \hfill
        \begin{subfigure}[b]{0.22\textwidth}
			\centering         	
			\includegraphics[width=0.8\textwidth]{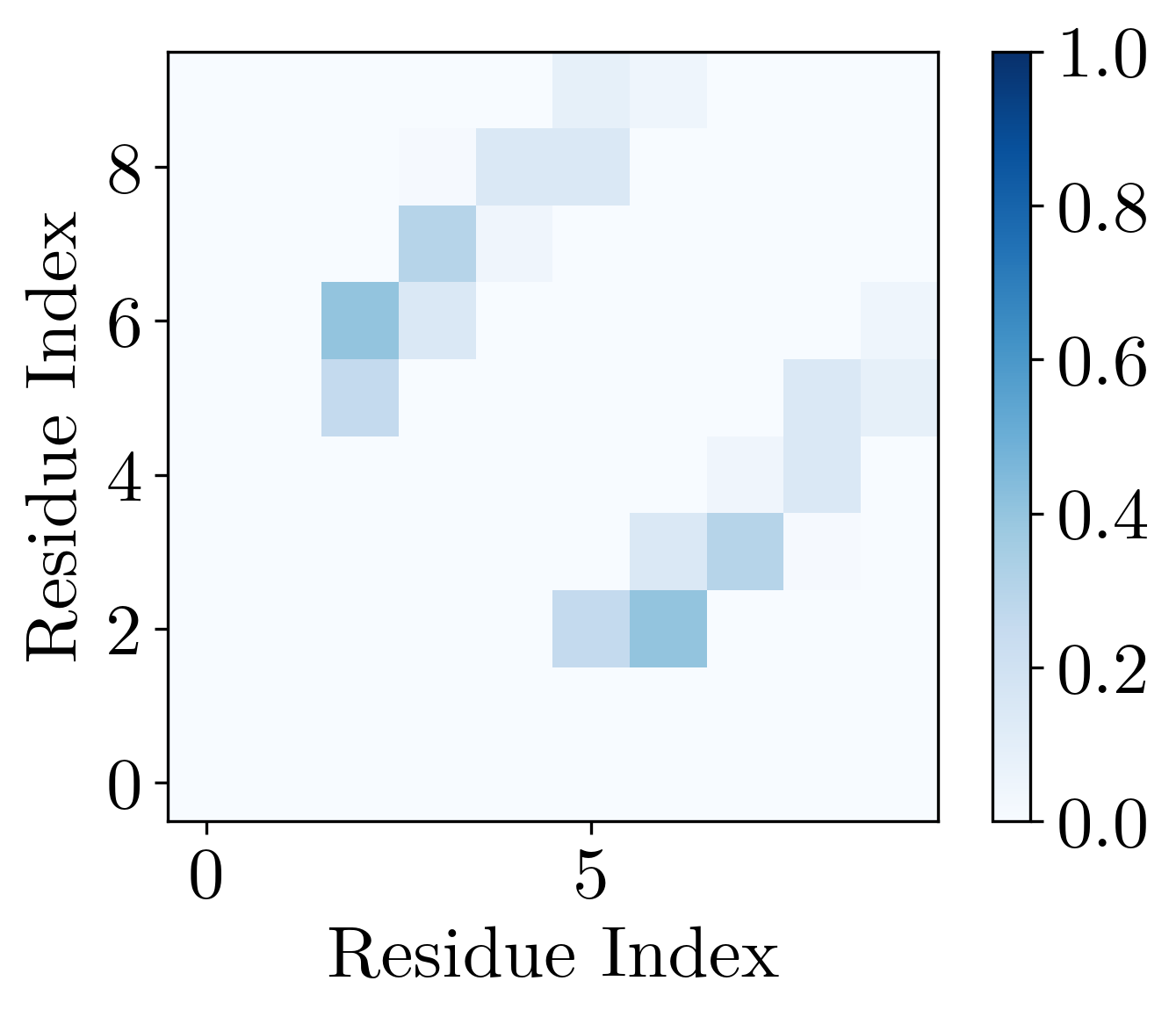}
			\caption{\shortstack{Partially folded\\ RMSD$\approx 0.0473$}}
		\end{subfigure}
        \hfill
        \begin{subfigure}[b]{0.22\textwidth}
			\centering         	
			\includegraphics[width=0.8\textwidth]{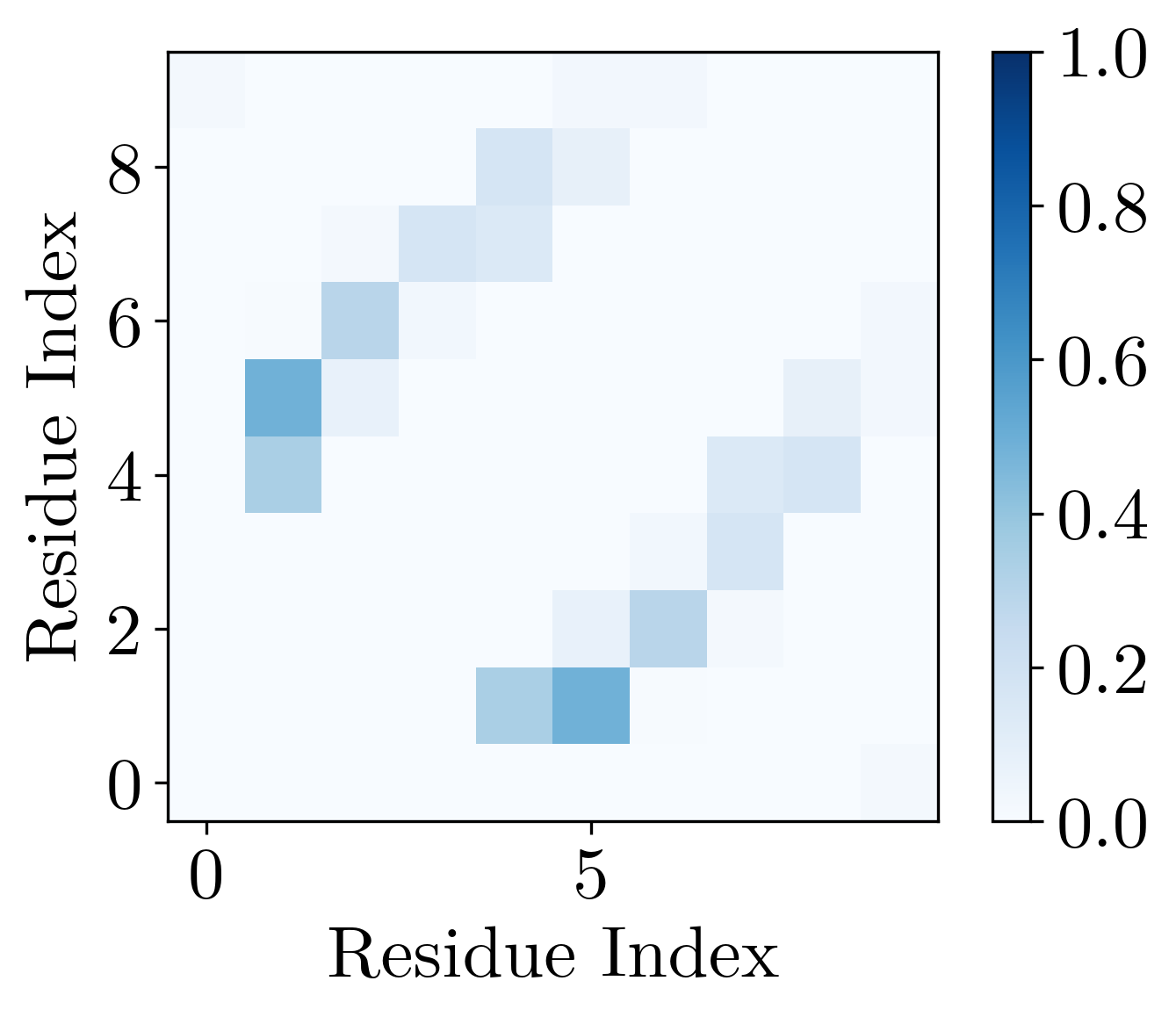}
			\caption{\shortstack{Folded\\ RMSD$\approx 0.0527$}}
		\end{subfigure}\\
        \raisebox{0.5cm}{\rotatebox{90}{VAMP + Con. diff.}}
        \hfill
        \begin{subfigure}[b]{0.22\textwidth}
			\centering         	
			\includegraphics[width=0.8\textwidth]{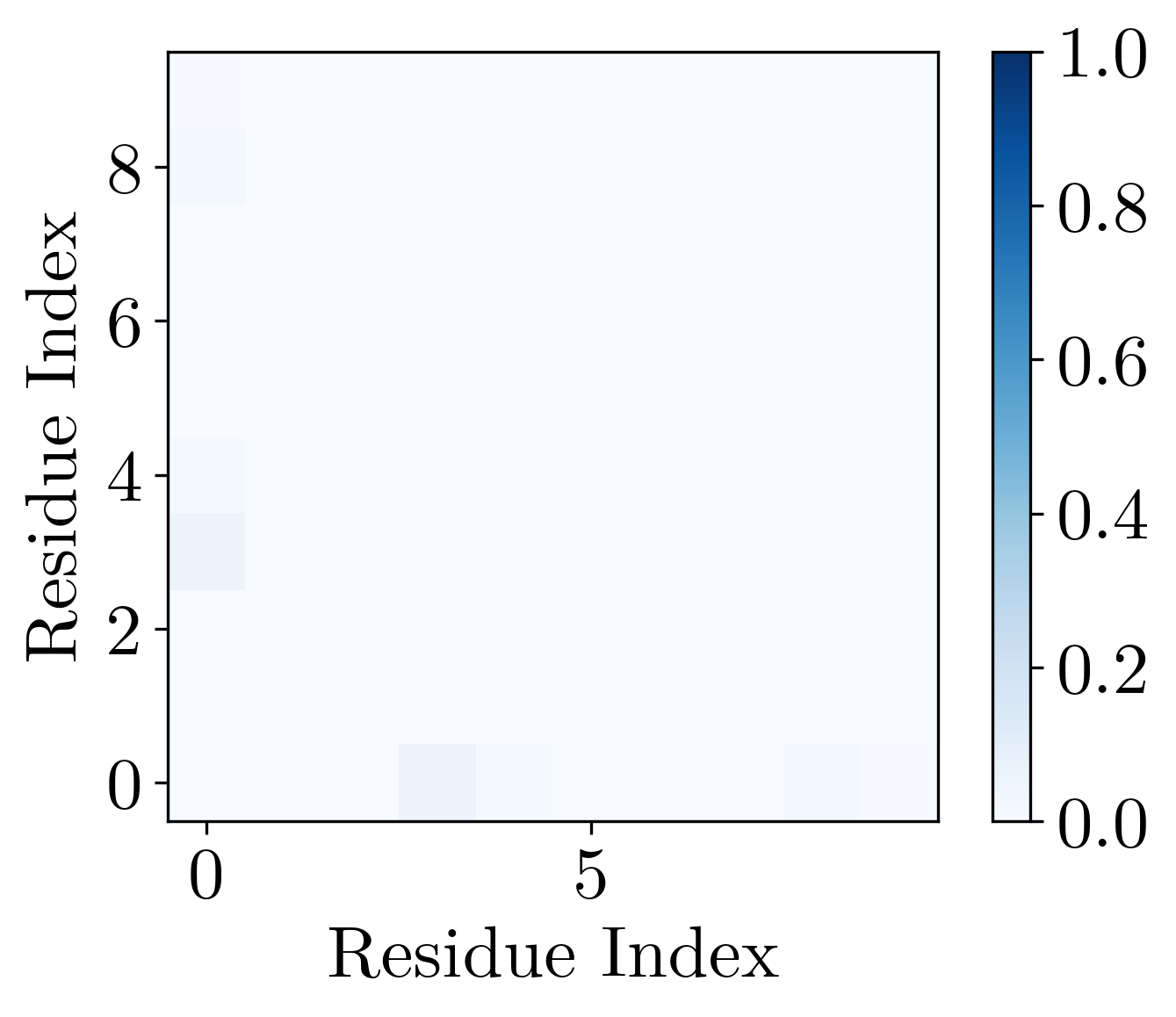}
			\caption{\shortstack{Unfolded\\ RMSD$\approx 0.0032$}}
		\end{subfigure}
        \hfill
        \begin{subfigure}[b]{0.22\textwidth}
			\centering         	
			\includegraphics[width=0.8\textwidth]{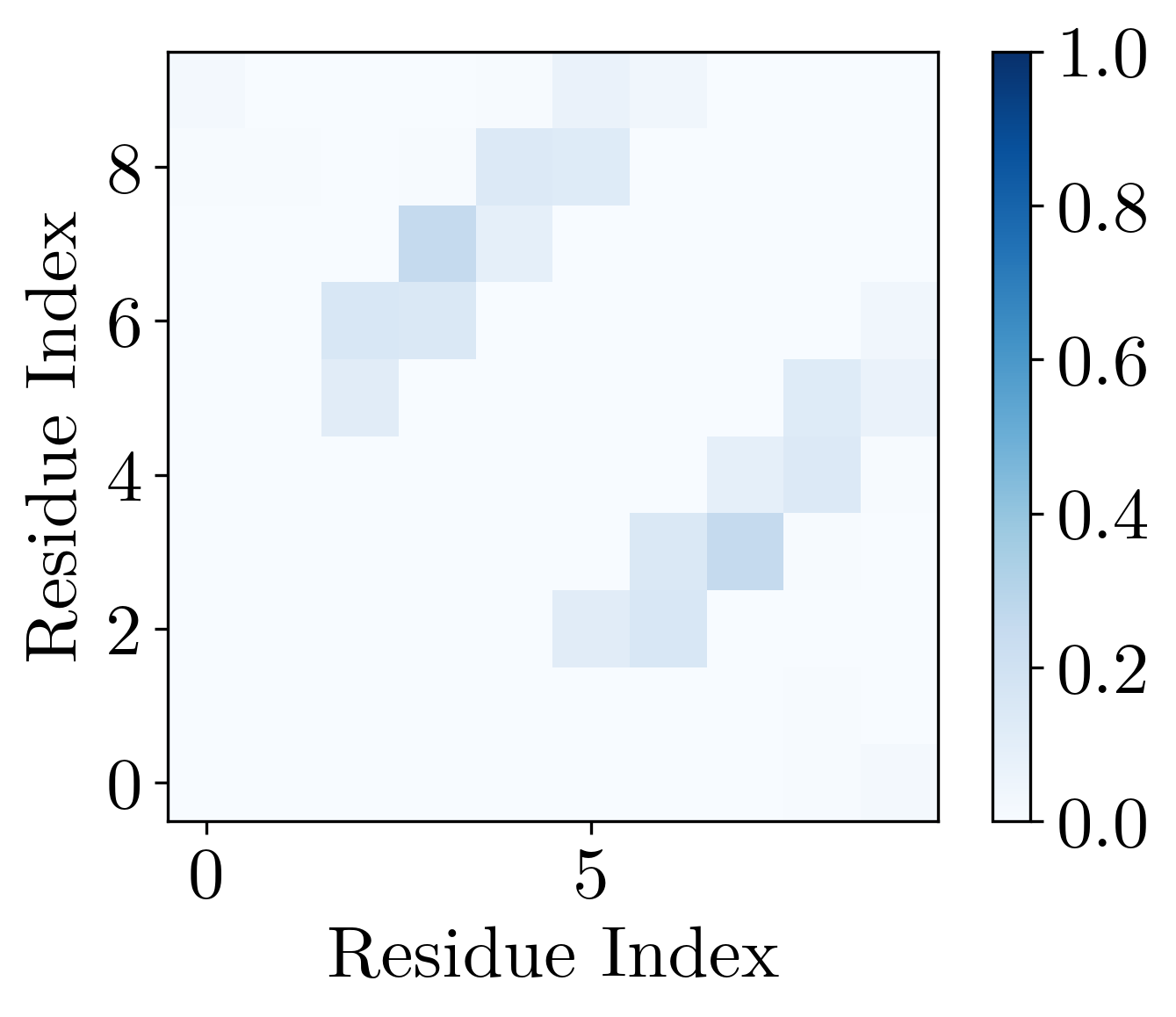}
			\caption{\shortstack{Partially folded\\ RMSD$\approx 0.0743$}}
		\end{subfigure}
        \hfill
        \begin{subfigure}[b]{0.22\textwidth}
			\centering         	
			\includegraphics[width=0.8\textwidth]{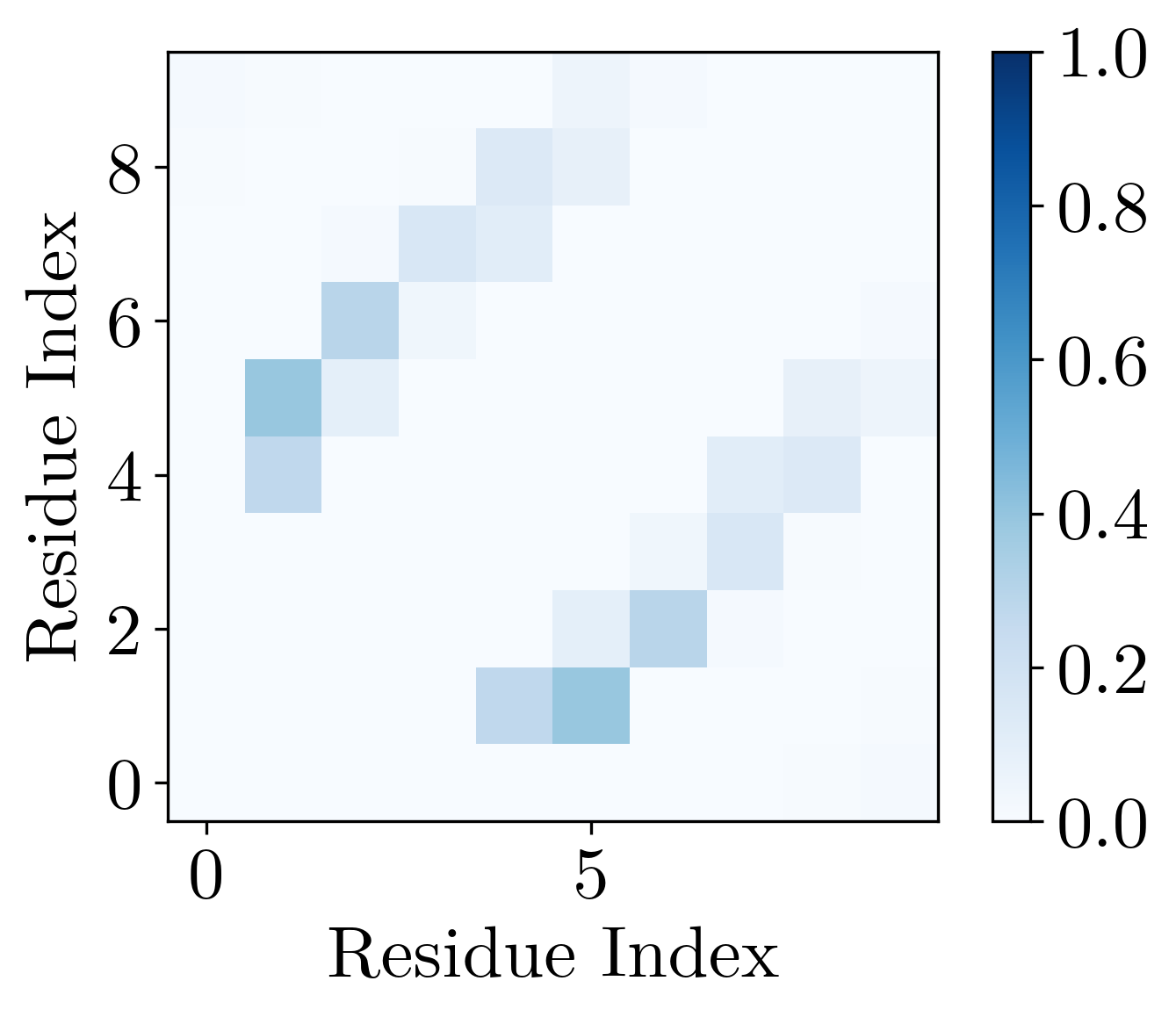}
			\caption{\shortstack{Partially folded\\ RMSD$\approx 0.0641$}}
		\end{subfigure}
        \hfill
        \begin{subfigure}[b]{0.22\textwidth}
			\centering         	
			\includegraphics[width=0.8\textwidth]{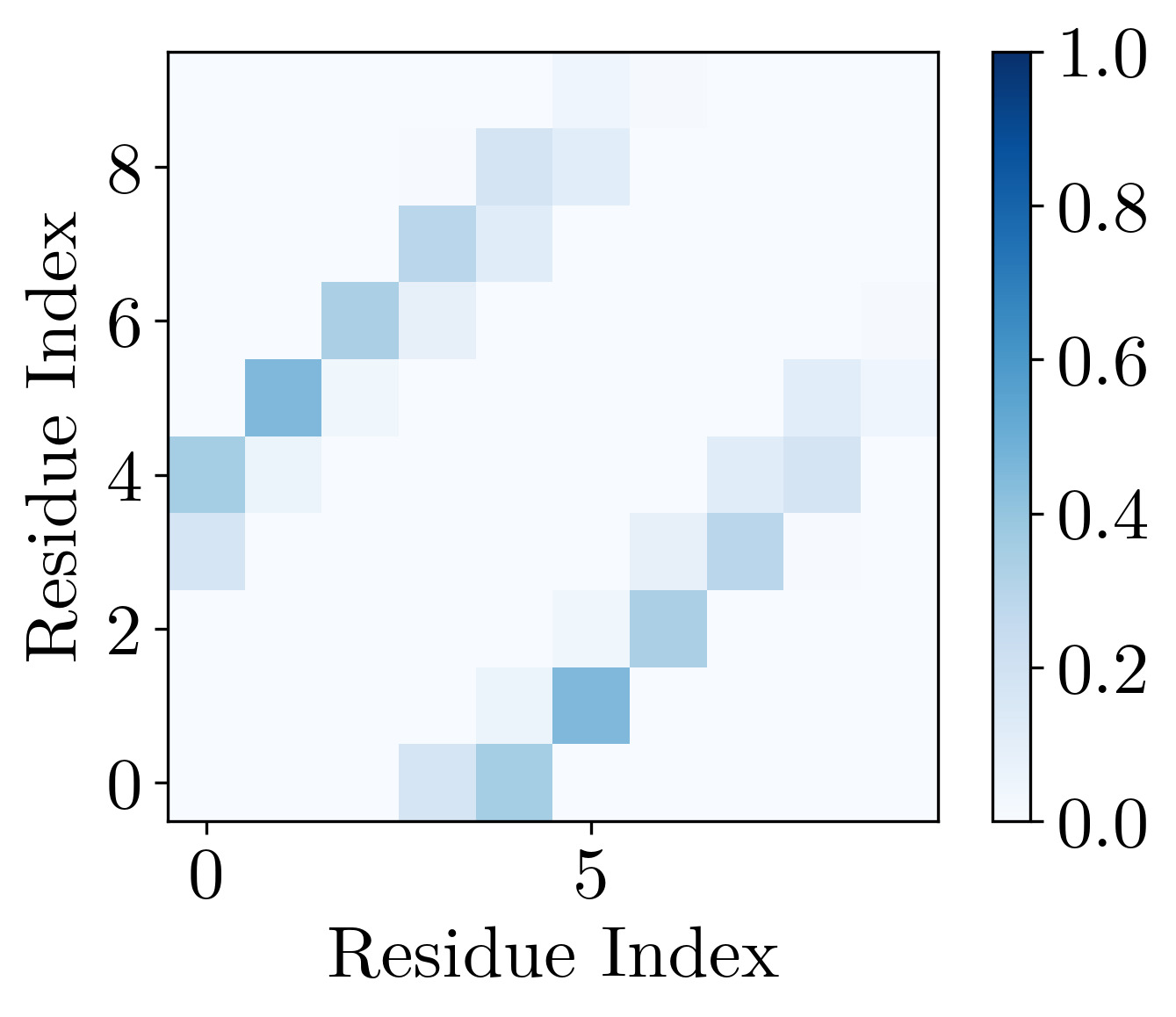}
			\caption{\shortstack{Folded\\ RMSD$\approx 0.0648$}}
		\end{subfigure}\\
        \raisebox{0.1cm}{\rotatebox{90}{\shortstack{VAMP + Con. diff. \\ (Constant diffusion)}}}
        \hspace{-0.4cm}
        \begin{subfigure}[b]{0.22\textwidth}
			\centering         	
			\includegraphics[width=0.8\textwidth]{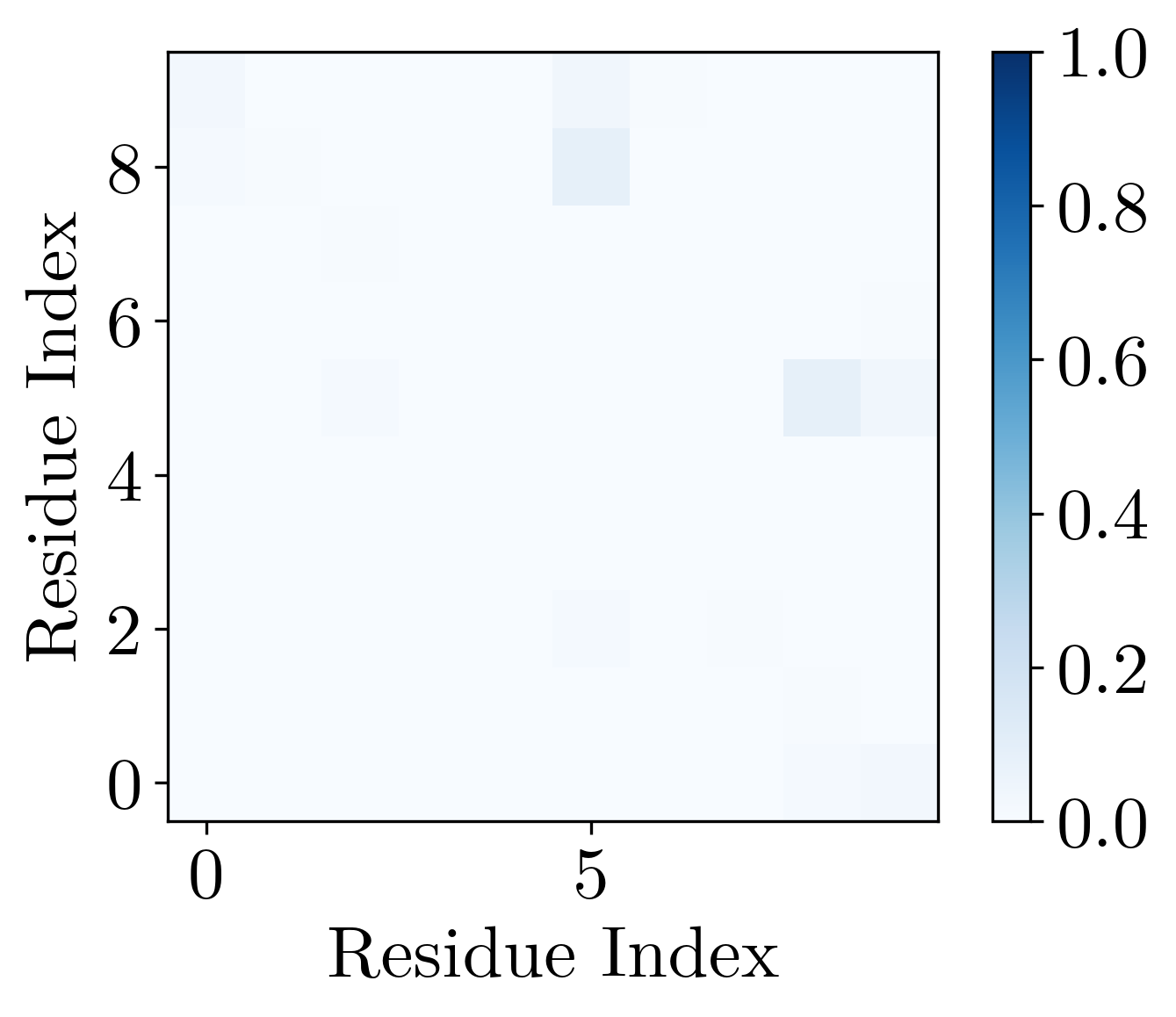}
			\caption{\shortstack{Unfolded\\ RMSD$\approx 0.0140$}}
		\end{subfigure}
        \hfill
        \begin{subfigure}[b]{0.22\textwidth}
			\centering         	
			\includegraphics[width=0.8\textwidth]{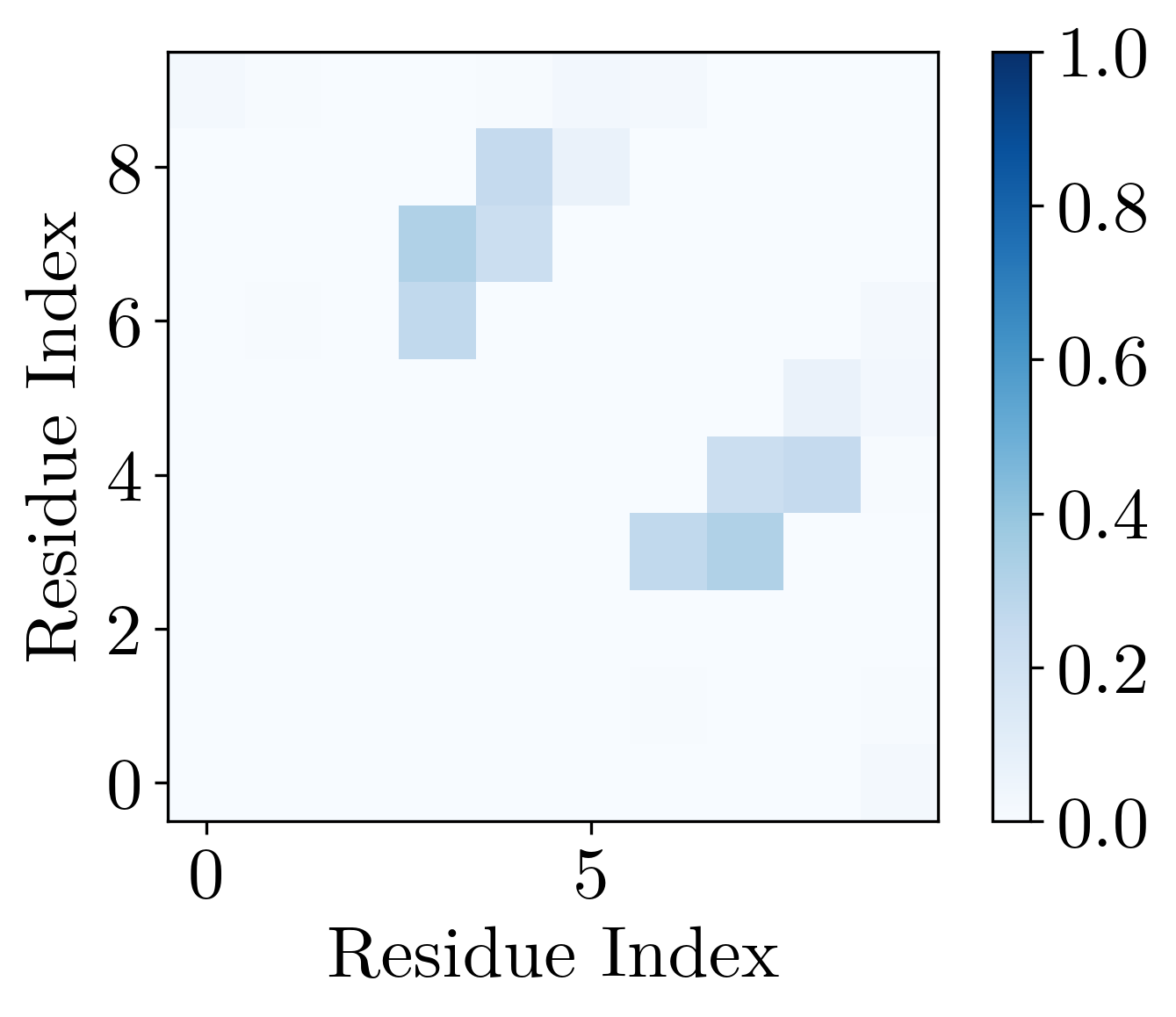}
			\caption{\shortstack{Partially folded\\ RMSD$\approx 0.0733$}}
		\end{subfigure}
        \hfill
        \begin{subfigure}[b]{0.22\textwidth}
			\centering         	
			\includegraphics[width=0.8\textwidth]{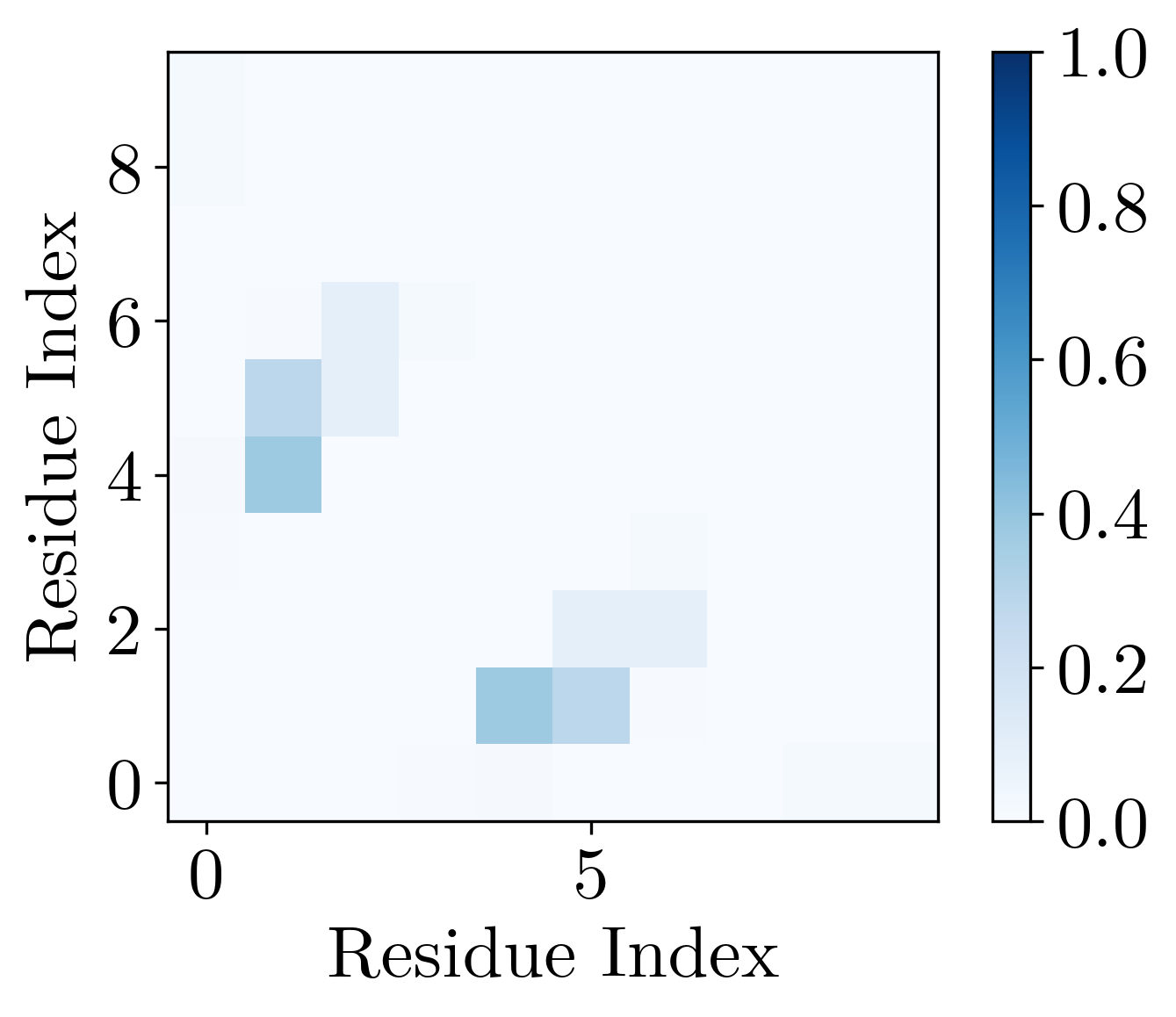}
			\caption{\shortstack{Partially folded\\ RMSD$\approx 0.0741 $}}
		\end{subfigure}
        \hfill
        \begin{subfigure}[b]{0.22\textwidth}
			\centering         	
			\includegraphics[width=0.8\textwidth]{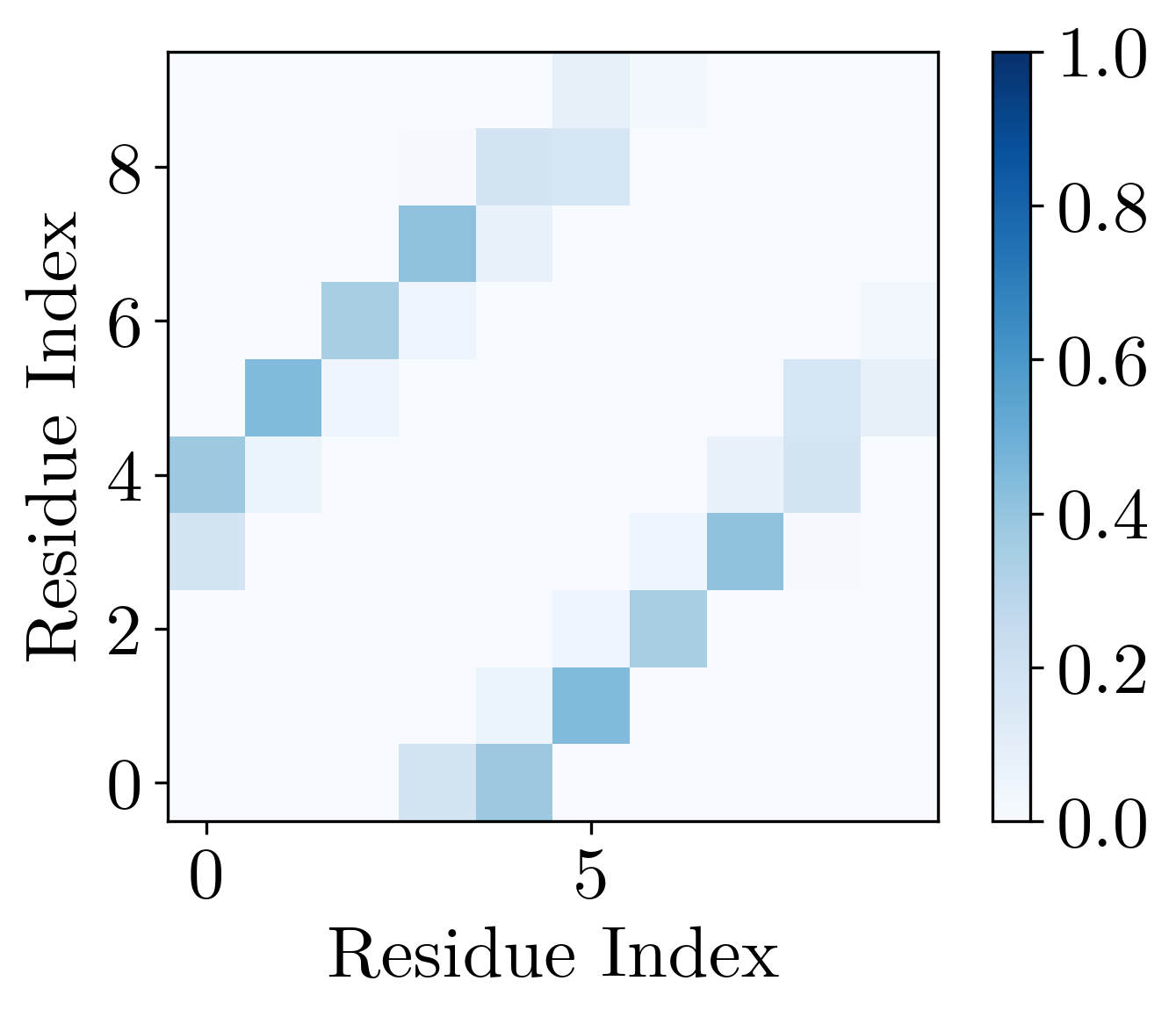}
			\caption{\shortstack{Folded\\ RMSD$\approx 0.0561$}}
		\end{subfigure}
		\caption{Contact map analysis for deca alanine based on ResNet architecture. The first row shows the classification based on reaction coordinates in case of only VAMP loss. The second row uses the RCs obtained by using both losses, but we still compute timescales and PCCA states for the full CG dynamics including state-dependent diffusion. The third row corresponds to the same RCs with both losses in place, but timescales and PCCA states are computed for the simple Langevin dynamics. A cutoff threshold of 3 angstrom is applied.}
        \label{fig:deca_str_cont}
	\end{figure}

Since the RC space is $4$ dimensional, we do not plot the PCCA membership or the diffusion field. As in the NTL9 case, we show the membership analysis by visualizing contact maps for all four metastable states. Figure~\ref{fig:deca_str_cont} shows these contact maps for each state, as well as the RMSD error over all training runs. The results demonstrate that the Langevin dynamics actually resolves all four states most clearly: folded, unfolded, and two distinct partial folds. 

Similar to Lemon-slice system, the results here are based on the Frobenius-norm formulation of the losses. The same analysis using NF architecture is performed and the results are given in Appendix~\ref{app:deca}. We also note that the average of the diffusion field over the $4$ independent training runs for VAMP loss only is $\bar{a}^\xi\approx 11.84 \frac{{nm}^2}{ps}$ with relative standard deviation of $0.69$, while that becomes $\bar{a}^\xi\approx 5.13 \frac{{nm}^2}{ps}$ with relative standard deviation of $0.03$ when both losses are used. The average of the combined loss case again matches the predefined diffusion constant. \\

\section{Conclusion}
In this paper, we proposed a deep learning framework building on the variational principle for CG dynamics to learn reaction coordinates that preserve both thermodynamic and kinetic properties of the original dynamics. We proposed two losses for optimization of RCs: the first seeks to maximize the VAMP score of the projected generator. To discretize the generator, we employed an on-the-fly basis set of random Fourier features on RC space. The second loss aims to match the VAMP scores of the projected generator and a simple Langevin generator on RC space, in addition to the original VAMP score loss. This means that the anisotropic diffusion problem can be interpreted as an isotropic one in transformed coordinates. The results demonstrated that one can in fact learn such a transformation while retaining generator timescales with decent accuracy. We have also seen that the additional loss term actually leads to a transformation of the reaction coordinate space. 

In terms of the implementation, we employed a residual network and a flow-based architecture, demonstrating that both are capable of learning the suitable RCs. Across the examined examples, neither architecture showed a significant, consistent advantage over the other in terms of accuracy or computational effort. Notably, the implemented architectures and their hyperparameters remained largely unchanged across the different systems, without system-specific tuning. This shows that distinct deep learning architectures can be well adapted to the task of RC learning with only minor adjustments. \\
In the learned RC space, the effective diffusion is state dependent and the dependency comes directly from the learned map. We have demonstrated in this work that the state-dependent diffusion field in the CG space is necessary to preserve the kinetics, unless the transformation is specifically optimized to allow for a simple Langevin dynamics. An open question to be answered is whether such transformation always exist. Algebraically speaking, one can factorize the local diffusion $\ba_{\mathrm{loc}}$ (as in Equation~\eqref{eq:a_loc}) to be written as $\ba_{\mathrm{loc}} = \phi\alpha\phi^\top$, where $\alpha$ is a scalar. However, whether such a $\phi$ actually corresponds to the Jacobian $\phi=\frac{\partial \mathcal{F}}{\partial x}$ of the neural network transformation $\mathcal{F}$ is a question of integrability. For the future work, in addition to analyzing such a condition, we plan to compare the numerical stability of the coarse-grained SDE with both state-dependent and constant diffusion. Moreover, we plan to further investigate the impact of the different loss formulations using all or only leading eigenvalues and analyze if they play any other roles than regularization.

\section{Acknowledgment}
The authors acknowledge funding from the National Natural Science Foundation of China for H. Wu (No. 12571463). We thank D. E. Shaw Research for providing the MD simulation data of NTL9.

\section{Data Availability}
Codes and data to reproduce the results and figures shown in this manuscript are available from the following public repository: \url{https://github.com/fnueske/cg_flow}.

\pagebreak

\bibliographystyle{unsrt}
\bibliography{references}

\pagebreak
\appendix

\section{Supplementary Results}
\subsection{Lemon-slice‌ Potential}
\label{app:lemon}
\begin{figure}[H]
		\centering
		\begin{subfigure}[c]{0.4\textwidth}
			\centering         	
			\includegraphics[width=\textwidth]{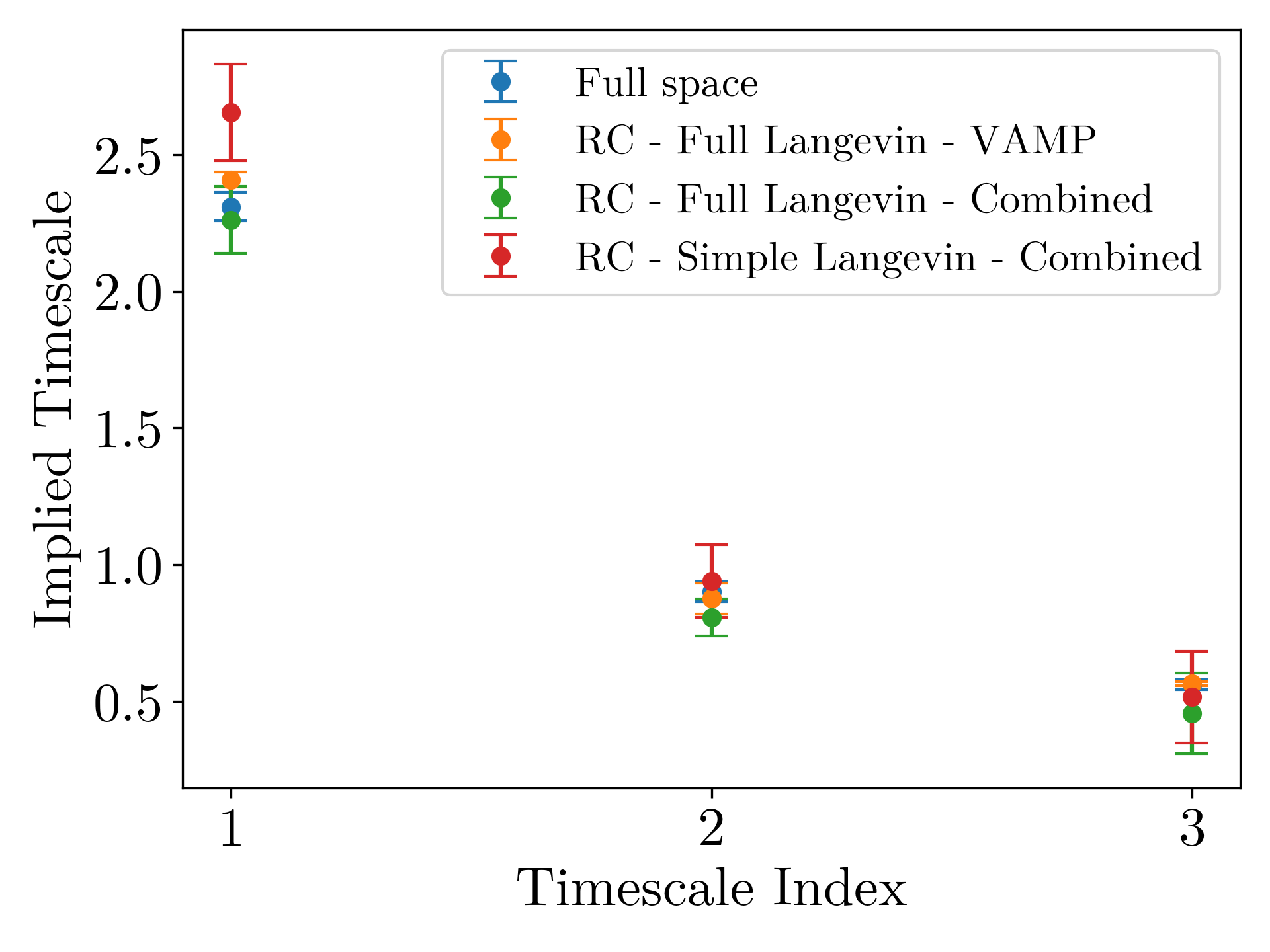}
			\caption{Timescales}
		\end{subfigure}
        \begin{subfigure}[c]{0.4\textwidth}
			\centering         		\includegraphics[width=\textwidth]{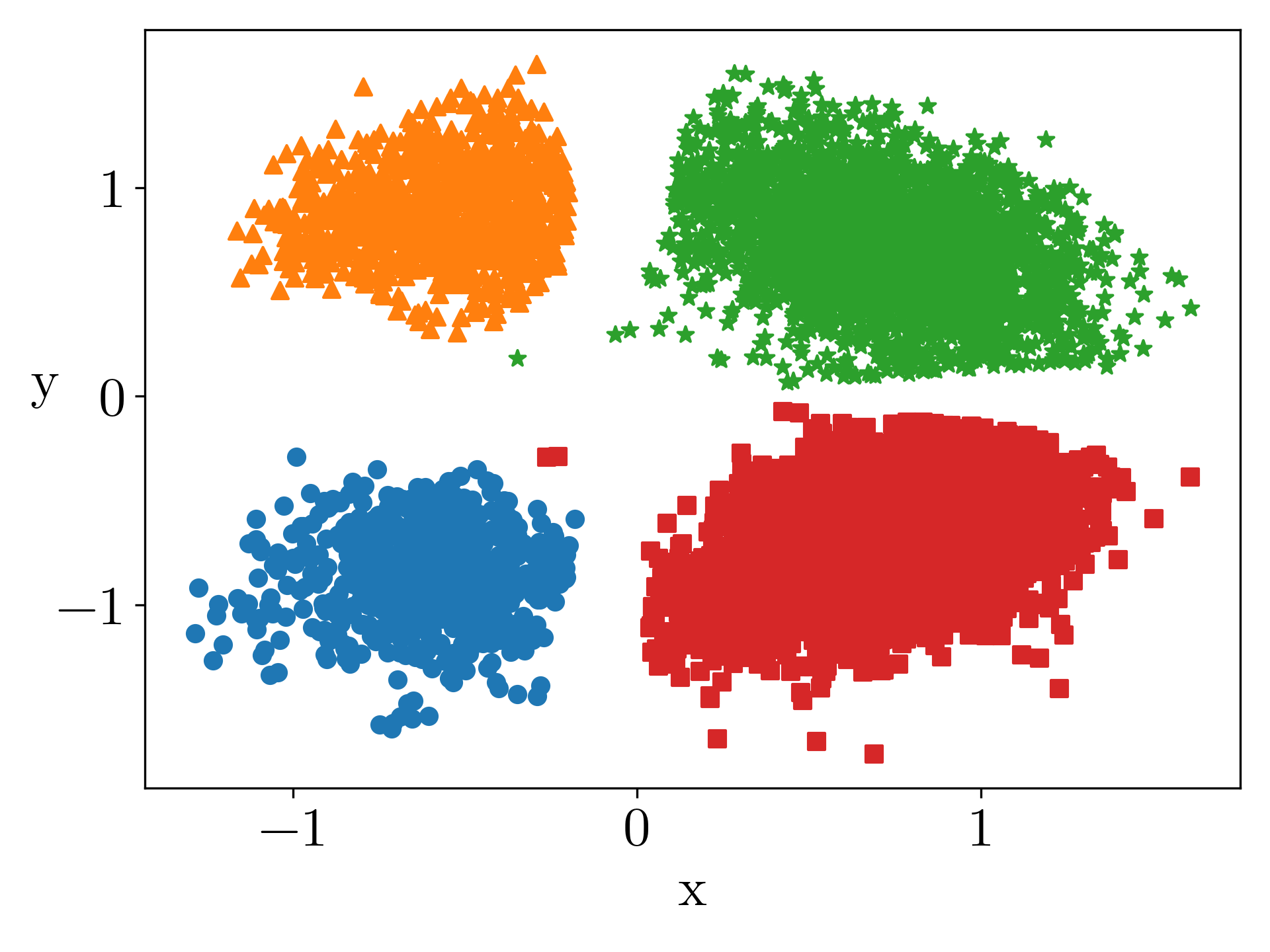}
			\caption{Membership}
		\end{subfigure} \\
        \begin{subfigure}[c]{0.4\textwidth}
		\centering         		\includegraphics[width=\textwidth]{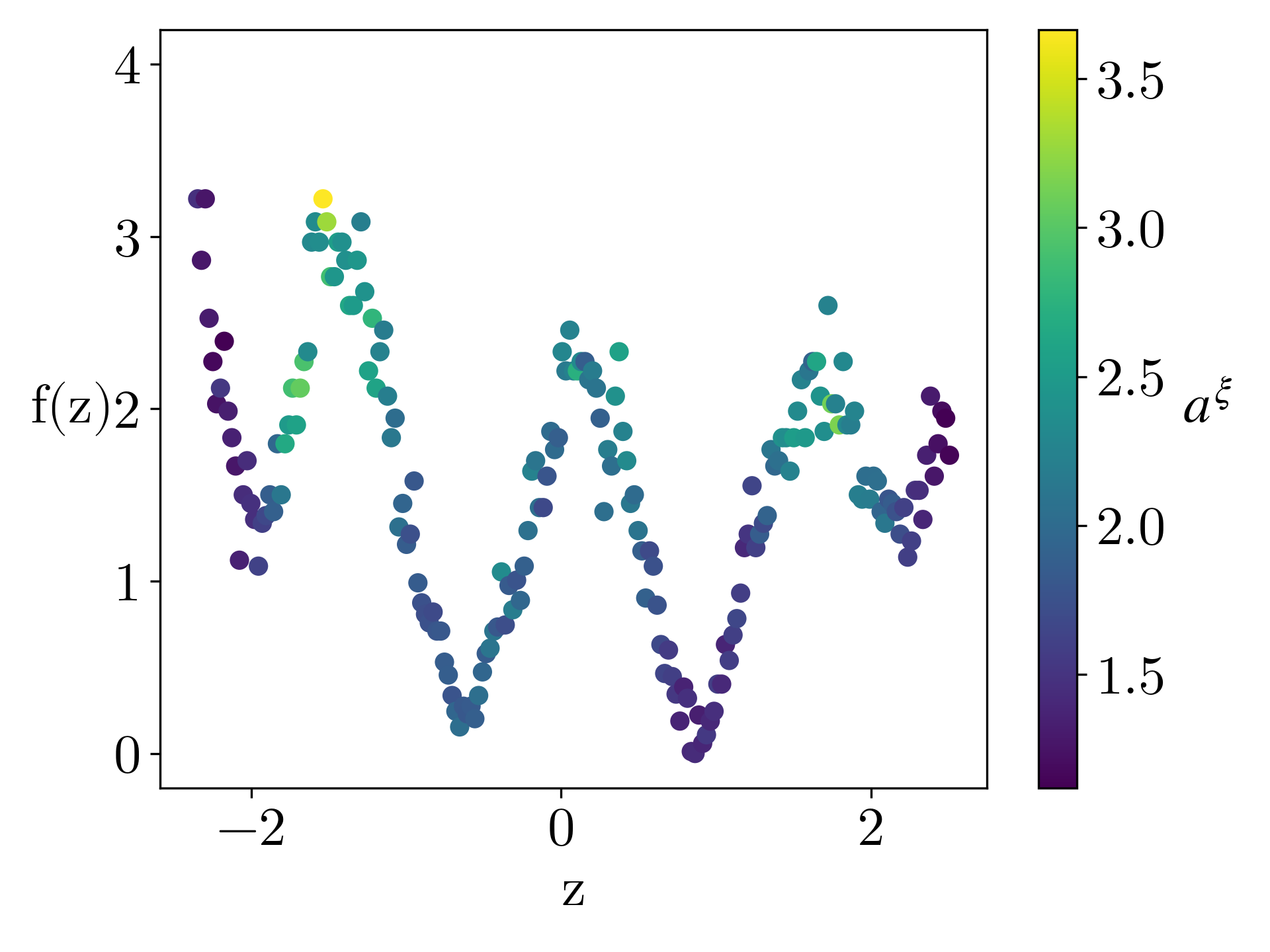}
		\caption{FES and diffusion, VAMP loss}
        \label{subfig:lem_nf_fes}
		\end{subfigure}
        \begin{subfigure}[c]{0.4\textwidth}
		\centering         		\includegraphics[width=\textwidth]{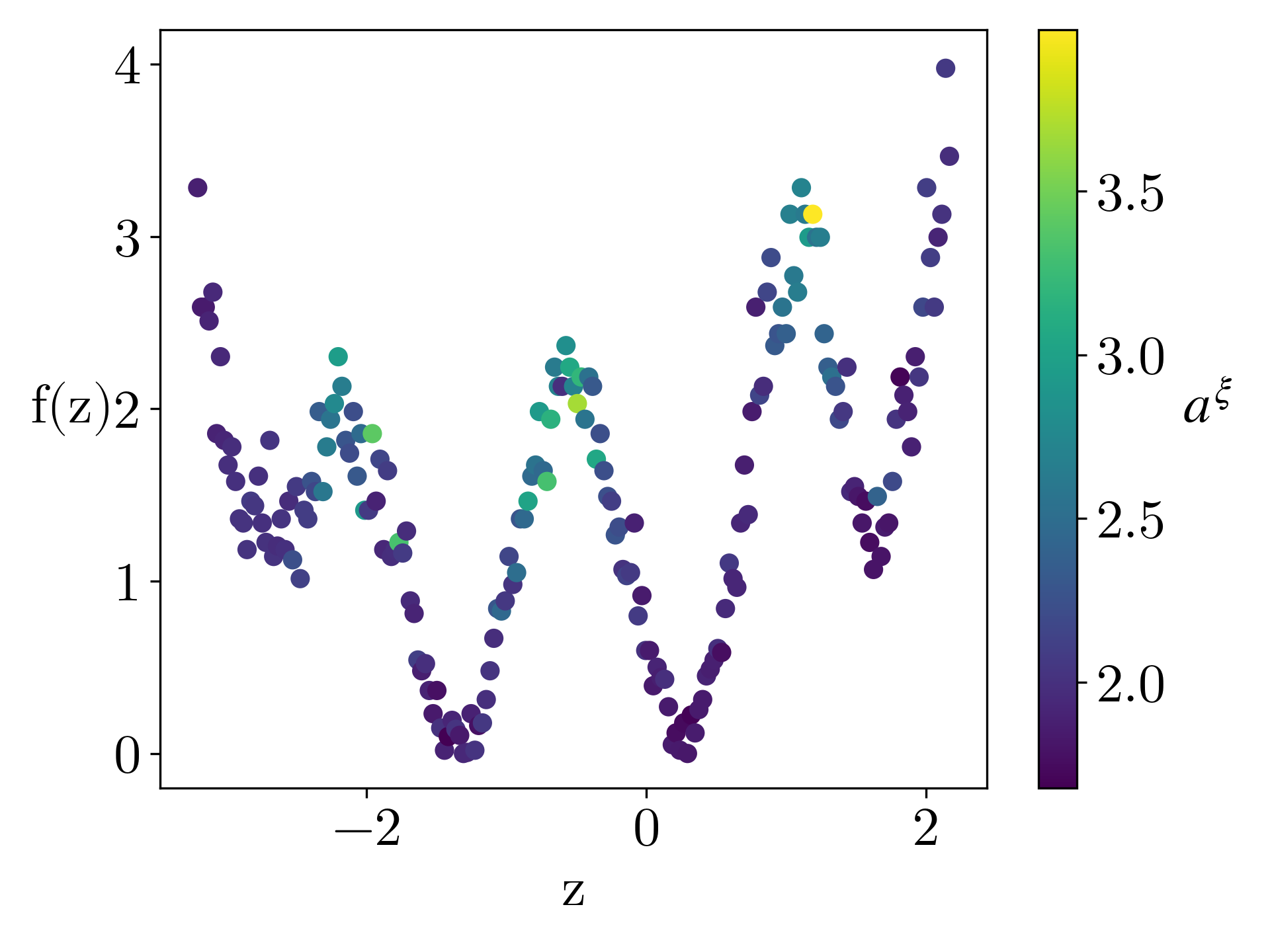}
		\caption{FES and diffusion, combined loss}
        \label{subfig:lem_nf_fes1}
		\end{subfigure} 
		\caption{NF-based learning of reaction coordinates for Lemon-slice potential. Timescales of the full space dynamics shown in blue. Timescales of the full Langevin equation~\eqref{eq:closed_form_sde_z} in RC space based on only VAMP loss in orange. Timescales of the full Langevin equation in RC space based on the combined loss in green, and timescales of a simple Langevin equation (with $\ba^\xi = \alpha \mathrm{Id}$) in RC space based on the combined loss in red. Membership analysis in the RC space based on the combined losses in (b). Free energy profiles in the RC spaces based on the VAMP loss and the combined loss in (c) and (d), respectively. The color scale corresponds to the effective diffusion field $\ba^\xi$ given by Eq.~\eqref{eq:effective_drift_diff}.}
        \label{fig:lemon_nf}
	\end{figure}

\paragraph{NF-based Learning of RCs of Lemon-slice Potential} 
\label{app:lemon_nf}
Here we repeat the experiment using the NF architecture and the results are given in Figure~\ref{fig:lemon_nf}.
	
\begin{figure}[H]
		\centering
        \begin{subfigure}[c]{0.48\textwidth}
			\centering         	
			\includegraphics[width=\textwidth]{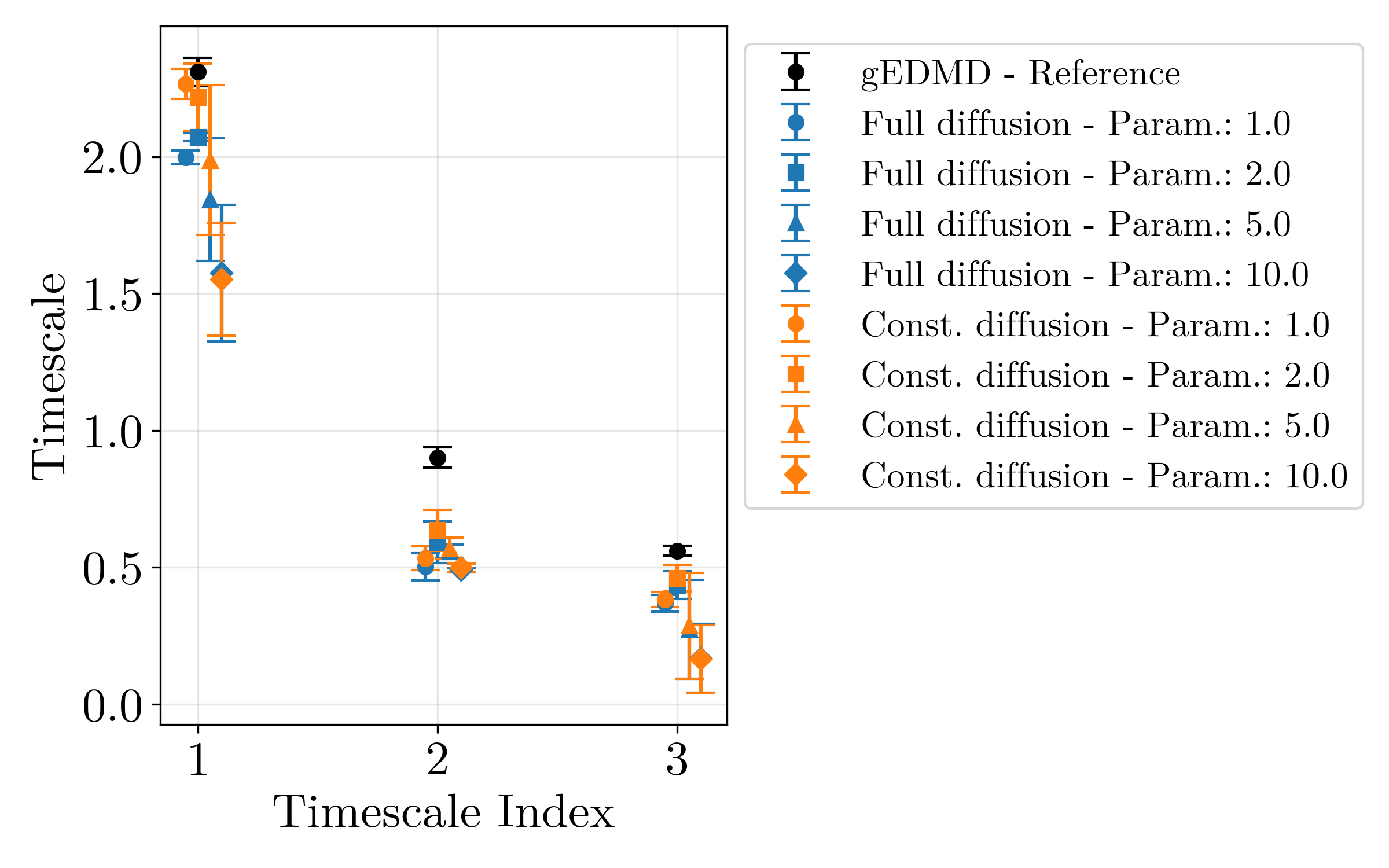}
			\caption{Diffusion constant parameter}
		\end{subfigure}
		\begin{subfigure}[c]{0.48\textwidth}
			\centering         		\includegraphics[width=\textwidth]{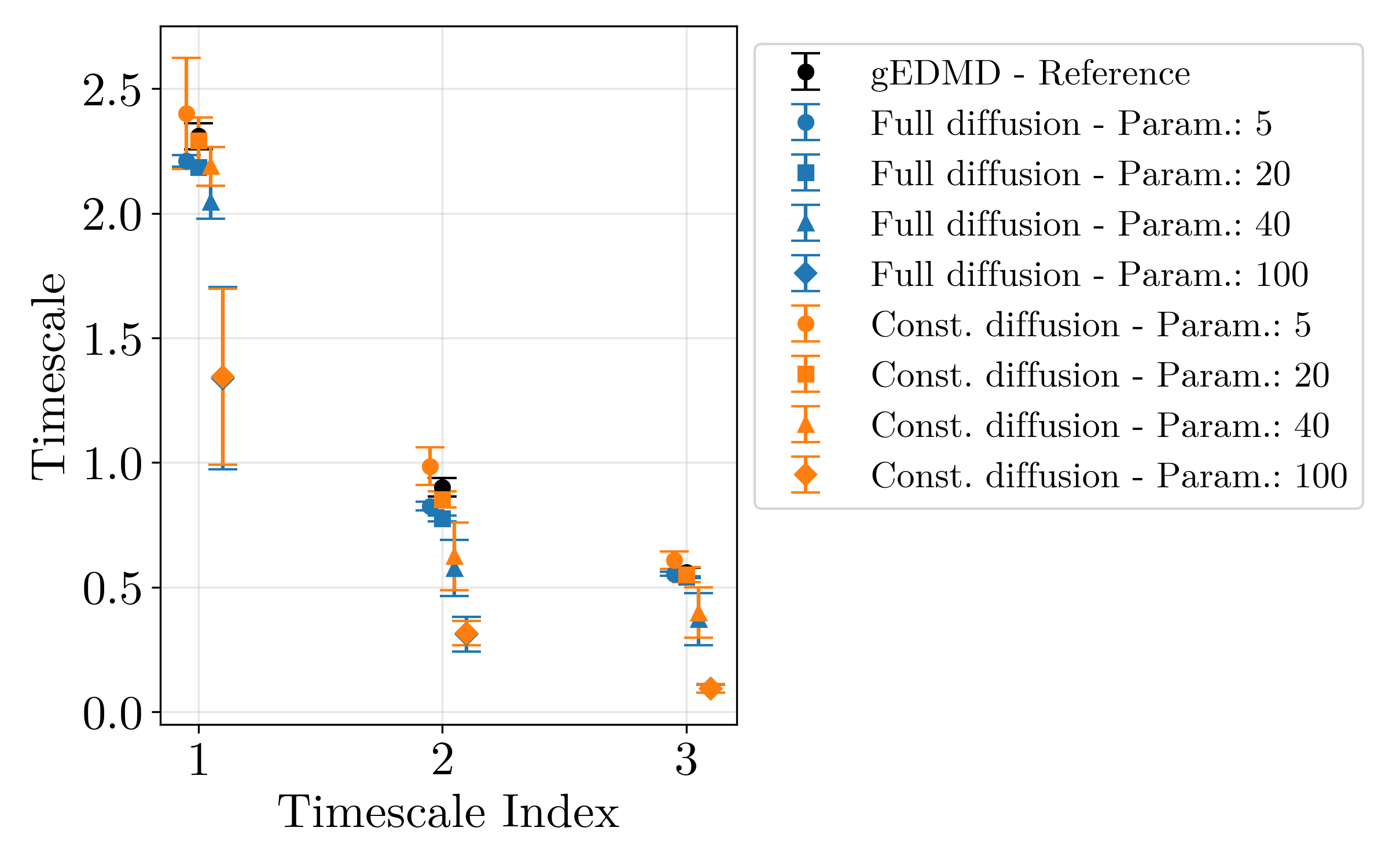}
			\caption{Weight parameter}
		\end{subfigure}
		\caption{Hyperparameter analysis for Lemon-slice system using NF architecture. In both figures, the gEDMD timescales are reported as reference, the timescales in blue are the ones corresponding to the generator with state-dependent diffusion, and the ones in orange correspond to the generator with the pre-set diffusion constant $\alpha$.}
        \label{fig:lemon_nf_hyper}
	\end{figure}

The figures confirm that the NF architecture can also retrieve the kinetics. However, compared to the ResNet case, here we have a larger difference in diffusion field between the VAMP and the combined loss. The average of diffusion in the case of VAMP loss is $\bar{a}^\xi\approx3.49$ with relative standard deviation of $0.04$ and in the combined loss case, it is $\bar{a}^\xi\approx2.09$ with relative standard deviation of $0.04$. \\
\paragraph{Hyperparameter Analysis} 
\label{app:lemon_hyper}
Firstly, we analyze the impact of the two hyperparameters: diffusion constant $\alpha$ and the weight for the constant-diffusion loss. To avoid overfitting, we repeated the training $4$ times for each selection of hyperparameter, and for each training round, we computed the timescales $5$ times.  Figure~\ref{fig:lemon_nf_hyper} shows the timescales of the system for different values of those hyperparameters individually.   
First of all, it is clear that relatively large variations of parameters do not drastically change the timescales. If we look at the trends, one can notice that by increasing the diffusion constant $\alpha$, the timescales drop, making the transitions faster which is logical. Moreover, the weight parameter analysis shows that by increasing the weight, firstly, the timescales corresponding to the state-dependent diffusion ("Full diffusion" in the figure) are getting closer and closer to the case with constant diffusion. Secondly, by increasing the weight, we are giving less importance to the VAMP loss, so the timescales are getting biased and get distant from the reference.  
    
\section{Supplementary Results for NTL9}
\label{app:ntl9}
\begin{figure}[H]
		\centering
        \begin{subfigure}[c]{0.48\textwidth}
			\centering         	
			\includegraphics[width=\textwidth]{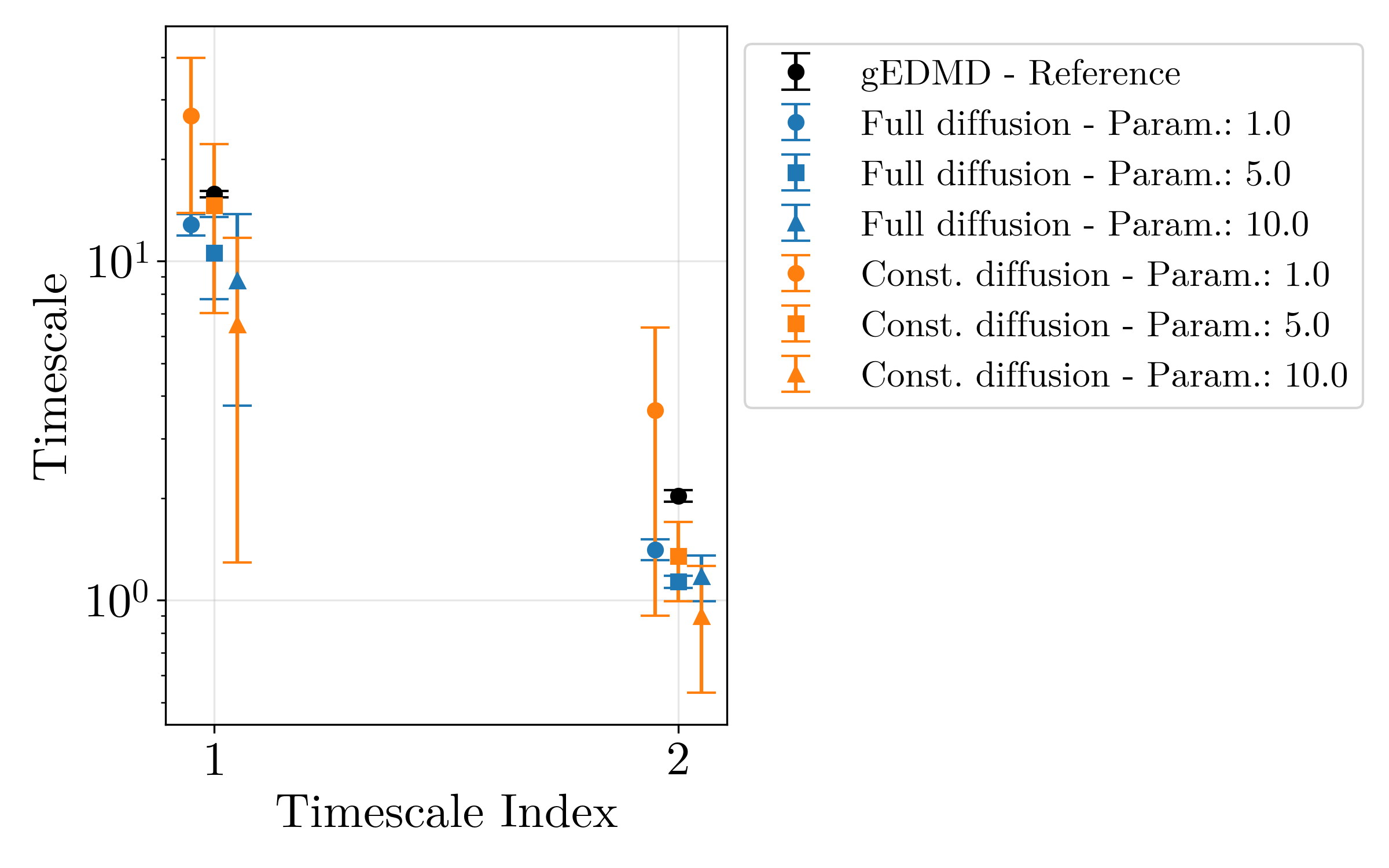}
			\caption{Diffusion constant parameter}
		\end{subfigure}
		\begin{subfigure}[c]{0.48\textwidth}
			\centering         		\includegraphics[width=\textwidth]{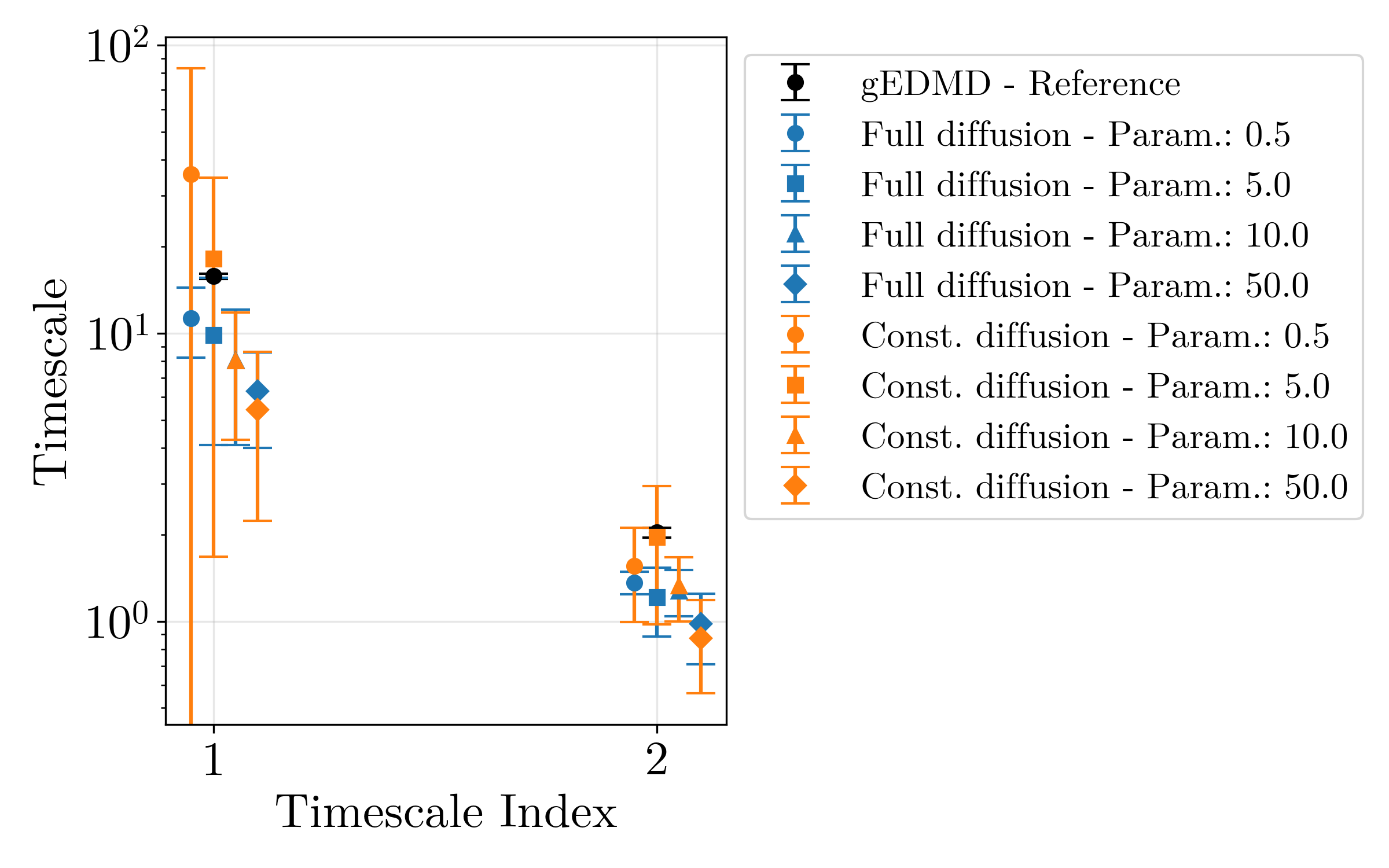}
			\caption{Weight parameter}
		\end{subfigure}
		\caption{Hyperparameter analysis for NTL9 system using ResNet architecture. In both figures, the gEDMD timescales are reported as reference, the timescales in blue are the ones corresponding to the generator with state-dependent diffusion, and the ones in orange correspond to the generator with the pre-set diffusion constant $\alpha$.}
        \label{fig:ntl9_resnet_hyper}
	\end{figure}

\paragraph{Hyperparameter Analysis} 
\label{app:ntl9_hyper}
Similar to Lemon-slice system, we analyze the impact of the two hyperparameters: diffusion constant $\alpha$ and the weight for the constant-diffusion loss. To avoid overfitting, we repeated the training $4$ times for each selection of hyperparameter, and for each training round, we computed the timescales $5$ times. Figure~\ref{fig:ntl9_resnet_hyper} shows the timescales of the system for different values of those hyperparameters, individually.   
Compared to the previous system, the learning process is more sensitive to the hyperparameters. Although we can still observe an increase in the diffusion constant decreases the timescales, we can consider that $\alpha\approx5$ give better result. For the weight parameter, the sensitivity is larger, specifically for the the first timescale. Comparing the timescales in blue, corresponding to the RC space with state-dependent diffusion and the timescales in orange, corresponding to the RC space with constant diffusion, we can conclude that it is not easily possible to find a RC space with accurate kinetics in which the diffusion field is constant.

\begin{figure}[H]
		\centering
		\begin{subfigure}[c]{0.4\textwidth}
		\centering         	
		\includegraphics[width=\textwidth]{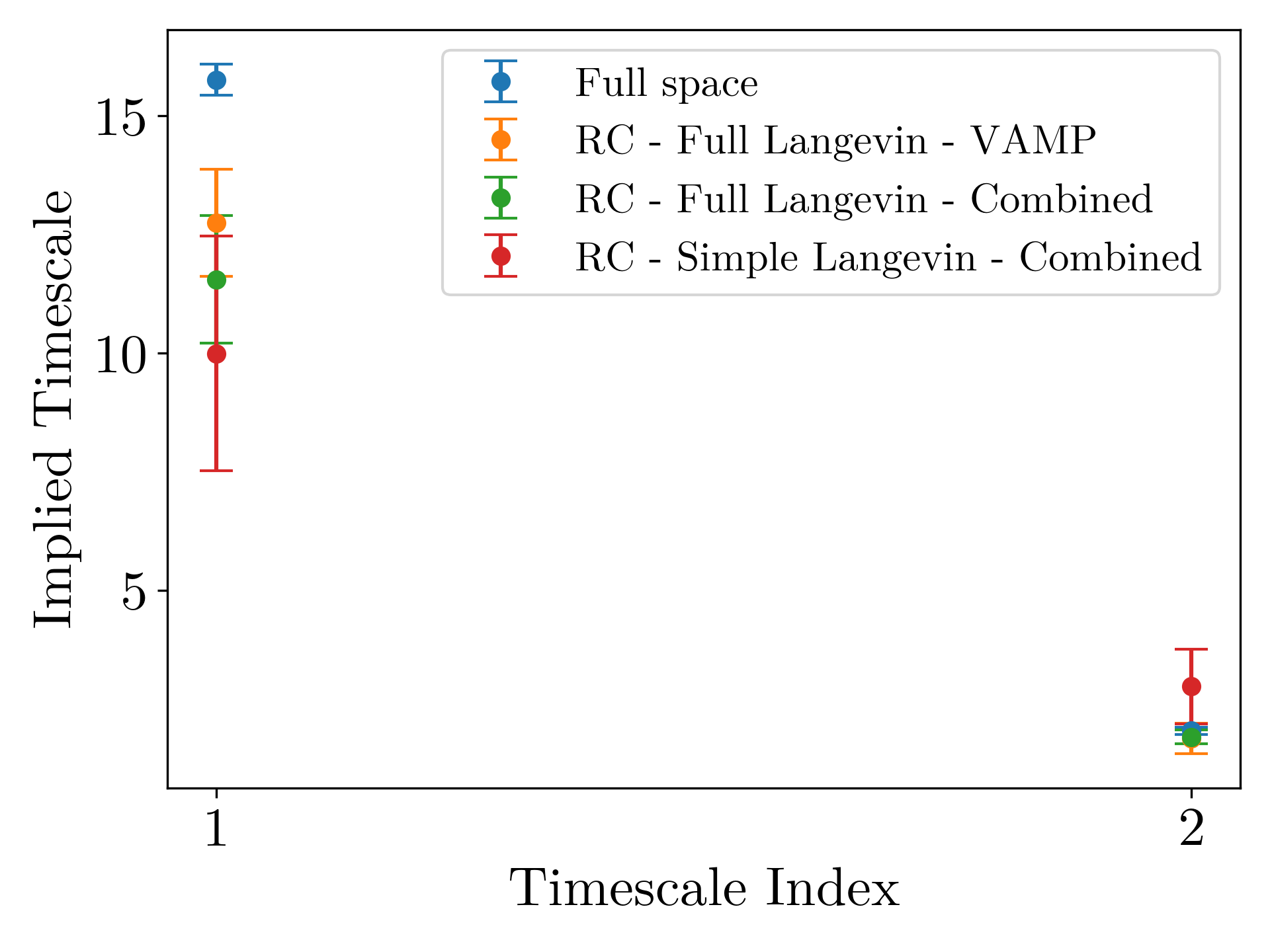}
		\caption{Timescales}
		\end{subfigure}
    \begin{subfigure}[c]{0.4\textwidth}
			\centering         	
			\includegraphics[width=\textwidth]{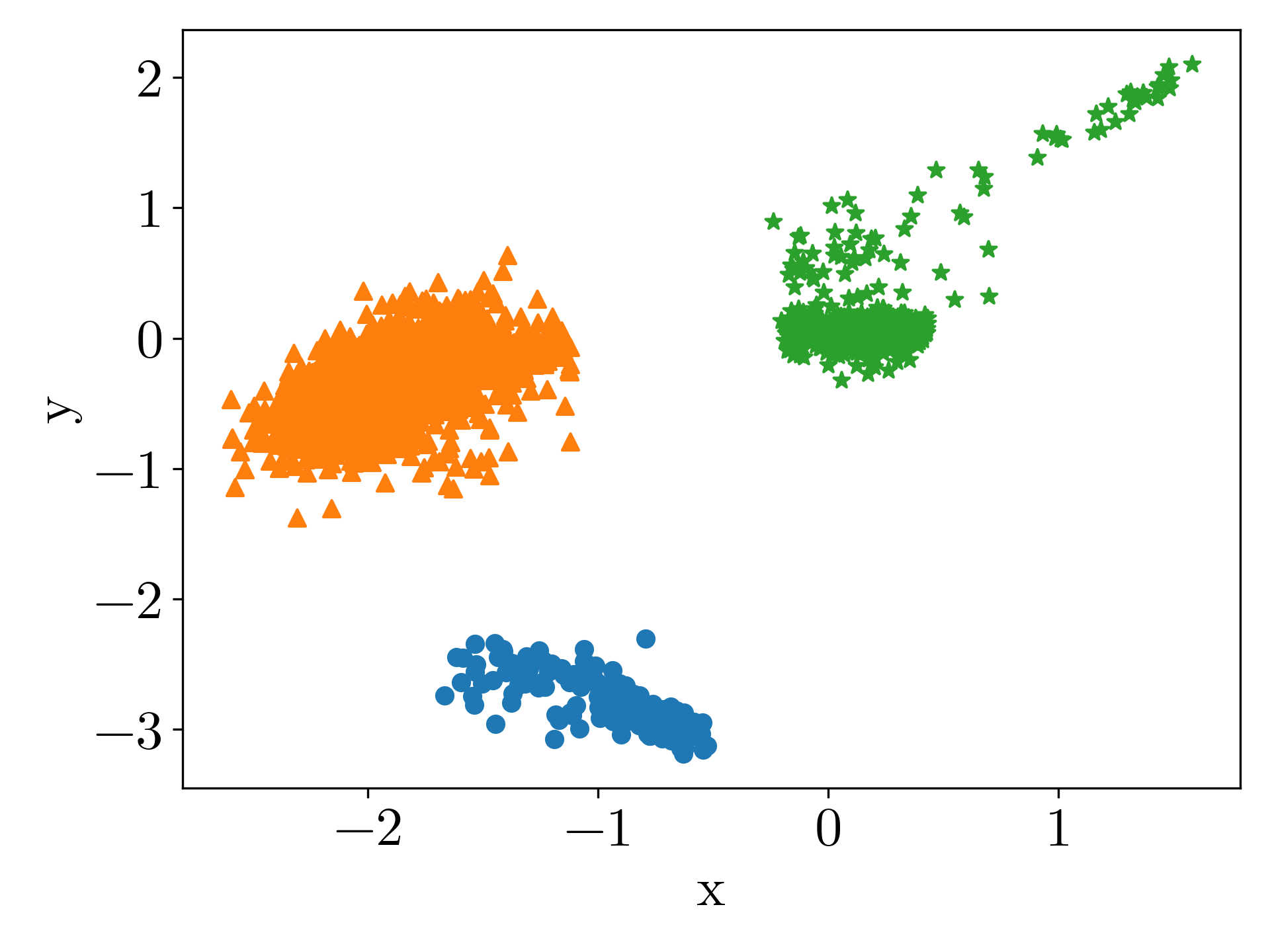}
			\caption{Membership}
		\end{subfigure}\\
        \begin{subfigure}[c]{0.4\textwidth}
		\centering         	
		\includegraphics[width=\textwidth]{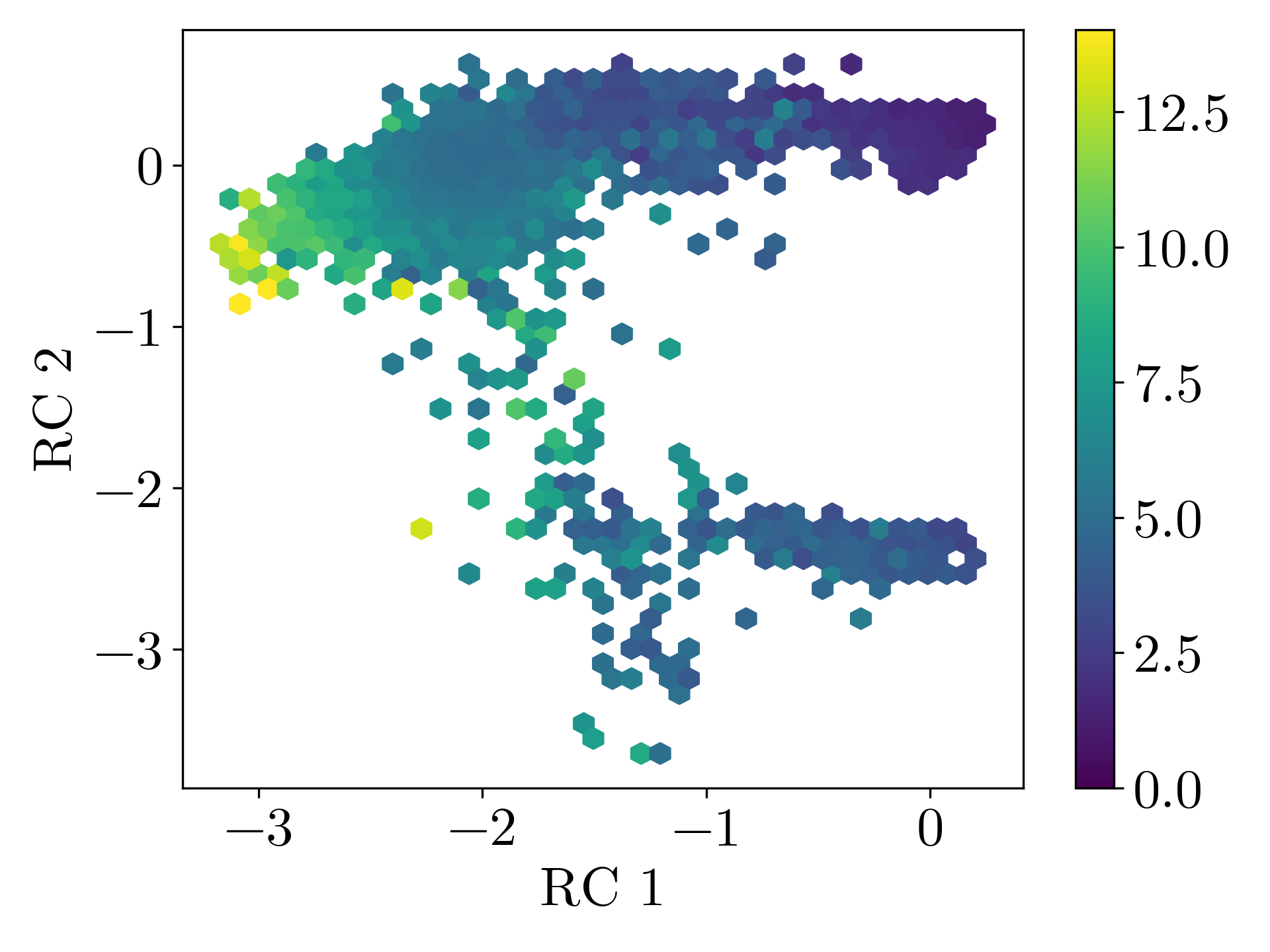}
		\caption{Diffusion field ($a_{11}$)}
	\end{subfigure} 
        \begin{subfigure}[c]{0.4\textwidth}
		\centering         	
		\includegraphics[width=\textwidth]{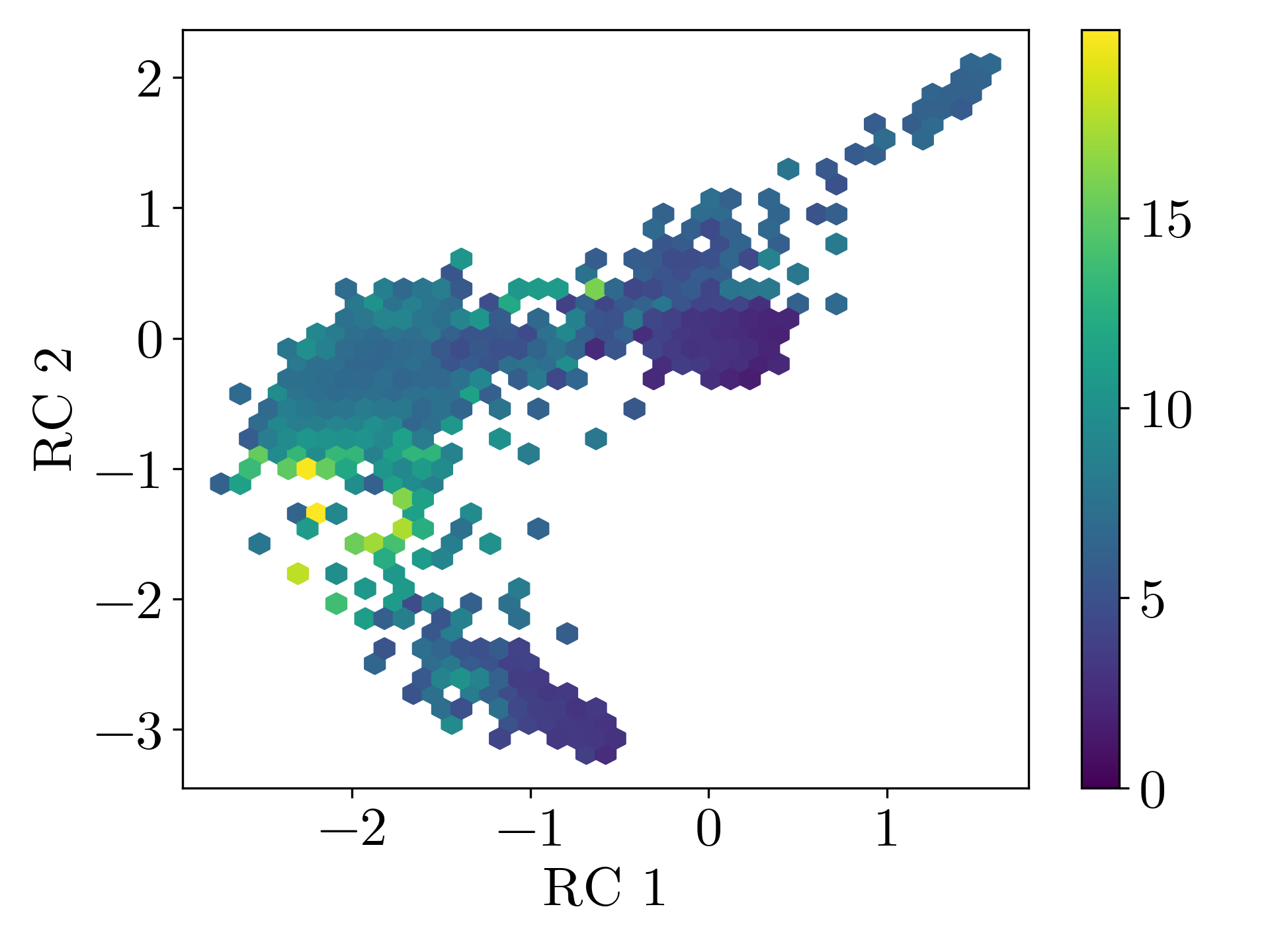}
		\caption{Diffusion field ($a_{11}$)}
	\end{subfigure}
		\caption{NF-based learning of reaction coordinates for NTL9.  Timescales of the full space ($4$-dimensional feature space) in blue. Timescales of the full Langevin equation~\eqref{eq:closed_form_sde_z} in RC space based on only VAMP loss in orange. Timescales of the full Langevin equation in RC space based on the combined losses in green, and timescales of the simple Langevin equation (with $\ba^\xi = \alpha \mathrm{Id}$) in RC space based on the combined losses in red. Membership analysis in the RC space based on the combined losses in (b), first component of the effective diffusion in the RC space based on the VAMP loss and the combined on in (c) and (d), respectively.}
        \label{fig:ntl9_res_nf}
	\end{figure}

\paragraph{NF-based Learning}
We repeat the experiment using NF architecture and the results are provided in Figures~\ref{fig:ntl9_res_nf}.

The timescales of the generator in the RC space again match the full space. The learned RC space, and consequently the diffusion field are different than of ResNet case which is totally acceptable because we never enforce any structure on the RC space. The model learns solely the kinetics and in this case, the time scales using NF are the same as the other architecture.    

\section{Supplementary Results for Deca Alanine}
\label{app:deca}
\begin{figure}[H]
		\centering
        \begin{subfigure}[c]{0.48\textwidth}
			\centering         	
			\includegraphics[width=\textwidth]{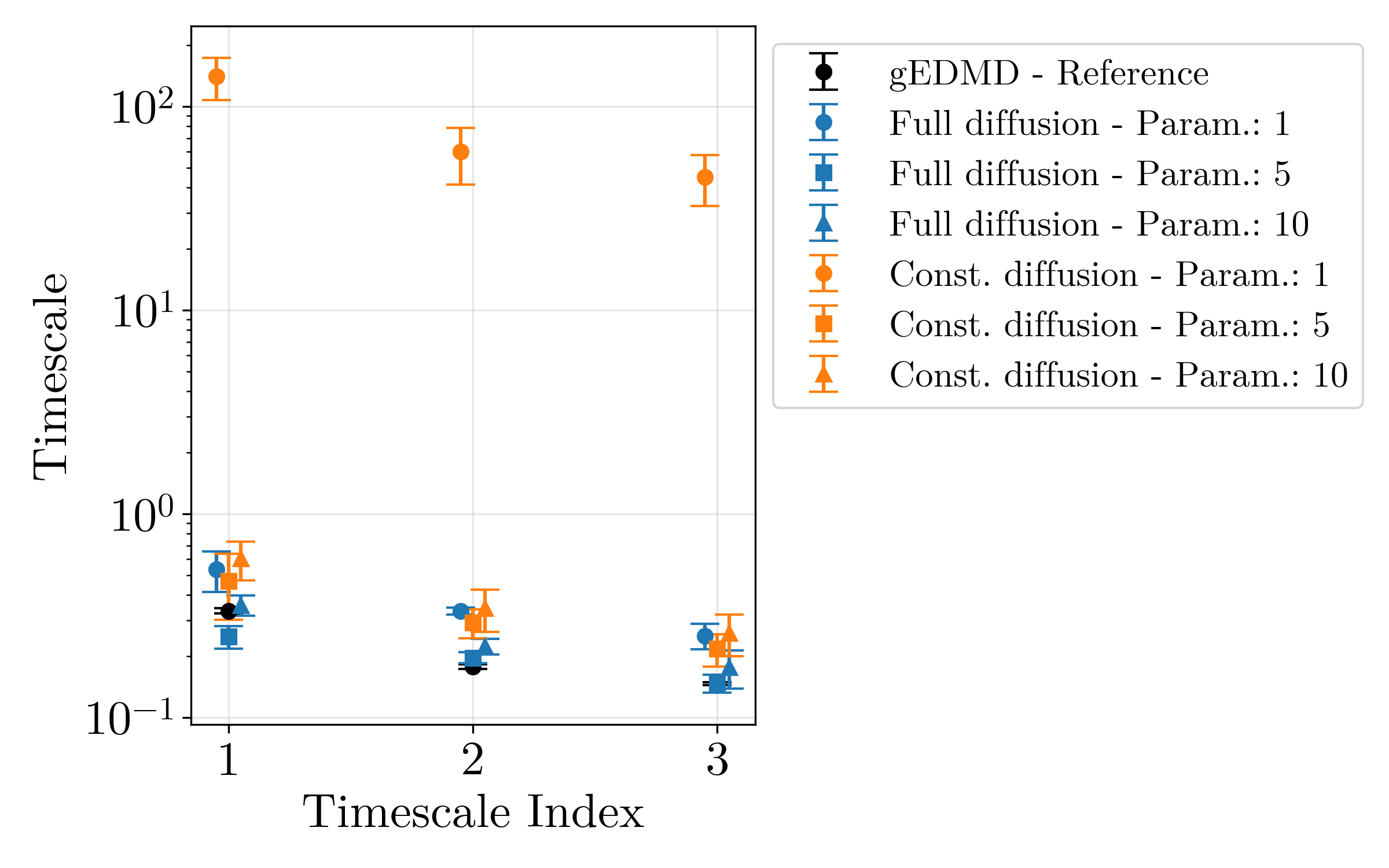}
			\caption{Diffusion constant parameter}
		\end{subfigure}
		\begin{subfigure}[c]{0.48\textwidth}
			\centering         		\includegraphics[width=\textwidth]{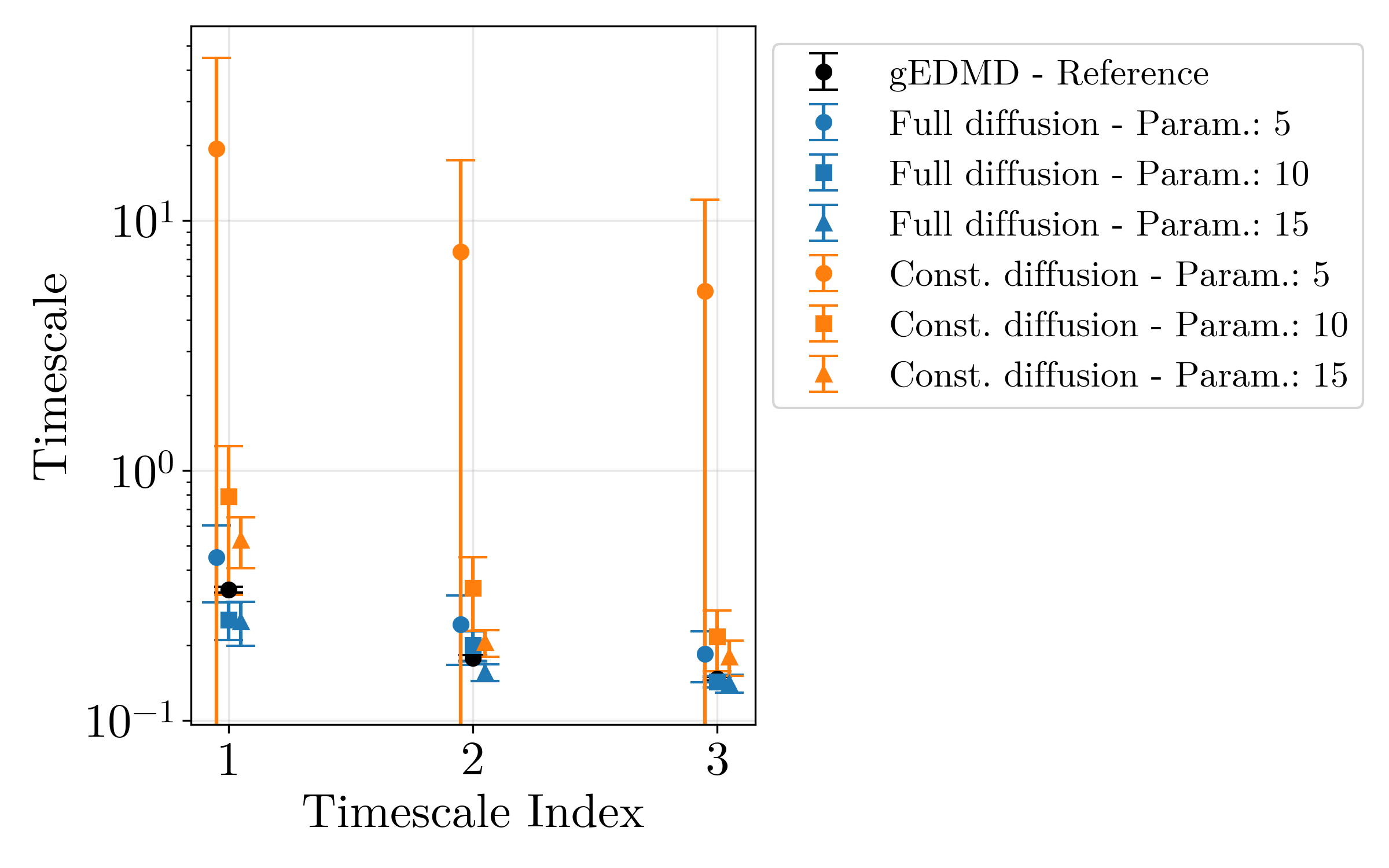}
			\caption{Weight parameter}
		\end{subfigure}
		\caption{Hyperparameter analysis for deca alanine using ResNet architecture. In both figures, the gEDMD timescales are reported as reference, the timescales in blue are the ones corresponding to the generator with state-dependent diffusion, and the ones in orange correspond to the generator with the pre-set diffusion constant $\alpha$.}
        \label{fig:deca_nf_hyper2}
	\end{figure}

\paragraph{Hyperparameter Optimization}
    We perform the same analysis for the weight of constant-diffusion loss and the diffusion constant $\alpha$, and as in the previous examples, we repeated the learning process $4$ times for each selection of hyperparameter, and for each learning round, we computed the timescales $5$ times. Figure~\ref{fig:deca_nf_hyper2} depicts the behavior for change in these parameters.

\begin{figure}[H]
		\centering 
            \includegraphics[width=0.5\textwidth]{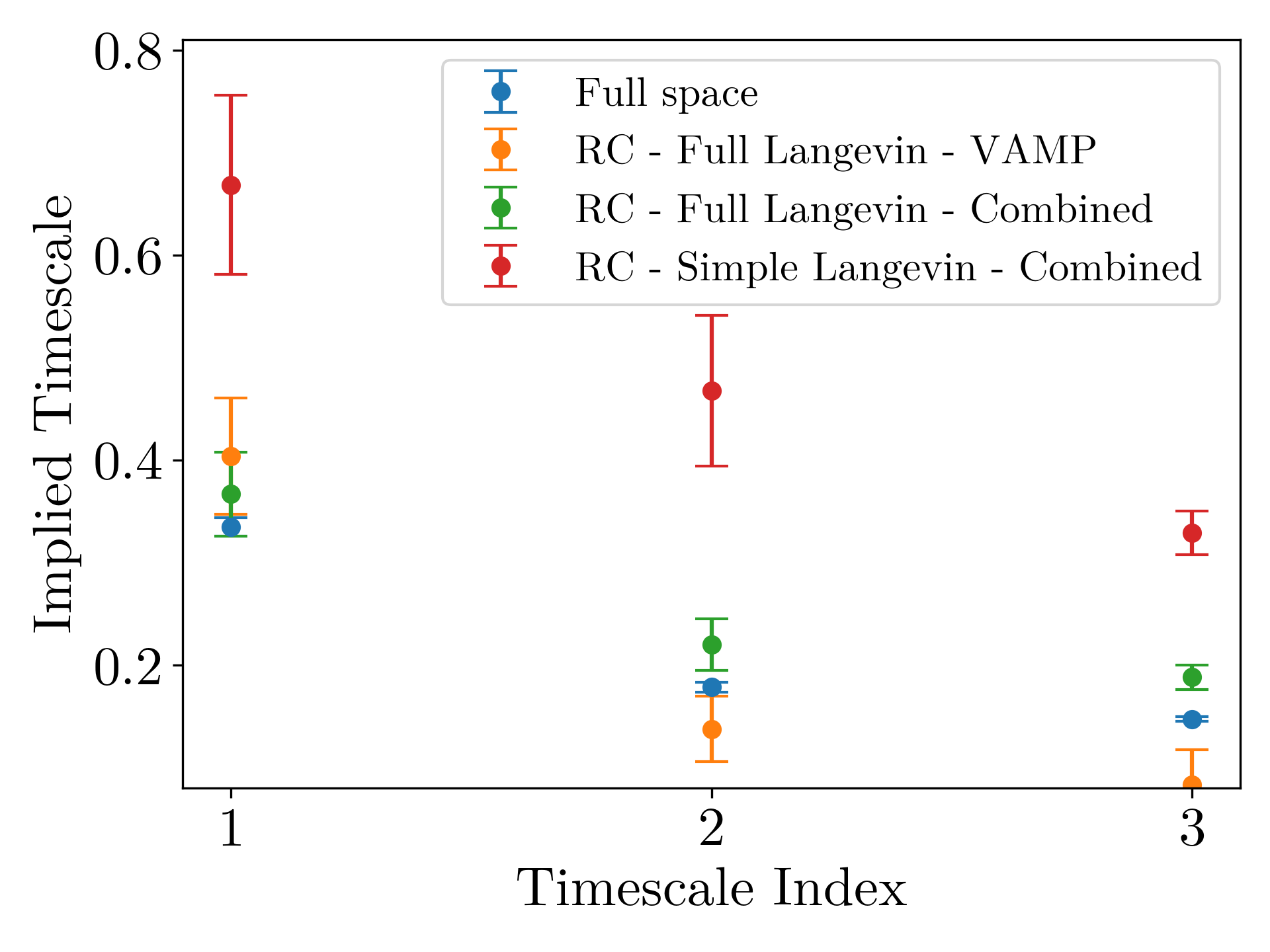}
		\caption{Timescales of deca alanine in case of NF-based learning of reaction coordinates computed via gEDMD. Timescales of the full space ($18$-dimensional feature space) in blue. Timescales of the full Langevin equation~\eqref{eq:closed_form_sde_z} in RC space based on only VAMP loss in orange. Timescales of the full Langevin equation in RC space based on the combined losses in green, and timescales of the simple Langevin equation (with $\ba^\xi = \alpha \mathrm{Id}$) in RC space based on the combined losses in red.}
        \label{fig:deca_res_nf}
	\end{figure}

\paragraph{NF-based Learning}
The results for deca alanine shown in the main text was based on the ResNet architecture. Here we report the result for the experiment using NF architecture summarized in Figure~\ref{fig:deca_res_nf}.
 Similar to the ResNet case, we observe that here again the combined loss leads to slightly longer timescales for a simple Langevin generator in the RC space than the original dynamics. 
\end{document}